\documentclass[submission, Phys]{SciPost}
\hypersetup{
    linkcolor={red!50!black},
    citecolor={blue!50!black},
    urlcolor={blue!80!black}
}

\usepackage[bitstream-charter]{mathdesign}
\DeclareSymbolFont{usualmathcal}{OMS}{cmsy}{m}{n}
\DeclareSymbolFontAlphabet{\mathcal}{usualmathcal}
\usepackage{subcaption}
\usepackage{float}
\usepackage{multirow}
\usepackage{hyperref}
\usepackage{multirow, bigdelim}
\hypersetup{
    colorlinks=true,
    linkcolor=blue,
    citecolor=blue,
    urlcolor=blue
}
\usepackage{booktabs}   
\usepackage{braket}
\usepackage{makecell}
\usepackage{graphicx}
\usepackage{subcaption}
\begin{document}

\begin{center}{\Large \textbf{
Quantum chaos in two-dimensional constrained systems with subsystem symmetries\\
}}\end{center}

\begin{center}
Akshay Panda\textsuperscript{1},
Arnab Sen \textsuperscript{2$\star$}, 
K.~Sengupta \textsuperscript{2}
and Anwesha Chattopadhyay \textsuperscript{1}
\end{center}

\begin{center}
{\bf 1} Department of Physics, School of Mathematical Sciences
Ramakrishna Mission Vivekananda Educational and Research Institute
PO Belur Math, Dist. Howrah 711202, India
\\
{\bf 2} School of Physical Sciences, Indian Association for the Cultivation of Science, Kolkata 700032, India
\\
${}^\star$ {\small \sf tpars@iacs.res.in}
\end{center}

\begin{center}
\today
\end{center}


\section*{Abstract}
{\bf
We investigate quantum chaos in two-dimensional (2D) spin-$1/2$ systems with hard-core constraints and subsystem symmetries, using the quantum drum construction introduced in SciPost Phys. 14, 146 (2023). The constraints fragment the Hilbert space into dynamically disconnected sectors, while selected drum geometries allow exact diagonalization of all states on lattices with up to 100 sites. Within the largest symmetry-resolved sectors, we find level-spacing ratios and spectral form factors consistent with Gaussian-orthogonal-ensemble statistics. The Shannon entropy of mid-spectrum eigenstates approaches the random-matrix prediction, indicating strong delocalization within the connected fragments. We also study out-of-time-order correlators, finding state-dependent early-time growth and late-time saturation consistent with an estimate based on uniform mixing within each fragment. Finally, we analyze the exact zero modes and their symmetry-resolved lower bounds from a chiral index theorem in this setup. We show that the chirality of a Fock state reduces to the eigenvalues of an effective line operator, which we explicitly construct, for reflection-symmetric configurations. The 1D nature of this operator allows for several cancellations; this explains why, at the sizes studied, the zero-mode count in 2D drums can lie well below $\sqrt{\mathcal{D}}$. This feature is in sharp contrast to that of a 1D wire drum with Hilbert space dimension $\mathcal{D}$. Together, these results identify constrained 2D systems with subsystem symmetries as a platform for studying quantum chaos within dynamically connected sectors.

}

\vspace{10pt}
\noindent\rule{\textwidth}{1pt}
\tableofcontents\thispagestyle{fancy}

\section{Introduction}
\label{sec:intro}

Generic interacting many-body quantum systems typically relax locally toward equilibrium and thereby lose detailed memory of their initial conditions, despite undergoing unitary quantum dynamics that preserve the full information in the initial many-body wavefunction~\cite{Deutsch1991, Srednicki1994, Rigol2008, dAlessio2016}. Highly controllable quantum simulators now enable the realization and probing of unitary dynamics in interacting quantum many-body systems using experimental platforms based on ultracold atoms~\cite{Trotzky2012, Kaufman2016}, trapped ions~\cite{Zhang2017}, superconducting qubits~\cite{Zhu2022}, and Rydberg-atom arrays~\cite{Bernien2017}. These setups allow for the preparation of nonequilibrium initial states, controlled evolution under engineered Hamiltonians, and time-resolved measurements of local observables and correlations. These developments have transformed questions related to thermalization and quantum chaos from primarily theoretical problems into experimentally accessible ones.

A widely accepted resolution to the apparent paradox of thermalization under purely unitary dynamics is provided by the eigenstate thermalization hypothesis (ETH)~\cite{Deutsch1991, Srednicki1994, Rigol2008} (for reviews, see Refs.~\citeonline{dAlessio2016, Gogolin_2016, Deutsch_2018}). ETH posits that individual many-body eigenstates of a non-integrable Hamiltonian already encode equilibrium predictions for experimentally relevant observables. More precisely, let $\hat{H}$ be a generic many-body Hamiltonian, and let $|n\rangle$ denote an eigenstate with energy eigenvalue $E_n$ within a fixed irreducible symmetry sector in which all mutually commuting global symmetries have been accounted for in the model. ETH is a statistical ansatz for the diagonal and off-diagonal matrix elements, $O_{mn}=\langle m|\hat{O}|n \rangle$, of few-body observables (denoted by $\hat{O}$) within such a sufficiently large irreducible symmetry sector. It states that 
\begin{eqnarray}
O_{mn}=O(\bar{E}) \delta_{mn}+\exp \left( -\frac{S(\bar{E})}{2}\right)f_O (\bar{E}, \omega) R_{mn}, 
\label{eq:ETHdef}
\end{eqnarray}
where $\bar{E}=(E_m+E_n)/2$ and $\omega=E_m-E_n$, $O(\bar{E})$ is the microcanonical expectation value of the observable $\hat{O}$, $S(\bar{E})$ is the corresponding thermodynamic entropy at $\bar{E}$, $f_O(\bar{E},\omega)$ is a smooth function of its arguments, and $R_{mn}$ is a fluctuating pseudo-random variable with zero mean and unit variance. While the behavior of $O(\bar{E})$ ensures a thermal expectation value for the corresponding few-body operator $\hat{O}$, the exponentially suppressed
off-diagonal matrix elements and $f_O (\bar{E}, \omega)$ control the temporal fluctuations of $\hat{O}$ and its relaxation to equilibrium. Quantum-chaotic spectral statistics and eigenstate delocalization provide complementary diagnostics of the microscopic behavior associated with this thermalizing regime.

Extensive numerical evidence for ETH and quantum-chaotic behavior has been obtained in one-dimensional (1D) lattice models using exact diagonalization (ED) studies of spin chains~\cite{Steinigeweg2013, Kim2014, Beugeling2014} as well as fermionic~\cite{Rigol2009, Santos2010} and bosonic~\cite{Rigol2009PRL, Santos2010b} models. By contrast, direct numerical studies in spatial dimensions greater than one have remained comparatively limited. This is because the Hilbert-space dimension grows exponentially with the number of lattice sites, restricting ED to relatively small linear dimensions in two-dimensional (2D) systems. Conventional ED of an unconstrained spin-$1/2$ system is, therefore, usually restricted to clusters of only a few tens of sites~\cite{Mondaini2016, Mondaini2017, Noh2023}. Such sizes often provide a narrow range for finite-size scaling analysis; the corresponding results may be strongly affected by lattice geometry, boundary conditions, and spatial symmetries. Consequently, several basic questions concerning many-body quantum chaos, spectral properties and eigenstate thermalization in 2D models have not been investigated with the same numerical resolution available for their 1D counterparts.

Constrained quantum many-body systems offer a promising route around this limitation. Local constraints restrict the configurations accessible in the many-body Hilbert space~\cite{Lan2017} and can fragment it into dynamically disconnected Krylov sectors~\cite{Khemani2020, Moudgalya2022, Khudorozhkov2022, Chattopadhyay2023, Bhaskar2021, Panda2026}. Here, it is important to stress that constraints are not merely a computational device. They arise naturally in Rydberg-blockaded arrays~\cite{Bernien2017}, lattice gauge theories~\cite{Kogut1975}, frustrated quantum magnets~\cite{Castelnovo2012}, quantum dimer models~\cite{Rokhsar1988}, and systems with strong interactions or kinetic restrictions~\cite{Pancotti2020}. Constrained dynamics can support a wide variety of non-ergodic phenomena, including Hilbert-space fragmentation~\cite{Khemani2020, Chattopadhyay2023}, quantum many-body scars~\cite{Turner2018pxp1, Turner2018pxp2, Banerjee2021}, localization without quenched disorder~\cite{Smith2017}, and anomalous relaxation~\cite{Pancotti2020, Ljubotina2023}. It is, therefore, essential to distinguish a reduction of the accessible Hilbert space from a failure of thermalization and quantum-chaotic behavior within an individual dynamically connected sector.

A particularly interesting setting is provided by constrained 2D systems with subsystem symmetries. Unlike conventional global symmetries, subsystem symmetries act independently along lower-dimensional manifolds, such as rows, columns, or more general subregions of the lattice~\cite{Xu2004, Nussinov2005, Nussinov2015, You2018}. Such symmetries arise in diverse contexts, including fracton phases of matter~\cite{You2018, Nandkishore2019}, systems with higher-multipole conservation laws~\cite{Gromov2020}, and quantum error-correcting codes~\cite{Li2019}.
The interplay between subsystem conservation laws and local kinetic constraints can strongly restrict the connectivity of the many-body configuration space, leading to extensive Hilbert-space fragmentation~\cite{Khudorozhkov2022, Chattopadhyay2023}. Nevertheless, subsystem symmetries and Hilbert-space fragmentation do not necessarily preclude quantum chaos within individual dynamically connected sectors. Indeed, chaotic spectral statistics have been observed in certain quasi-1D dynamically connected sectors~\cite{Chattopadhyay2023}, while eigenstate thermalization has been demonstrated
within individual topological sectors of constrained
2D quantum dimer models~\cite{Lan2017}. These observations motivate the question of whether
sufficiently large, symmetry-resolved Krylov sectors in 2D systems with subsystem symmetries
can exhibit universal random-matrix spectral
correlations and other signatures of quantum chaos.

We motivate the models considered in this work by the "quantum drum" construction introduced for a spin-$1/2$ interacting model on a square lattice in Ref.~\citeonline{Chattopadhyay2023}. In that setting, hard-core constraints and plaquette dynamics decompose the lattice into active spatial regions surrounded by inert shielding regions. Each active region, called a quantum drum, consists of a connected set of elementary plaquettes and defines a dynamically invariant fragment of the many-body Hilbert space. Specifying a drum's geometry determines the corresponding constrained configuration graph and, hence, the spectrum within that fragment. Quantum drums are emergent~\cite{Chattopadhyay2023}: while the Hamiltonian is spatially uniform, the initial configuration and local constraints dynamically select a particular set of active quantum drums. Thus different initial states generate different effective drums~\cite{Chattopadhyay2023}—including 1D wires, junctions, or extended 2D clusters—and hence different disconnected Krylov sectors. By choosing suitable 2D drum geometries, we show that we can study interacting systems on lattices with $\mathcal{O}(100)$ spin-$1/2$ degrees of freedom while retaining a Hilbert-space dimension that permits ED for the full spectrum. 

In this work, we study the level-spacing ratios~\cite{Oganesyan2007, Atas2013}, Shannon entropy of the eigenstates~\cite{TorresHerrera2016}, spectral form factors~\cite{Winer2022}, and out-of-time-order correlators (OTOCs)~\cite{Luitz2017, Keyserlingk2018} in such 2D quantum drums using ED. These complementary probes let us test whether dynamics within a large connected fragment approach the behavior expected for a quantum-chaotic system, despite hard-core constraints and subsystem conservation laws. We find that strong Hilbert-space fragmentation can coexist with quantum chaos within individual fragments. In the largest symmetry-resolved sectors of the close-packed (CP) and checkerboard (CB) drums, level-spacing ratios and spectral form factors agree with Gaussian orthogonal ensemble (GOE) predictions, and mid-spectrum eigenstates have Shannon entropies close to the GOE benchmark. In particular, we can extract the full spectrum of CP drums with up to $100$ sites and of CB drums with up to $84$ sites. Our results establish constrained lattice models with subsystem symmetries as a tractable laboratory for studying quantum chaos beyond 1D. 

 These 2D drums have an energy spectrum symmetric around zero energy and exact mid-spectrum zero modes. In this work, we also characterize the degeneracy of these protected zero modes and link them to a lower bound implied by a particular index theorem~\cite{Turner2018pxp1, Turner2018pxp2, Schecter2018}. Our analysis constructs a line operator on a sublattice of the drum's principal diagonals. This operator is motivated by the reflection symmetry about the drum's principal diagonals; it measures the parity of sites on the chosen sublattice along either principal axis. Using this operator, we show that computing the number of zero modes reduces to a classical counting problem of reflection-invariant Fock state configurations with an even or odd number of up-spins on these sites; the imbalance between these yields a bound on the zero modes. In the 2D drums, substantial cancellations between opposite signs explain why the observed zero-mode counts can be much smaller than $\sqrt{\mathcal D}$, where $\mathcal D$ is the Hilbert-space dimension of the corresponding drum. This contrasts with the \(\sqrt{\mathcal D}\) scaling of the quasi-1D wire drum. Our numerical results indicate that the bound saturates the number of zero modes for most of the 2D drums that we consider.

The rest of the paper is organized as follows. In Sec.~\ref{sec:2ddrums}, we briefly review the model introduced in Ref.~\citeonline{Chattopadhyay2023} and then detail the construction of two 2D quantum drums used in this work: CP and CB drums. In Sec.~\ref{sec:drums_symmetry_statistics}, we use the multiple reflection symmetries present in both drums to block-diagonalize the Hamiltonian and obtain all eigenstates for up to $100$ lattice sites in the former and $84$ lattice sites in the latter. In Sec.~\ref{sec:SFF}, we present the spectral form factor, and in Sec.~\ref{sec:Shannon}, we discuss the Shannon entropy of the eigenstates of these drums. We then discuss the nature of the OTOCs for these drums in Sec.~\ref{sec:OTOCs}. We then discuss an index theorem and exact zero modes in the spectrum of both these drums in Sec.~\ref{sec:indextheorem}. We finally conclude in Sec.~\ref{sec:conclusions}.

\section{Model and construction of 2D quantum drums}
\label{sec:2ddrums}

We consider a system of spin-$1/2$ degrees of freedom on a 2D square lattice of dimensions $L\times L$ with open boundary conditions, governed by a constrained
plaquette-flip Hamiltonian introduced in Ref.~\cite{Chattopadhyay2023}. As that work shows, the interplay between local kinetic constraints and subsystem symmetries leads to strong Hilbert-space fragmentation~\cite{Sala2020}, with dynamically disconnected Krylov subspaces represented geometrically as \emph{quantum drums}. Here, we briefly review the model and describe the construction of two classes of extended quantum drums, namely the checkerboard (CB) and close-packed (CB) drums, which form the basis of
our investigation of quantum chaos in 2D.

\subsection{Constrained spin Hamiltonian and quantum drums}
\label{subsec:spin_model}
The Hamiltonian is given by
\begin{eqnarray}
\label{eq:Hdef}
\hat{H}=J\sum_{\square}\mathcal P_{+}
\left(
\sigma^+_{i,j}\sigma^-_{i+1,j}
\sigma^-_{i,j+1}\sigma^+_{i+1,j+1}
+\mathrm{H.c.}
\right)\mathcal P_{+},
\end{eqnarray}
where $J$ is the ring-exchange amplitude which we set to unity, $\sum_{\square}$ indicates sum over plaquettes, and $\mathcal P_{+}$ enforces the hard-core constraint on each site $(i,j)$ such that 
\begin{eqnarray}
(\sigma^z_{i,j}+1)(\sigma^z_{i^{'},j^{'}}+1)=0. 
\label{eq:nncondition}
\end{eqnarray}
This condition prohibits the occupation of any of the nearest-neighbor sites $(i^{'},j^{'})$ of $(i,j)$ by an up-spin once $\sigma^z_{i,j}=+1$. Here $\sigma^{\alpha}_{i,j}$ for $\alpha=x,y,z$ represent spin-$1/2$ Pauli matrices at site $(i,j)$, $\sigma_{i,j}^{\pm} = (\sigma^x_{i,j} \pm i \sigma^y_{i,j})/2$, and the lattice spacing has been set to unity. The up- and down-spins correspond to $\sigma^z_{i,j}=+1$ and $\sigma^z_{i,j}=-1$, respectively, on sites $(i,j)$. The elementary dynamical process flips the four spins around a plaquette
according to
\begin{equation}
\begin{matrix}
\uparrow & \downarrow\\[-2pt]
\downarrow & \uparrow
\end{matrix}
\quad\longleftrightarrow\quad
\begin{matrix}
\downarrow & \uparrow\\[-2pt]
\uparrow & \downarrow
\end{matrix},
\label{eq:plaquette_flip}
\end{equation}
provided that the resulting configuration satisfies the nearest-neighbor
constraint given by Eq.~\ref{eq:nncondition}. All other local spin configurations remain unaffected by the
plaquette-flip operator. An important property of the Hamiltonian is the existence of subsystem
symmetries corresponding to conservation of the total $z$ component of
spin along each row and column. These subsystem conservation laws impose strong restrictions on the
allowed spin dynamics. However, even after resolving all such
symmetries, the Hilbert space generally decomposes into additional
dynamically disconnected Krylov subspaces.

Starting from a product state $|\psi_0\rangle$ in the $\sigma^z$ basis, the
corresponding Krylov subspace is defined as
\begin{equation}
\mathcal K(\psi_0)=\operatorname{span}
\left\{|\psi_0\rangle,\hat{H}|\psi_0\rangle,\hat{H}^2|\psi_0\rangle,\ldots\right\}.
\label{eq:krylov_span}
\end{equation}
The dynamical evolution within such a fragment can be represented
geometrically in terms of connected collections of elementary plaquettes
on which spin-flip processes can occur. These collections constitute
the quantum drums introduced in Ref.~\cite{Chattopadhyay2023}.
The remaining spins that do not belong to any drum are dynamically inactive and provide
shielding regions that separate distinct drums. Consequently, the
dynamics of a quantum drum can be studied independently of other
dynamically disconnected regions of the lattice.

Depending on the initial spin configuration, quantum drums can exhibit a
variety of geometries, ranging from isolated flippable elementary plaquettes and
quasi-1D wires to extended 2D structures.
In the present work, we focus on two families of extended 2D
drums, whose construction can be understood in terms of arrangements of
diagonal wires.

\subsection{Wires as elementary building blocks}
\label{subsec:drum_wires}

A particularly useful building block for constructing extended quantum
drums is a \emph{wire}, comprising a sequence of elementary plaquettes
connected through their vertices along a diagonal direction of the
square lattice. Each plaquette supports the spin-flip process shown in
Eq.~\eqref{eq:plaquette_flip}. However, the nearest-neighbor constraint given by Eq.~\ref{eq:nncondition}
prevents arbitrary simultaneous flips of adjacent plaquettes.

For a wire containing $N_p$ plaquettes, the allowed dynamics is
equivalent to that of a 1D PXP chain with $N_p$ sites and
open boundary conditions~\cite{Chattopadhyay2023}. The dimension of its
dynamically connected Hilbert space is therefore
\begin{equation}
\mathcal D_{\mathrm w}(N_p)=F_{N_p+2},
\label{eq:wire_dimension}
\end{equation}
where $F_n$ denotes the Fibonacci numbers satisfying
$F_{n+1}=F_n+F_{n-1}$, with $F_0=0$ and $F_1=1$. All elementary plaquettes that share either a 
vertex or an edge with any of these $N_p$ plaquettes constitute the shielding region of the wire. 
A wire remains an independent drum provided its shielding region does not overlap with those of any of the neighboring drums.

More complicated drums can be constructed by arranging several such
wires adjacent to one another so that their shielding regions overlap to form 
bigger non-wire type drums. Two particularly interesting
arrangements are the CB and CP drums, which we
describe below.

\subsection{Checkerboard (CB) and close-packed (CP) quantum drums}
\label{subsec:2ddrums}

\begin{figure}[ht]
    \centering
    \begin{subfigure}[b]{0.4\textwidth}
        \centering
        \includegraphics[width=1.0\textwidth]{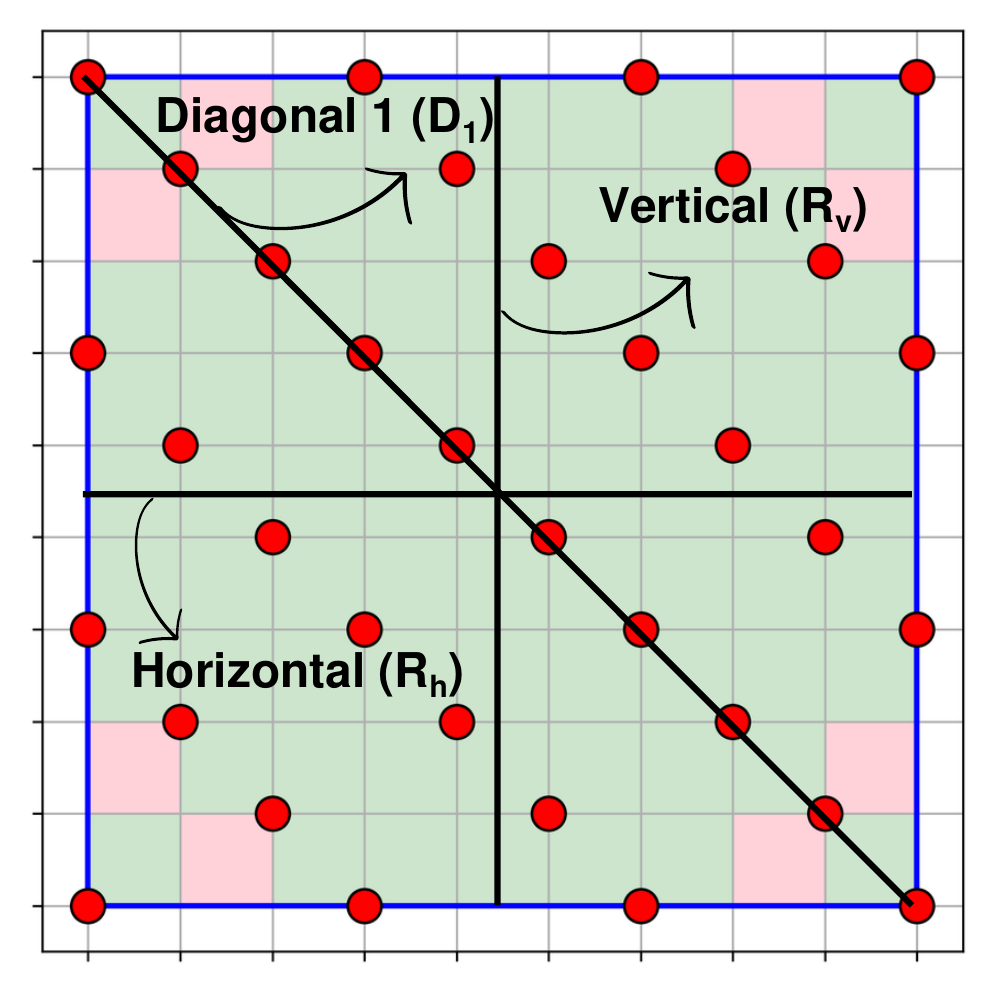}
        \caption{}
        \label{fig:1a}
    \end{subfigure}
    \hspace{20mm}
    \begin{subfigure}[b]{0.4\textwidth}
        \centering
        \includegraphics[width=1.0\textwidth]{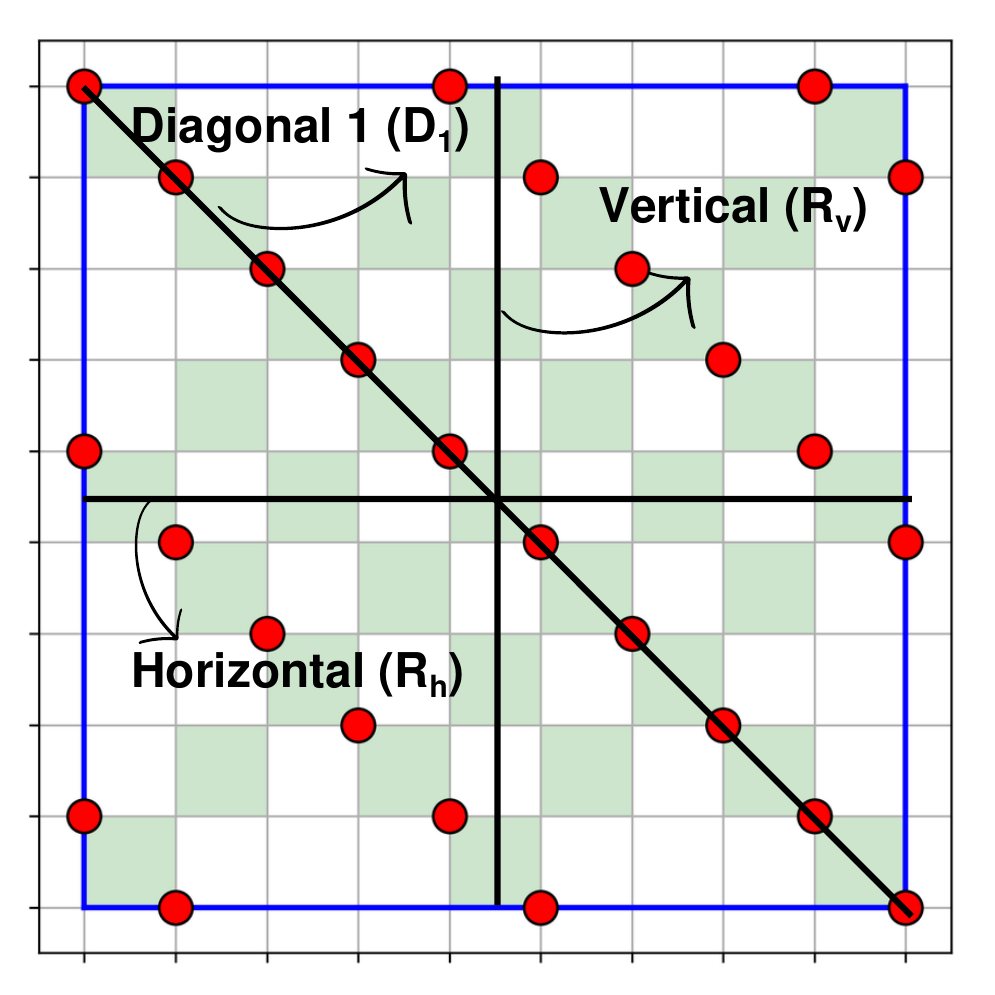}
        \caption{}
        \label{fig:1b}
    \end{subfigure}
    \caption{Spatial structures of the (a) close-packed (CP) and (b) checkerboard (CB) quantum drums on $10 \times 10$ square lattices. The background colors indicate the dynamical activity of individual plaquettes across the Fock states belonging to each drum. Green plaquettes participate in at least one allowed ring-exchange process, with both diagonal occupation patterns occurring in different Fock states. Pink plaquettes exhibit only one diagonal occupation pattern throughout the dynamically accessible Fock space and therefore never undergo a flip, while unshaded plaquettes have neither diagonal simultaneously occupied in any Fock state and do not need to be considered as part of a drum. The reference state is shown for both drums, with up-spins denoted by filled red circles. In both constructions, the up-spins of the first wire lie along the principal diagonal, with subsequent wires arranged symmetrically on either side. The separation between adjacent wires is $3\sqrt{2}/2$ for CP drums and $2\sqrt{2}$ for CB drums, in units of the lattice spacing. We also show the three reflection axes used to block-diagonalize the Hamiltonian for both drums.}
\end{figure}

For this work, we consider two families of 2D quantum drums, referred to as \textit{close-packed} (CP) (Fig.~\ref{fig:1a}) and \textit{checkerboard} (CB) (Fig.~\ref{fig:1b}), respectively. The construction of both quantum drums starts by choosing an appropriate reference product state
$|\psi_0\rangle$ in the $\sigma^z$ basis. In each case, $|\psi_0\rangle$ is defined by placing up-spins (indicated by filled circles in red in Fig.~\ref{fig:1a} and Fig.~\ref{fig:1b}) along 
the diagonals of parallel wires on an $L \times L$ grid, and down-spins on all other lattice sites. The diagonal of the longest wire is placed along the principal 
diagonal of the $L \times L$ grid, and the remaining wires are arranged symmetrically on either side. In the 
CP case, adjacent wires are separated by $\tfrac{3}{2}\sqrt{2}$ lattice units (Fig.~\ref{fig:1a}), while 
in the CB case the separation is $2\sqrt{2}$ units (Fig.~\ref{fig:1b}). Under this convention of equidistant parallel wires, we call a single up-spin at a corner of the square grid a "wire" for a CB drum, as shown explicitly in Fig.~\ref{fig:1a}. These two nonequivalent choices of the reference product state in Fig.~\ref{fig:1a} and Fig.~\ref{fig:1b} belong to dynamically disconnected sectors of the Hilbert 
space. Fig.~\ref{fig:1a} and Fig.~\ref{fig:1b} show the resulting quantum drum structures emerging from these two reference states. Uncolored elementary plaquettes do not belong to the corresponding quantum drum, while green (pink) plaquettes indicate that the two up-spins can occupy both (only one of the) diagonals of the corresponding plaquette during unitary quantum dynamics generated by $\hat{H}$ (Eq.~\ref{eq:Hdef}). 

Starting from an initial reference state $|\psi_0\rangle$ in the $\sigma^z$ basis, we generate the dynamically accessible Fock states using a recursive "tree" construction \cite{Chattopadhyay2023}. The initial configuration constitutes the root of the tree, designated as level $0$. All allowed single plaquette flips acting on $|\psi_0\rangle$ generate the configurations at level $1$. The procedure is then repeated for every configuration at the newly generated
level, producing further Fock states at successive levels of the tree. An essential feature of this construction is identifying configurations that can be reached through different sequences of plaquette flips from the reference state. At each stage, every generated configuration is compared with the set of previously encountered Fock states. A genuinely new configuration is added to the basis, whereas a configuration already present in the basis
is recorded separately in a duplicate list, together with the sequence of plaquette flips that leads to it along the new path. This avoids multiple counting of identical Fock states while retaining information about the different paths connecting them.

To organize the recursive construction, we associate a flip history with each path in the tree. In the unidirectional construction, a plaquette that has already been flipped along a given path is not flipped back at a subsequent level. Thus, each forward step corresponds to flipping an additional plaquette relative to the reference configuration. This convention eliminates immediate backtracking and organizes the accessible configurations into successive levels. A configuration from which no further forward flip is possible constitutes a terminal node of the tree, although it may still be connected to configurations at earlier levels through the action of $\hat{H}$ (given that $\hat{H}$ is Hermitian).

The generation procedure terminates when no further distinct Fock states can be obtained. The resulting set of configurations,
\begin{equation}
\mathcal{F}
=
\left\{
|f_1\rangle,|f_2\rangle,\ldots,
|f_{\mathcal{D}}\rangle
\right\},
\end{equation}
with $|f_1\rangle=|\psi_0\rangle$, forms the basis of the
dynamically connected Krylov fragment associated
with the initial state. Its Hilbert space dimension
is denoted by $\mathcal{D}$. The corresponding
Hilbert space dimensions for the close-packed
and checkerboard drums on different $L\times L$
lattices are summarized in
Table~\ref{tab:hsd_comparison}. As shown in Ref.~\cite{Chattopadhyay2023}, $\mathcal{D}$ of CB and CP quantum drums grow exponentially with the number of lattice sites, with asymptotic scalings $(\mathcal D_{\mathrm{CB}}\sim\varphi^{L^2/4})$ and $(\mathcal D_{\mathrm{CP}}\sim\varphi^{L^2/6})$, respectively, where $(\varphi=(1+\sqrt5)/2)$ is the golden ratio, when $L \gg 1$. Thus, although both drum geometries support exponentially large Krylov fragments, the CB exhibits a larger exponential growth rate than its CP counterpart. However, this trend appears only for $12 \times 12$ square grids and larger on finite grids (Table~\ref{tab:hsd_comparison}). 

Once the complete set of accessible Fock states has been generated, the spatial structure of the
corresponding quantum drum can be reconstructed by examining the occupation patterns of each
elementary plaquette across all the configurations in $\mathcal{F}$. We classify the plaquettes into three categories. A plaquette is colored \textit{green} if both diagonal occupation patterns occur among the generated Fock states, indicating that it can participate in ring-exchange processes. A plaquette is colored \textit{pink} if only one of the two diagonals is simultaneously occupied by two up-spins across all generated configurations. Finally, plaquettes for which neither diagonal is ever simultaneously occupied by two up-spins are left unshaded and need not be considered part of the drum. 

Having obtained the complete Fock basis, we construct the Hamiltonian matrix within the corresponding Krylov fragment. Its matrix elements are given by
\begin{equation}
H_{\alpha\beta}
=
\langle f_\alpha|H|f_\beta\rangle
=
\begin{cases}
1, & \text{if } |f_\alpha\rangle
\text{ and } |f_\beta\rangle
\text{ are connected by an allowed flip},\\
0, & \text{otherwise},
\end{cases}
\label{eq:drum_hamiltonian_matrix}
\end{equation}
where the ring-exchange amplitude has been
set to unity.

Since the Hamiltonian is Hermitian, every
connection contributes symmetrically to
the matrix, yielding a real symmetric
Hamiltonian of dimension
$\mathcal{D}\times\mathcal{D}$.
Equivalently, the Hamiltonian is the
adjacency matrix of the Fock-space
connectivity graph of the quantum drum. The resulting Hamiltonian matrices are
subsequently diagonalized to obtain the
many-body eigenvalues and eigenvectors.
These provide the starting point for
our investigation of quantum chaos
and eigenstate thermalization within
the dynamically connected Krylov
fragments of the CP and
CB drums.


\begin{table}[H]
\centering
\small
\setlength{\tabcolsep}{10pt}
\renewcommand{\arraystretch}{1.2}
\begin{tabular}{ccc}
\toprule
\makecell{Grid Size \\ ($L \times L$)} & \makecell{$\mathcal{D}$ \\ (Close-Packed)} & \makecell{$\mathcal{D}$ \\ (Checkerboard)} \\
\midrule
$6 \times 6$  & 89        & 72         \\
$7 \times 7$  & 473       & 273        \\
$8 \times 8$  & 2696      & 1625       \\
$9 \times 9$  & 22530     & 7440       \\
$10\times10$  & 250960    & 231200     \\
$11\times11$  & 2743652   & 2592931    \\
$12\times12$  & 50146287  & 52272725   \\
\bottomrule
\end{tabular}
\caption{Total Hilbert space dimension $\mathcal{D}$ for CP and CB drums on $L \times L$ lattice grids for different grid lengths $L$.}
\label{tab:hsd_comparison}
\end{table}

\section{Symmetry resolution and level-spacing distributions of 2D drums}
\label{sec:drums_symmetry_statistics}

We first resolve the spatial symmetries of the CP and CB drums before examining their spectral correlations. This resolution is essential because combining distinct symmetry blocks
can obscure level repulsion, while combining symmetry-related copies of
a spectrum introduces exact degeneracies. We also identify how chiral
symmetry acts within and between the resulting blocks.

\subsection{Chiral symmetry and spectral pairing}
\label{subsec:drums_chirality}

The constrained plaquette-flip Hamiltonian $H$ (Eq.~\ref{eq:Hdef}) has a chiral symmetry
generated by~\cite{Chattopadhyay2023}, where the chiral operator is defined as 
\begin{equation}
\label{eq:chiral}
    \mathbb{C}= \prod_{i \in \mathrm{odd},j \in \mathrm{odd}} \sigma^z_{i,j}.
\end{equation}
In Eq.~\ref{eq:chiral}, we consider only sites $(i,j)$ where both $i$ and $j$ are odd and belong to the quantum drum (equivalently, we could have considered both $i$ and $j$ even in the equation above). In both cases, we can take the extreme top-leftmost grid position as the origin, with $(i,j)=(0,0)$ (Fig.~\ref{fig:1a} and Fig.~\ref{fig:1b}), to define Eq.~\ref{eq:chiral}. It can then be seen that $\{H, \mathbb{C} \}=0$ which implies that for every eigenstate of $H$ with energy $E>0$, denoted by $|E\rangle$, there exists another eigenstate $|-E\rangle=\mathbb{C}|E\rangle$, with energy $-E$. The zero-energy subspace with $E=0$ is invariant
under $\mathbb{C}$ and admits a basis of eigenstates of $H$ with definite chirality.

Let $\mathcal{N}_{0,+}$ and $\mathcal{N}_{0,-}$ denote the numbers of zero modes with
chirality $+1$ and $-1$, respectively.  Nonzero-energy pairs do not contribute to the trace of $\mathbb{C}$, so that one can write
\begin{equation}
    \mathrm{Tr}(\mathbb{C})=\mathcal{N}_{0,+}-\mathcal{N}_{0,-}
\end{equation}
where the trace is taken within the chosen dynamically connected fragment of either the CP or the CB drum. Spectral pairing alone does not require zero modes: a nonzero chiral
index $|\mathrm{Tr} (\mathbb{C})|$ supplies the lower bound. 

While the full spectrum of both drums has $E \leftrightarrow -E$ symmetry, resolving it into smaller blocks using the model's underlying symmetries (see Sec.~\ref{subsec:drums_reflection_sectors}) does not necessarily preserve it. Resolving a symmetry $S$ that commutes (does not commute) with $\mathbb{C}$ keeps (does not keep) $E \leftrightarrow -E$ after symmetry resolution. Using $|\mathrm{Tr}(\mathbb{C}P_S)|$, where $P_S$ projects the Hilbert space to a symmetry sector $S$ can tighten this bound on the number of zero modes by preventing cancellations between
different symmetry sectors~\cite{Schecter2018}, whenever $S$ commutes with $\mathbb{C}$. The detailed counting of the exact zero modes is presented in
Sec.\ref{sec:indextheorem}.

\subsection{Reflection symmetries of CP and CB drums}
\label{subsec:drums_reflection_sectors}

We denote the vertical, horizontal, and diagonal reflections by
$R_v$, $R_h$, and $D_1$, respectively (see Fig.~\ref{fig:1a} and Fig.~\ref{fig:1b}). Given CP and CB drums constructed on $L \times L$ square grids, these three reflections represent global symmetries of the Hamiltonian. $R_v$ and $R_h$ commute with each other since the reflection axes are perpendicular to each other; the diagonal reflection $D_1$ exchanges the horizontal and vertical axes, 
\begin{equation}
\label{eq:reflectionD1}
     D_1 R_v D_1^{-1} = R_h, 
    \qquad 
    D_1 R_h D_1^{-1} = R_v ,
\end{equation}
rather than commuting with each separately. We note here that it is sufficient to consider only one of the diagonal reflections ($D_1$), and not the other one ($D_2$), since $D_2=R_v R_h D_1$.

\begin{figure}[H]
    \centering
    \begin{subfigure}[b]{\textwidth}
        \centering
        \includegraphics[width=0.95\textwidth]{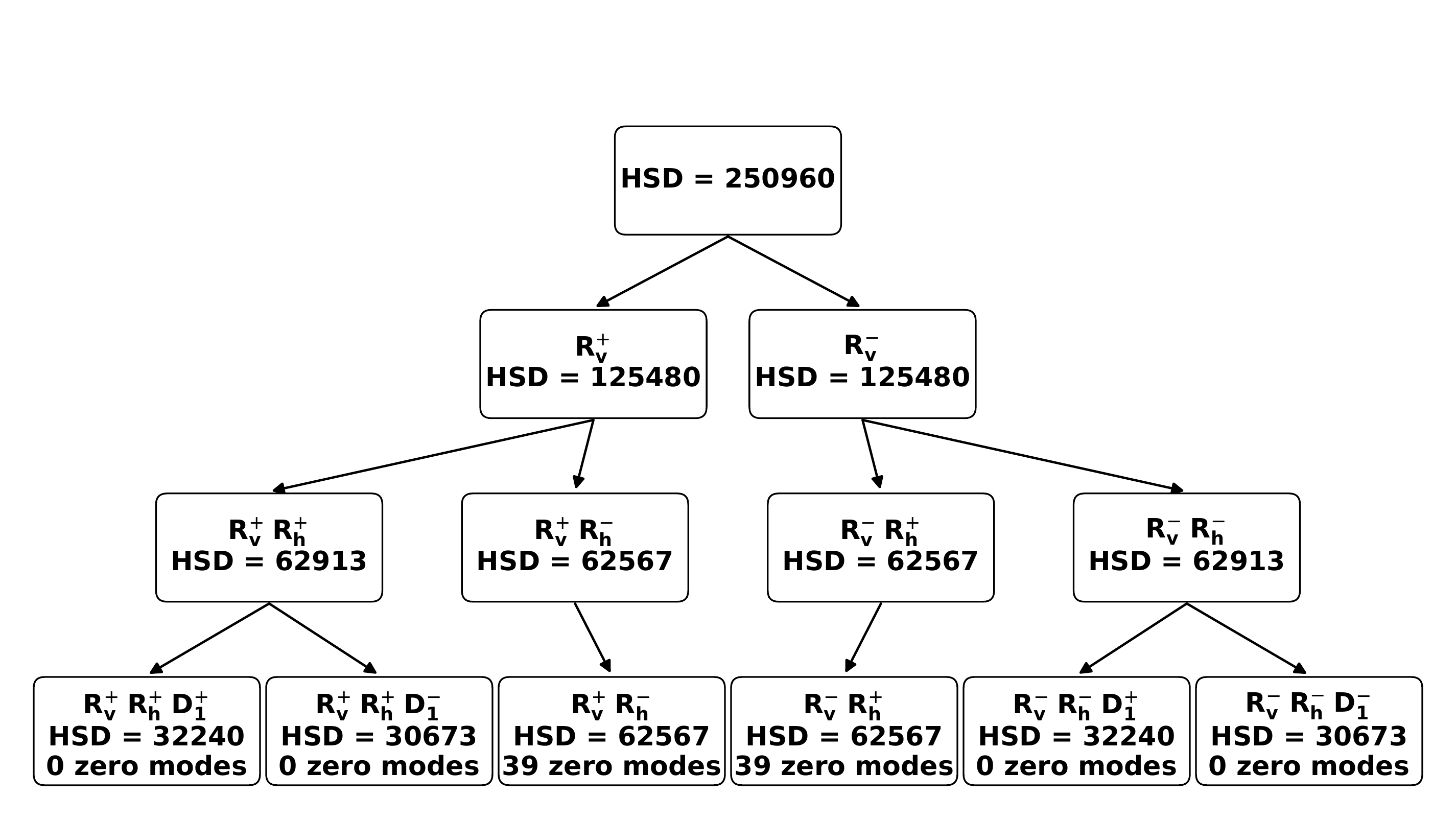}
        \caption{Symmetry resolution tree of the $10 \times 10$ CP drum (Fig.~\ref{fig:1a}).}
        \label{fig:2a}
    \end{subfigure}
    
    \begin{subfigure}[b]{\textwidth}
        \centering
        \includegraphics[width=0.95\textwidth]{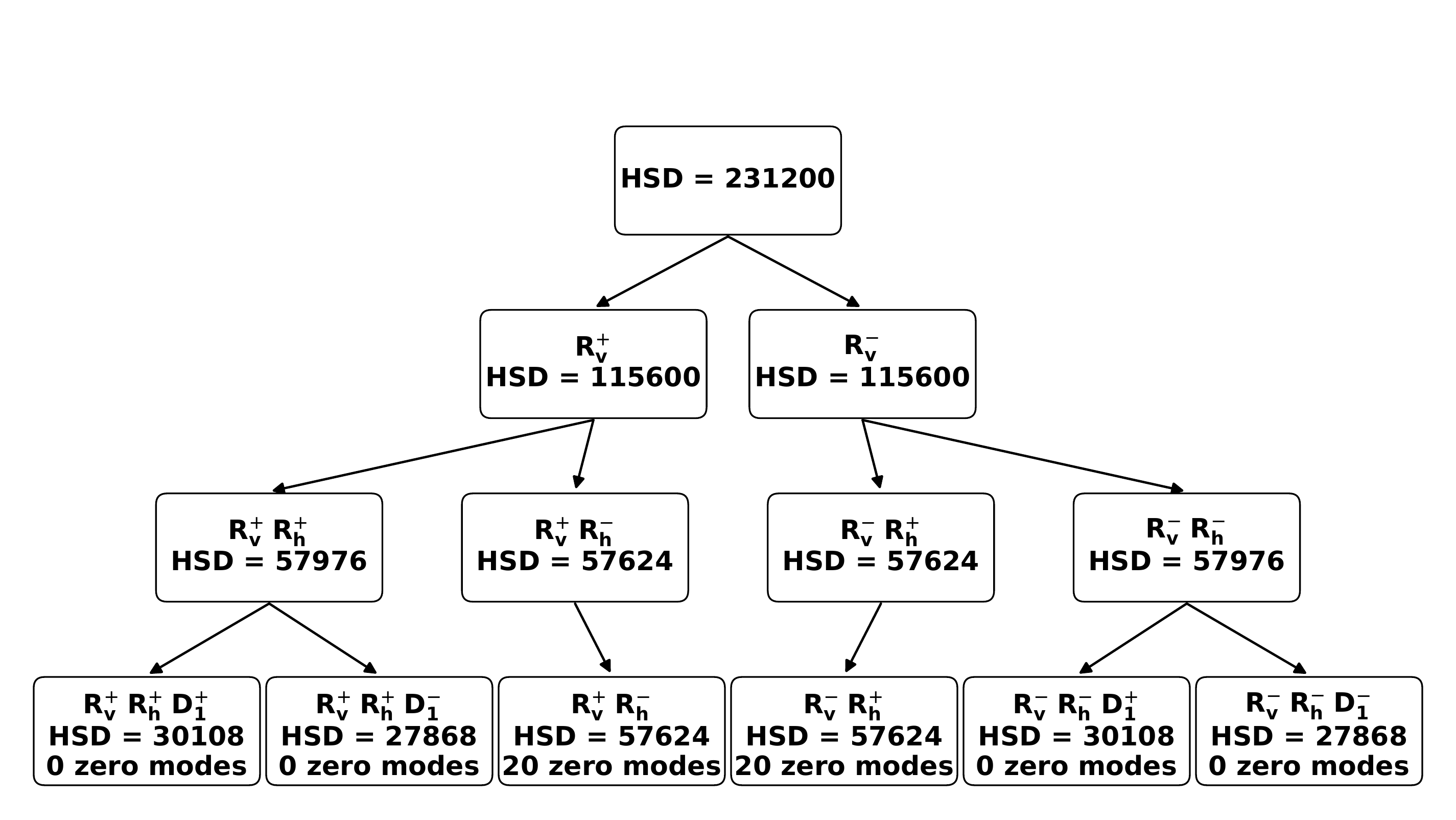}
        \caption{Symmetry resolution tree of the $10 \times 10$ CB drum (Fig.~\ref{fig:1b}).}
        \label{fig:2b}
    \end{subfigure}
    
    \caption{Symmetry resolution trees of the (a) $10 \times 10$ CP drum (Fig.~\ref{fig:1a})
    and (b) $10 \times 10$ CB drum (Fig.~\ref{fig:1b}). Each node represents a symmetry 
    sector characterized by the parities under $R_v$, $R_h$, and $D_1$.}
    \label{fig:gap_ratios}
\end{figure}

The reflection symmetries of the drums with respect to these three axes were used to resolve the Hilbert space into smaller invariant subspaces. This procedure transforms the Hamiltonian into 
a block-diagonal form, labeled by the parities of $R_v, R_h, D_1$, allowing each block to be diagonalized independently. We show the parities of the individual symmetry sectors and their respective dimensions for $10 \times 10$ CP and CB drums in Fig.~\ref{fig:gap_ratios}. In each case, we obtain $6$ symmetry blocks instead of $2^3=8$, since $R_v, R_h, D_1$ do not mutually commute for all parities. The subsystem symmetries along each column and row of the two drums do not need to be resolved separately, since these column/row magnetizations are the same for each Fock state that forms the Hilbert space of these drums. In fact, the individual values of these column/row magnetizations are fixed once a quantum drum is specified~\cite{Chattopadhyay2023}.

From the ED data of the $10 \times 10$ CP (Fig.~\ref{fig:1a}) and CB (Fig.~\ref{fig:1b}) drums, we find that exact zero modes appear exclusively in the "off-diagonal" parity sectors $\{R_v^+, R_h^-\}$ and $\{R_v^-, R_h^+\}$. These two sectors are exchanged under the diagonal reflection $D_1$ and therefore form natural doublets. Within these sectors,the spectrum also displays the characteristic particle-hole-like symmetry $E \leftrightarrow -E$, as well as a nonzero $|\mathrm{Tr}(P_S \mathbb{C})|$, which is responsible for the presence of zero modes. Fig.~\ref{fig:2a} and Fig.~\ref{fig:2b} also indicate the number of zero modes in these symmetry sectors for both drums. 

In contrast, the "diagonal" parity sectors $\{R_v^+, R_h^+\}$ and $\{R_v^-, R_h^-\}$ are 
individually invariant under $D_1$. Their further splitting into $\{R_v^+, R_h^+, D_1^\pm\}$ and $\{R_v^-, R_h^-, D_1^\pm\}$ sub-sectors shows that these blocks do not contain zero modes and do not, on their own, exhibit $E \leftrightarrow -E$ symmetry. However, when appropriately combined, for example by pairing $\{R_v^+, R_h^+, D_1^+\}$ with $\{R_v^-, R_h^-, D_1^+\}$, the $E \leftrightarrow -E$ symmetry is recovered. The same behavior holds for the $\{R_v^+, R_h^+, D_1^-\}$ and $\{R_v^-, R_h^-, D_1^-\}$ pair. 

\subsection{Level spacing ratio distribution and quantum chaos}
\label{subsec:drums_gap_ratios}

We test for quantum chaos in the many-body spectrum using the method used in Ref.~\citeonline{Oganesyan2007}. For this purpose, we consider the largest symmetry-resolved block $\{R_v^+, R_h^-\}$ (we could equivalently use $\{R_v^-, R_h^+\}$) for both the CP and CB drums on a $10 \times 10$ grid. The corresponding Hilbert space dimensions of the largest symmetry-resolved blocks are $\mathcal{D}_S=62567$ and $\mathcal{D}_S=57624$, respectively. For ordered energy levels $E_n$ within this block, we
define the adjacent gaps and their bounded ratio
as~\cite{Oganesyan2007,Atas2013}
\begin{equation}
 s_n=E_{n+1}-E_n,\qquad
 r_n=\frac{\min(s_n,s_{n+1})}{\max(s_n,s_{n+1})},
 \qquad 0\leq r_n\leq1.
 \label{eq:gap_ratio}
\end{equation}
For uncorrelated levels characteristic of integrable models, the distribution
is Poisson,
\begin{equation}
 P_{\rm P}(r)=\frac{2}{(1+r)^2},
 \label{eq:poisson_ratio}
\end{equation}
whereas the Gaussian orthogonal ensemble (GOE) three-level surmise gives~\cite{Atas2013}
\begin{equation}
 P_{\rm GOE}(r)=
 \frac{27}{4}\frac{r+r^2}{(1+r+r^2)^{5/2}}.
 \label{eq:goe_ratio}
\end{equation}

The GOE benchmark is motivated by the reality of the Hamiltonian in the computational basis defined using Fock states in the $\sigma^z_{i,j}$ representation, and by forming appropriate linear combinations of these states with their reflected partners to incorporate the correct parities. 

From the plots of the level-spacing ratio distributions, $P(r)$, of the energy eigenvalues in the symmetry sectors, we observe that these sectors follow $P_{\rm GOE}(r)$ to a very good approximation, indicating the absence of integrability. Such behavior is a hallmark of quantum chaotic systems and provides strong evidence for the thermalizing nature of both drums. In contrast, integrable systems typically exhibit Poisson statistics in their level spacings, reflecting conserved quantities that prevent thermalization. In the following sections, we will also present additional evidence supporting the quantum-chaotic nature of the CP and CB drums.

\begin{figure}[H]
\label{fig:fig3_levelspacingdistribution}
  \centering
  \begin{subfigure}[b]{0.45\textwidth}\centering
    \includegraphics[width=\linewidth]{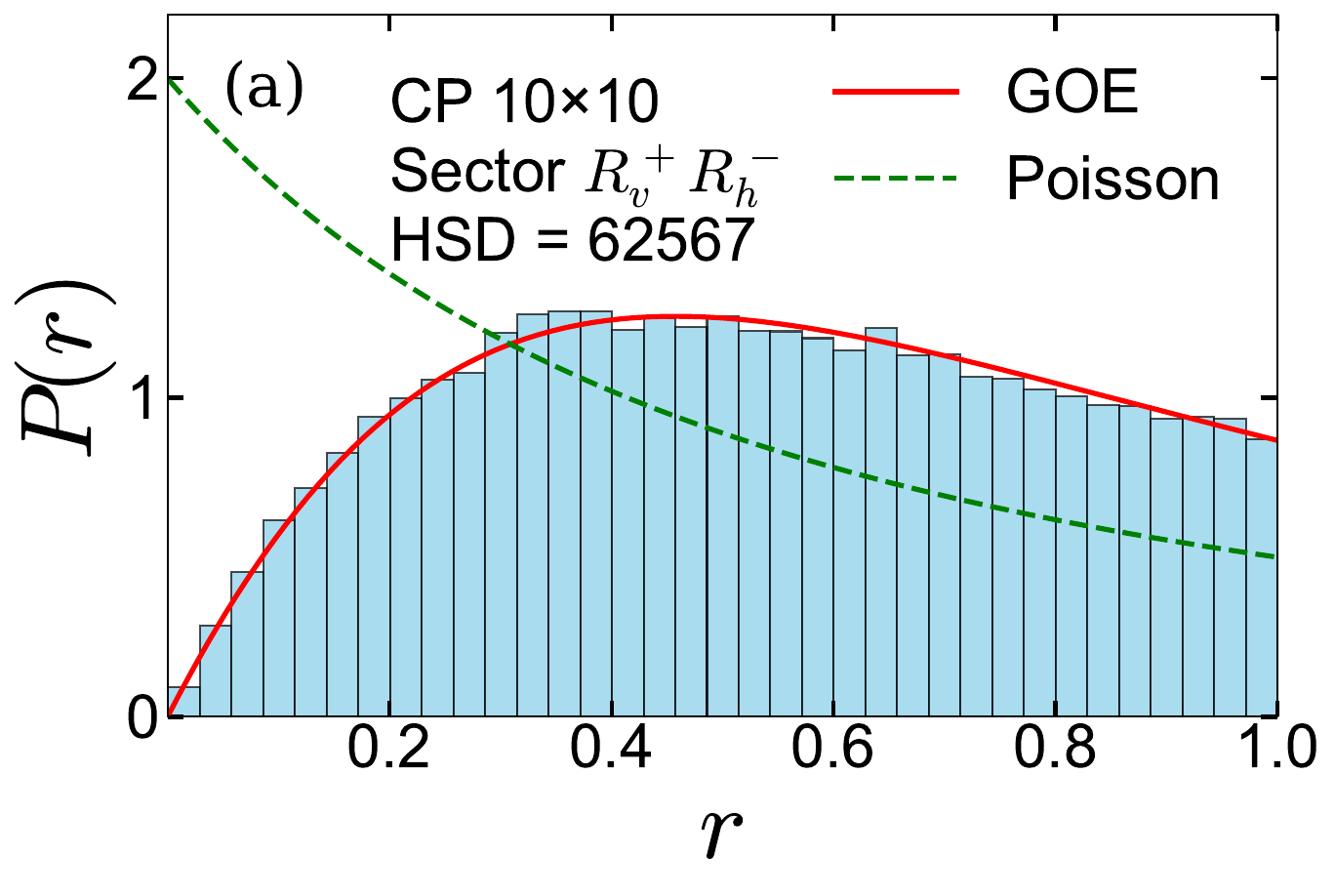}\end{subfigure}\hfill
  \begin{subfigure}[b]{0.45\textwidth}\centering
    \includegraphics[width=\linewidth]{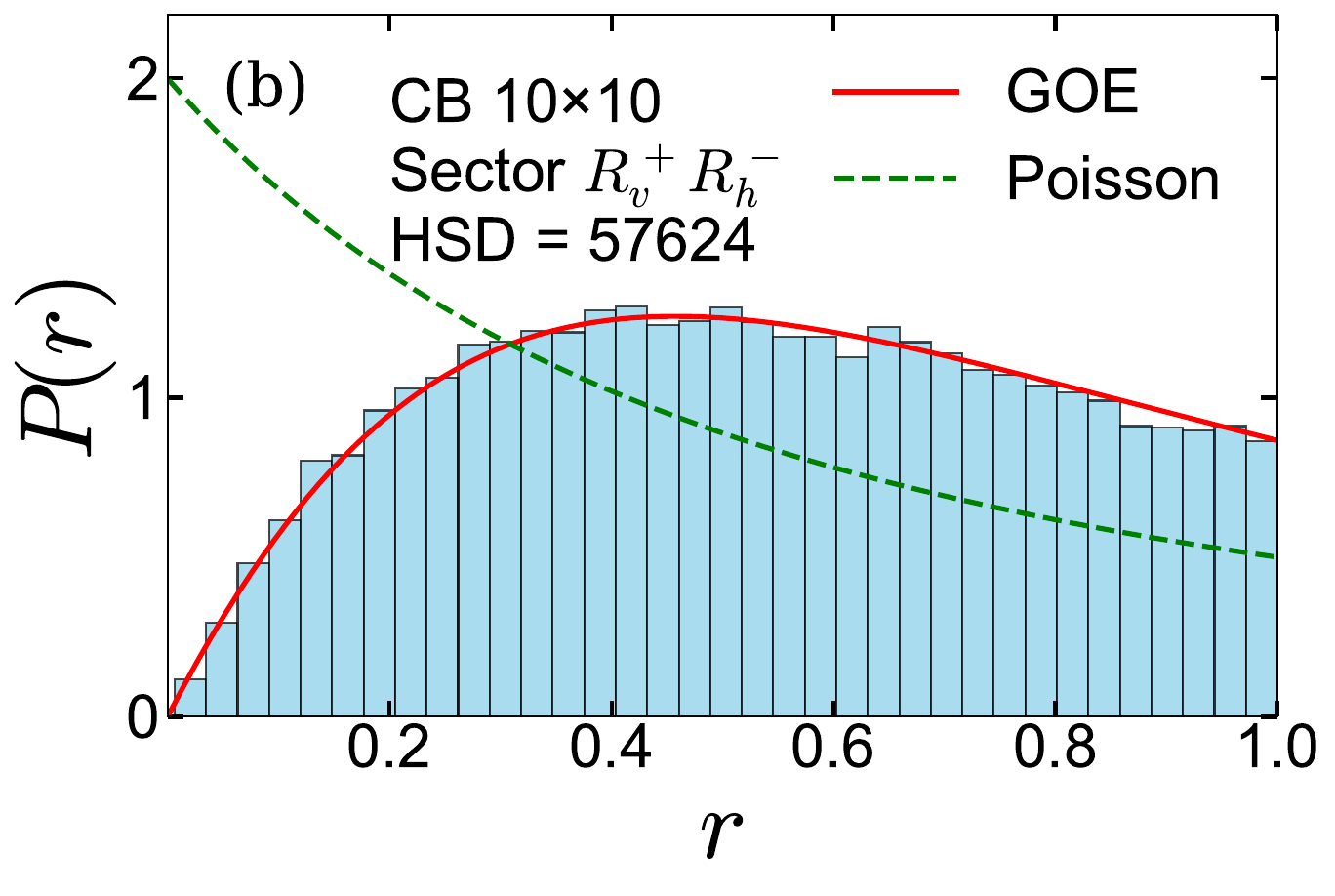}\end{subfigure}
    
\caption{Panels (a) and (b) show the level spacing ratio distribution $P(r)$ versus $r$ of the CP drum (Fig.~\ref{fig:1a}) and the CB drum (Fig.~\ref{fig:1b}) for $10 \times 10$ grids in their largest symmetry sector ($\{R_v^+, R_h^-\}$), respectively. $P_{\rm P}(r)$ (Eq.~\ref{eq:poisson_ratio}) $P_{\rm GOE}(r)$ (Eq.~\ref{eq:goe_ratio}) are shown in both the panels for reference.}
\end{figure}

\section{Spectral Form Factor (SFF)}
\label{sec:SFF}

\begin{figure}[H]
  \centering


  \begin{subfigure}[b]{0.45\textwidth}\centering
    \includegraphics[width=\linewidth]{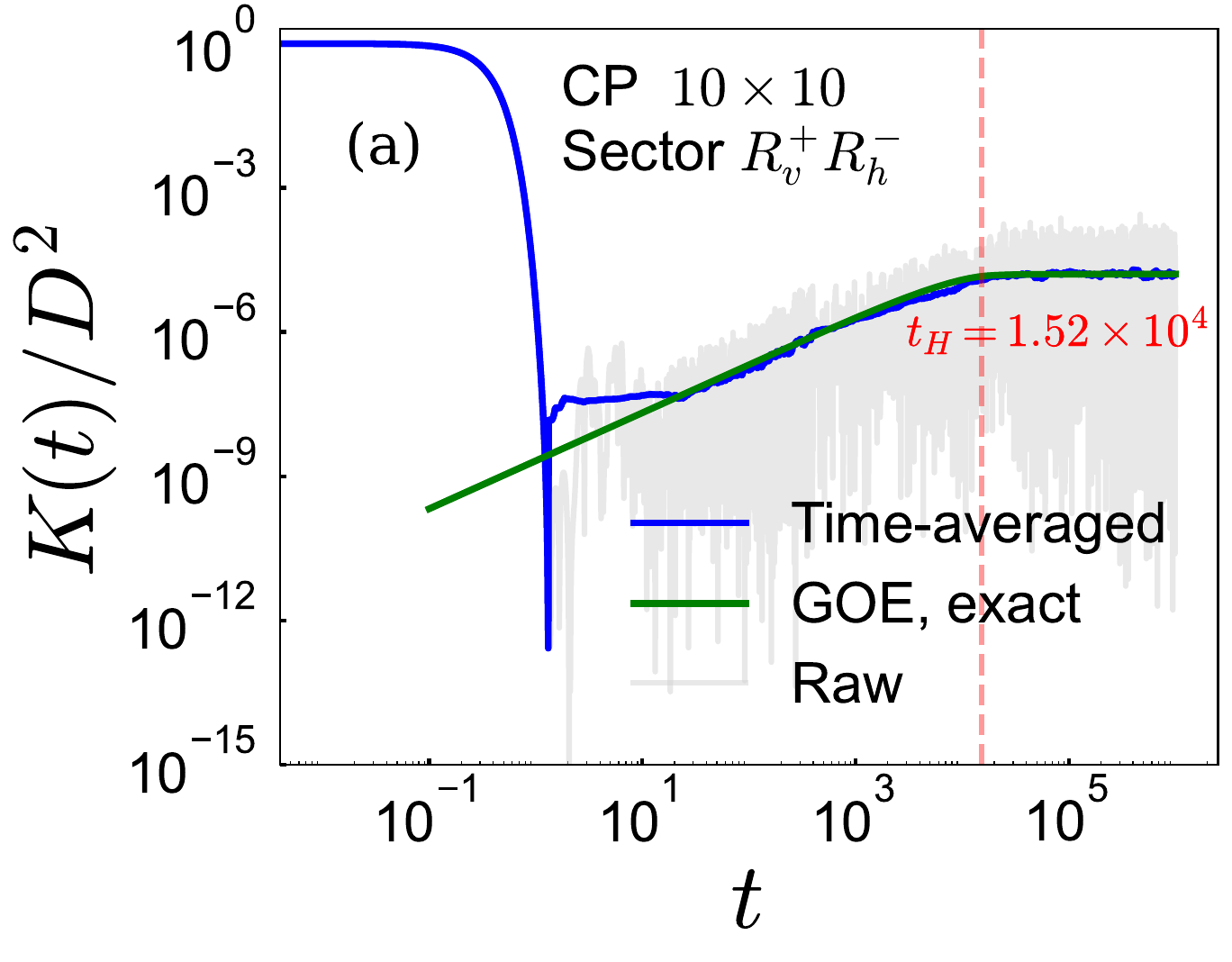}\end{subfigure}\hspace{0.5cm}
  \begin{subfigure}[b]{0.45\textwidth}\centering
    \includegraphics[width=\linewidth]{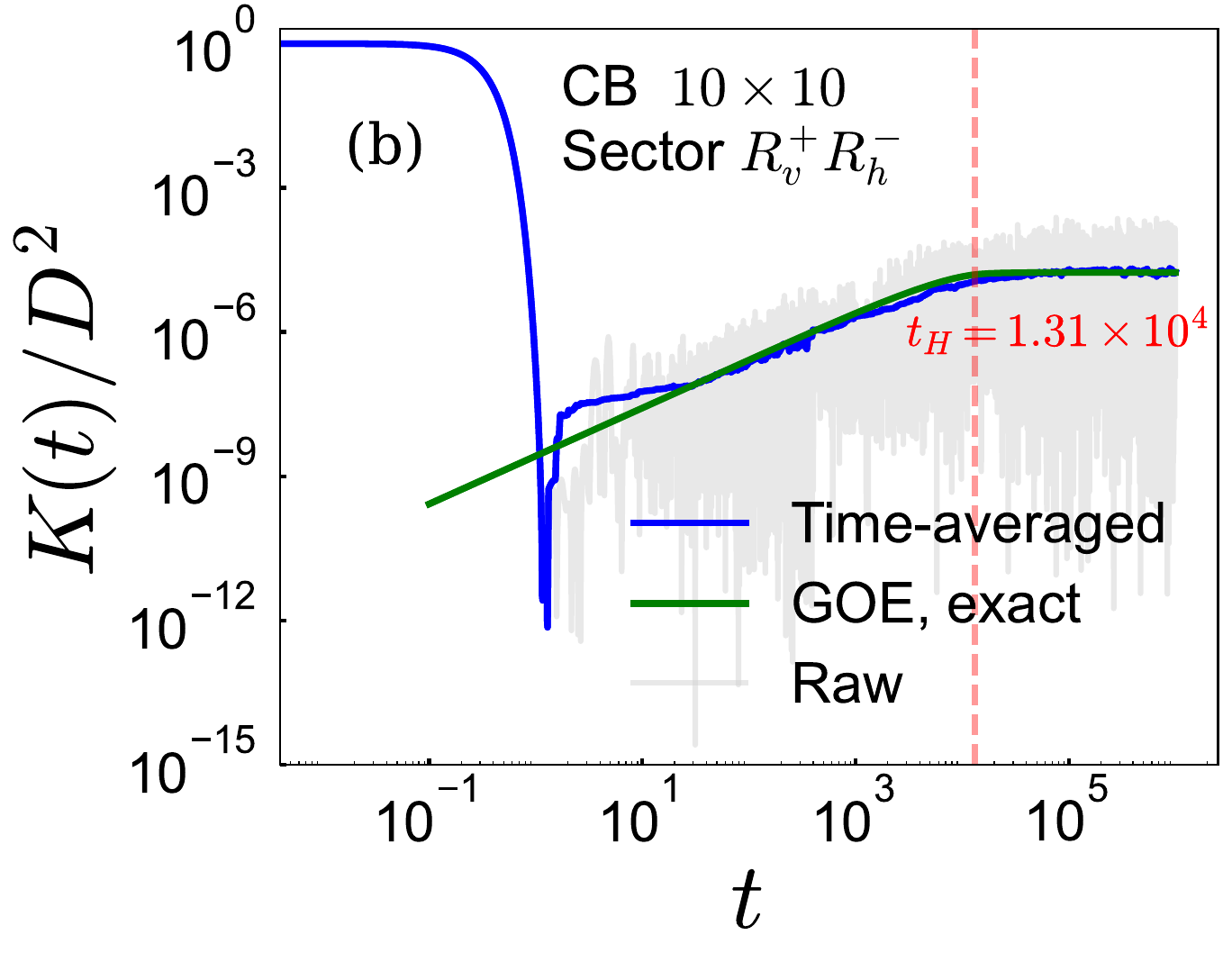}\end{subfigure}

  \caption{Spectral form factor (SFF), $K(t)/D^2$, as a function of time $t$ for the largest symmetry-resolved sector $\{R_v^+, R_h^-\}$ of the $10\times10$ (a) CP and (b) CB quantum drums, with Hilbert-space dimensions $\mathcal{D}_S=62567$ and $\mathcal{D}_S=57624$, respectively. The raw numerical data (gray) and their temporally averaged values (blue) are shown alongside the analytical GOE prediction [Eq.~\ref{eq:SFFGOE}] (green). Temporal averaging suppresses strong SFF fluctuations and reveals the characteristic dip–ramp–plateau structure. The Heisenberg times are $t_H\simeq1.52\times10^4$ (CP drum) and $t_H\simeq1.31\times10^4$ (CB drum), indicated by vertical dashed lines.}
  \label{fig:sff_plots}
\end{figure}

While the level-spacing ratio discussed in Sec.~\ref{subsec:drums_gap_ratios} probes correlations between neighboring energy levels, the spectral form factor (SFF) probes spectral correlations over a much broader range of energy separations. In particular, the emergence of the universal ramp in the SFF is an important signature of quantum chaos and provides access to the characteristic timescale beyond which random-matrix correlations establish themselves~\cite {Cotler2017, Chan2018, Moudgalya2021}. We define the SFF as
\begin{equation}
    K(t) = \left| \sum_{n=1}^{\mathcal{D}_S} e^{-i E_n t} \right|^{2} 
         = \sum_{m,n=1}^{\mathcal{D}_S} e^{-i (E_m - E_n) t},
         \label{eq:SFF}
\end{equation}
for a Hamiltonian with eigenvalues $\{E_n\}$ in a symmetry-resolved sector with Hilbert space dimension $\mathcal{D}_S$. We computed $K(t)$ for various Hamiltonian blocks, and Fig.~\ref{fig:sff_plots} shows the results for the largest block $\{R_v^+, R_h^-\}$ for CP and CB drums on $10 \times 10$ grids.

The SFF of an individual quantum chaotic spectrum is generally not self-averaging and exhibits strong temporal fluctuations that persist even for large $\mathcal{D}$~\cite{Prange1997, Braun2015, MatsoukasRoubeas2023}. This is also evident in the raw $K(t)$ data (shown in gray) for both drums in Fig.~\ref{fig:sff_plots}. To suppress these fluctuations and reveal the underlying universal spectral correlations, we perform temporal averaging using a moving window over a fixed number of neighboring data points (approximately $150$) applied to the concatenated dataset. The time axis was sampled with different resolutions in different regimes, namely
\[
\begin{aligned}
    & 0 \leq t < 3, \ \Delta t = 0.01 & \quad & 3 \leq t < 400, \ \Delta t = 0.1 & \quad & 400 \leq t < 10^3, \ \Delta t = 5 \\
    & 10^3 \leq t < 10^4, \ \Delta t = 10 & \quad & 10^4 \leq t < 10^5, \ \Delta t = 50 & \quad & 10^5 \leq t < 10^6, \ \Delta t = 200
\end{aligned}
\]
to ensure that the effective smoothing corresponds to a narrower window in physical time at early times and a broader window at late times. This procedure faithfully captures both short-time fluctuations and long-time saturation behavior in the SFF, suppresses rapid fluctuations, and resolves the dip--ramp--plateau structure, as shown by the time-averaged data for $K(t)$ (in blue) in both panels of Fig.~\ref{fig:sff_plots}. In these time-averaged $K(t)$ plots in Fig.~\ref{fig:sff_plots}, we observe that both CP and CB drums show rapid SFF fluctuations due to phase interference among discrete energy levels, which the smoothing procedure suppresses. At intermediate times, the SFF develops a clear ramp, reflecting strong eigenvalue correlations. Finally, the SFF saturates to a plateau at long times, consistent with the universal behavior of chaotic, non-integrable systems.

For a chaotic Hamiltonian belonging to the GOE, the universal spectral form factor is known analytically~\cite{Haake2010} and is as follows: 
\begin{equation}
\label{eq:SFFGOE}
K_{\mathrm{GOE}}(t)/\mathcal{D}^2
= \frac{1}{\mathcal{D}}
\begin{cases}
\displaystyle
\frac{2t}{t_H}
- \frac{t}{t_H}
  \log\left(1+\frac{2t}{t_H}\right),
& t \leq t_H,
\\[1em]
\displaystyle
2-\frac{t}{t_H}
  \log\left(
    \frac{\frac{2t}{t_H}+1}
         {\frac{2t}{t_H}-1}
  \right),
& t > t_H.
\end{cases}
\end{equation}
where the Heisenberg time is defined as $t_H =2\pi/\Delta E$, where $\Delta E$ is the mean level spacing. $K_{\mathrm{GOE}}(t)$ is plotted in both the panels of Fig.~\ref{fig:sff_plots} (green curves) by using the corresponding value of $t_H$. The agreement with the GOE prediction at intermediate and late times indicates the emergence of universal random-matrix spectral correlations within the symmetry-resolved Krylov sectors. The characteristic timescale beyond which such correlations become apparent is conventionally identified as the Thouless time, $t_{\mathrm{Th}}$~\cite{Chan2018, Moudgalya2021, Winer2022}. From Fig.~\ref{fig:sff_plots}, the GOE-like ramp begins at $t_{\mathrm{Th}}\sim O(10)$ for both the CP and CB drums. This estimate should be regarded as approximate, given the finite-size effects and temporal averaging employed in the numerical analysis. For $t_{\mathrm{Th}}\lesssim t\lesssim t_H$, the SFF exhibits universal spectral correlations, while for $t\gtrsim t_H$ it approaches the plateau characteristic of a discrete chaotic spectrum. Notably, the Thouless time, estimated to be $t_{\mathrm{Th}}\sim O(10)$, is separated from the Heisenberg time, $t_H\sim O(10^4)$, by approximately three orders of magnitude in both drum geometries, providing a broad temporal window over which universal GOE spectral correlations emerge. These results complement the level-spacing ratio analysis by showing spectral correlations that extend beyond neighboring energy levels.

\section{Shannon Entropy of mid-spectrum eigenstates}
\label{sec:Shannon}
While the level-spacing ratio and spectral form factor provide evidence for quantum chaos through correlations among energy eigenvalues, they do not directly characterize the structure of individual many-body eigenstates. To complement these spectral diagnostics, we examine the Shannon entropy of the eigenstates in the symmetry-resolved Fock-space basis. This quantity measures how delocalized an eigenstate is over the basis configurations belonging to a given dynamically connected Krylov sector~\cite{Borgonovi2016, TorresHerrera2016, Beugeling2018}.

An energy eigenstate within a symmetry-resolved sector of Hilbert-space dimension $\mathcal{D}_S$ can be expanded as
\begin{equation}
|\psi_E\rangle=\sum_{i=1}^{\mathcal{D}_S} C_i(E)\,|f_i\rangle,
\qquad
\sum_i |C_i(E)|^2=1,
\end{equation}
where ${|f_i\rangle}$ denotes the orthonormal basis of the sector. The corresponding Shannon entropy is defined as
\begin{equation}
S_{\mathrm{Sh}}(E)
=
-\sum_{i=1}^{\mathcal{D}_S}
|C_i(E)|^2
\log_2 |C_i(E)|^2 .
\label{eq:shannon}
\end{equation}

The Shannon entropy quantifies the effective number of basis configurations contributing to an eigenstate. It vanishes for a state localized on a single basis configuration and reaches its maximum for a completely uniform superposition, where $|C_i^{(E)}|^2=1/\mathcal{D}_S$. The latter gives
\begin{equation}
S_{\max}=\log_2 \mathcal{D}_S .
\end{equation}

For a quantum chaotic Hamiltonian belonging to the GOE, the eigenvectors behave statistically like random real vectors in the corresponding symmetry-resolved Hilbert space. In the limit of large $\mathcal{D}_S$, their average Shannon entropy approaches~\cite{TorresHerrera2016,Beugeling2018}
\begin{equation}
S_{\mathrm{GOE}}
\simeq
\log_2(0.48\mathcal{D}_S),
\label{eq:sgoe}
\end{equation}
which lies below the maximal value $S_{\max}$ by an approximately constant amount. Thus, the GOE prediction provides a natural benchmark for identifying strongly delocalized eigenstates whose amplitudes are distributed approximately randomly over the available basis configurations.

\begin{figure}[ht]
  \centering
  \begin{subfigure}[b]{0.45\textwidth}
    \centering
    \includegraphics[width=\linewidth, height=7cm, keepaspectratio]{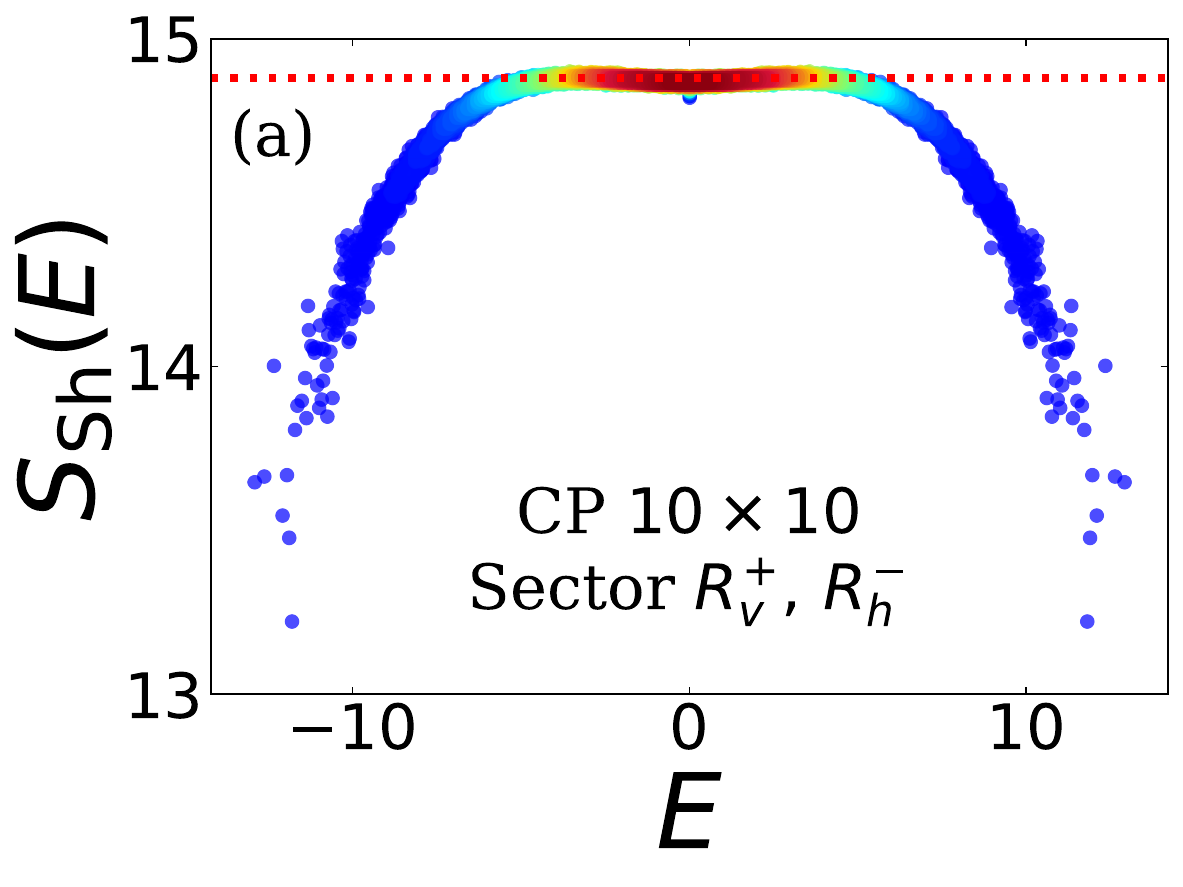}
  \end{subfigure}\hfill
  \begin{subfigure}[b]{0.45\textwidth}
    \centering
    \includegraphics[width=\linewidth, height=7cm, keepaspectratio]{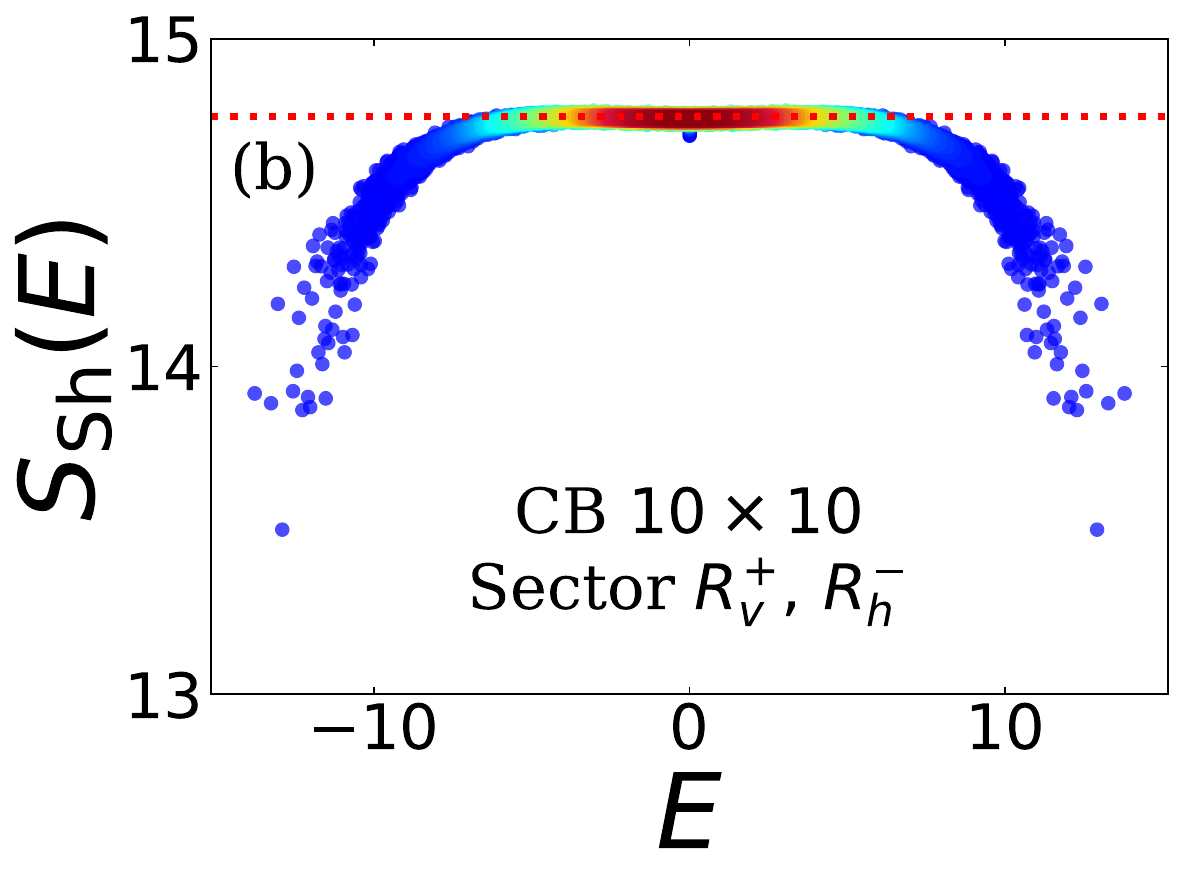}
  \end{subfigure}
 \caption{Shannon entropy $S_{\mathrm{Sh}}(E)$, Eq.~\eqref{eq:shannon}, of all eigenstates in the largest symmetry sector $\{R_v^+, R_h^-\}$ of the $10 \times 10$ (a) CP (with $\mathcal{D}_S=62567$) and (b) CB ($\mathcal{D}_S=57624$) drums. The density of states is indicated by the same color map in both panels,
where warmer colors correspond to higher density of states. Dotted lines in both panels denote the GOE value $S_{\mathrm{GOE}}=\log_2(0.48 \mathcal{D}_S)$, Eq.~\eqref{eq:sgoe}.}
 \label{fig:shannon}
 \end{figure}

Fig.~\ref{fig:shannon} shows the Shannon entropy of all eigenstates in the largest symmetry-resolved sector $\{R_v^+, R_h^-\}$ of the $10\times10$ CP and CB quantum drums, with Hilbert-space dimensions $\mathcal{D}_S=62567$ and $\mathcal{D}_S=57624$, respectively. In both cases, eigenstates near the middle of the many-body spectrum have Shannon entropies close to the GOE prediction, indicating extensive delocalization across the corresponding Krylov sectors. By contrast, eigenstates toward the spectral edges generally have smaller Shannon entropies, reflecting a more restricted distribution of their amplitudes among the available configurations. Such energy-dependent eigenstate delocalization is characteristic of realistic interacting many-body Hamiltonians, unlike full random matrices, for which eigenvector statistics are essentially independent of energy~\cite{TorresHerrera2016, Borgonovi2016}.

The close agreement between the mid-spectrum Shannon entropies and the GOE benchmark provides an eigenstate-based signature of quantum chaos, complementing the GOE level-spacing statistics and the universal spectral correlations revealed by the SFF. Importantly, this agreement indicates random-matrix-like delocalization within the constrained Hilbert space, rather than over the full tensor-product Hilbert space of the underlying spin system. Although Shannon entropy is basis-dependent and does not by itself establish the ETH for local observables~\cite{TorresHerrera2016, Beugeling2018}, the results provide additional evidence that the largest dynamically connected sectors of these 2D constrained models support eigenstates with statistical properties characteristic of quantum-chaotic systems.

\section{Out-of-time-ordered correlators (OTOCs)}
\label{sec:OTOCs}

To complement the spectral and eigenstate diagnostics discussed in the previous sections, we investigate the spatial and initial-state
dependence of operator spreading using out-of-time-order correlators (OTOCs). We compute the OTOCs using local spin operators 
$W_i = \sigma^z_i$ and $V_j = \sigma^z_j$ acting on distinct sites $i$ and $j$. 
The OTOC is defined as
\begin{equation}
\label{eq:Fij}
F^{\psi}_{ij}(t) = \langle \psi | W_i^\dagger V_j^\dagger(t) W_i V_j(t) | \psi \rangle,
\end{equation}
where $|\psi\rangle$ is an initial pure state and 
$V_j(t) = e^{i\hat{H}t} V_j e^{-i\hat{H}t}$ is the Heisenberg evolution of $V_j$. 
For unitary $W_i$ and $V_j$, the OTOC is directly related to the squared commutator
\begin{equation}
C^{\psi}_{ij}(t) = \langle \psi | [W_i,V_j(t)]^\dagger [W_i,V_j(t)] | \psi \rangle 
= 2\big(1 - \mathrm{Re}\,F^{\psi}_{ij}(t)\big).
\label{eq:comm_rel}
\end{equation}
Thus, the decay of $F^{\psi}_{ij}(t)$ from unity signals the growth of the commutator and 
quantifies the degree of operator spreading. An alternative viewpoint is to regard $F^{\psi}_{ij}(t)$ as the overlap between two 
time-dependent states prepared in different operator orderings,
\begin{equation}
F^{\psi}_{ij}(t) = \langle \psi_2(t) | \psi_1(t) \rangle,
\end{equation}
with
\begin{align}
|\psi_1(t)\rangle &= W_i e^{i\hat{H}t} V_j e^{-i\hat{H}t} |\psi\rangle, \nonumber \\
|\psi_2(t)\rangle &= e^{i\hat{H}t} V_j e^{-i\hat{H}t} W_i |\psi\rangle .
\end{align}
In this form, the OTOC directly measures the sensitivity of time evolution to the 
ordering of local perturbations.

The presence of local operators $\sigma_i^z$ and $\sigma_j^z$ in the definition of the OTOCs means that one needs to use the full drum basis to compute these quantities, since different symmetry sectors are connected by these local operators. Thus, we analyze the OTOCs only for CP and CB drums with smaller $\mathcal{D}$ than in the previous sections. More precisely, we use a $9 \times 9$ grid CP drum with $\mathcal{D}= 22530$ (see first row of Fig.~\ref{fig:CP_OTOC}) and a $10 \times 10$ grid CB-II drum with $\mathcal{D} = 6728$ (see first row of Fig.~\ref{fig:CB_OTOC}), where corner wires on both ends are missing compared to a CB drum on the same grid (Fig.~\ref{fig:1b}). For both drums, we identify distinct early-, mid-, and 
late-time regimes in the OTOC dynamics, and we compute these for different initial Fock states. We further present an analytic understanding of the early- and late-time behavior of the OTOCs using two different approaches, which are explained in detail later. 

\subsection{Numerical Results for OTOCs}
\label{subsec:otoc-numerical}

\begin{figure}[H]
  \centering

  \begin{tabular}{@{}c@{\hspace{0.02\textwidth}}c@{}}

    \makebox[0.49\textwidth][c]{%
      \raisebox{-0.5\height}{%
        \includegraphics[width=0.30\textwidth]
        {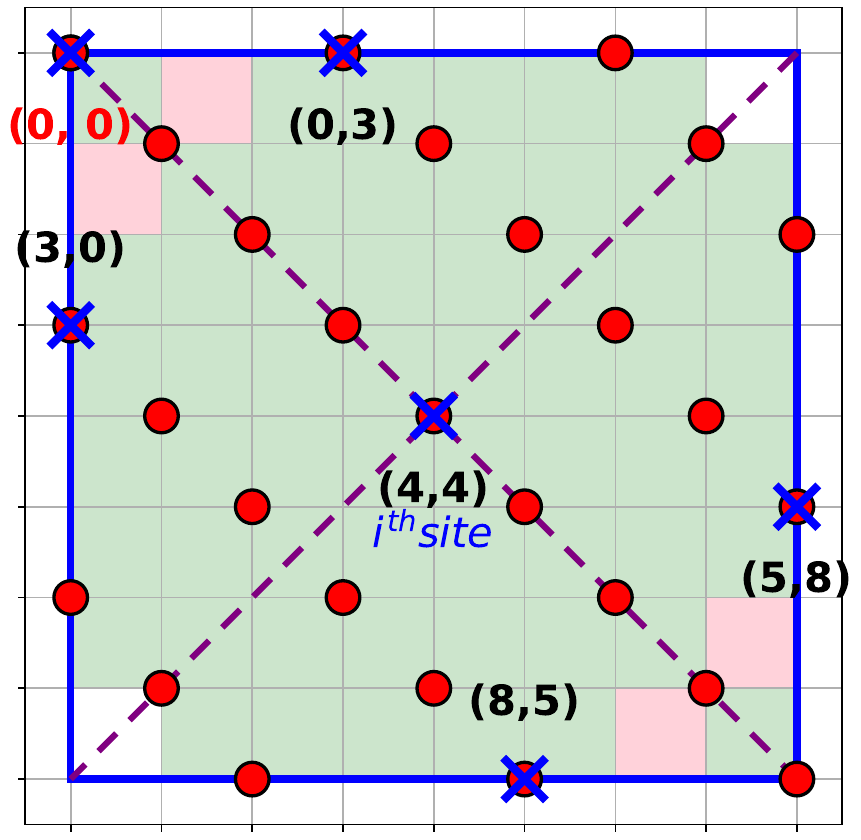}}}
    &
    \makebox[0.49\textwidth][c]{%
      \raisebox{-0.5\height}{%
        \includegraphics[width=0.30\textwidth]
        {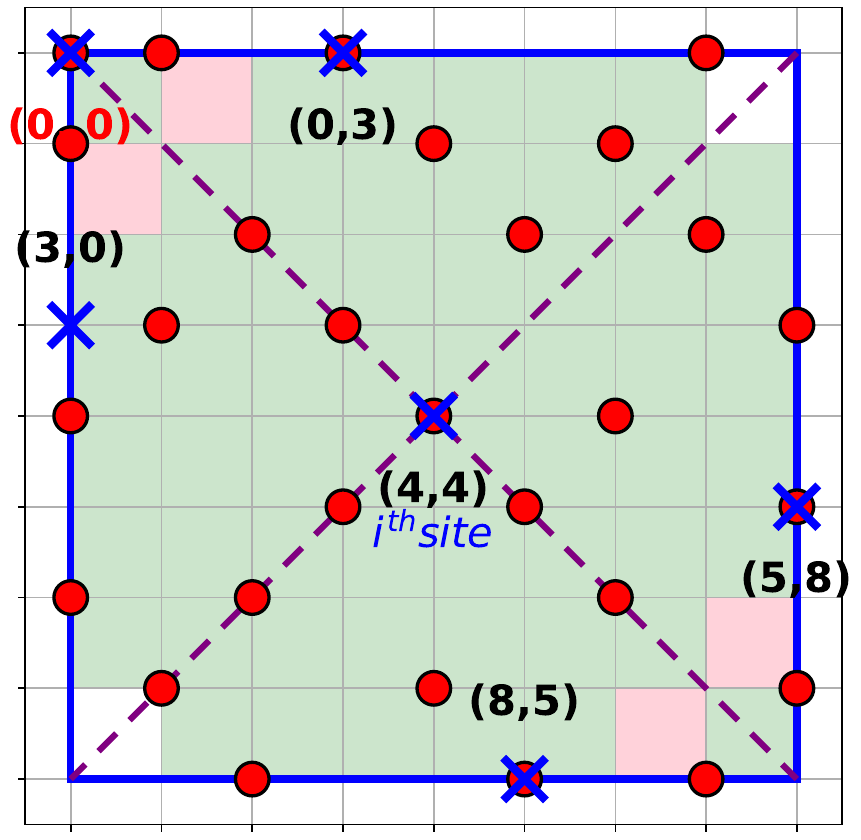}}}
    \\[0.1cm]

    (a) & (b) \\[0.3cm]

    \raisebox{-0.5\height}{%
      \includegraphics[width=0.49\textwidth]
      {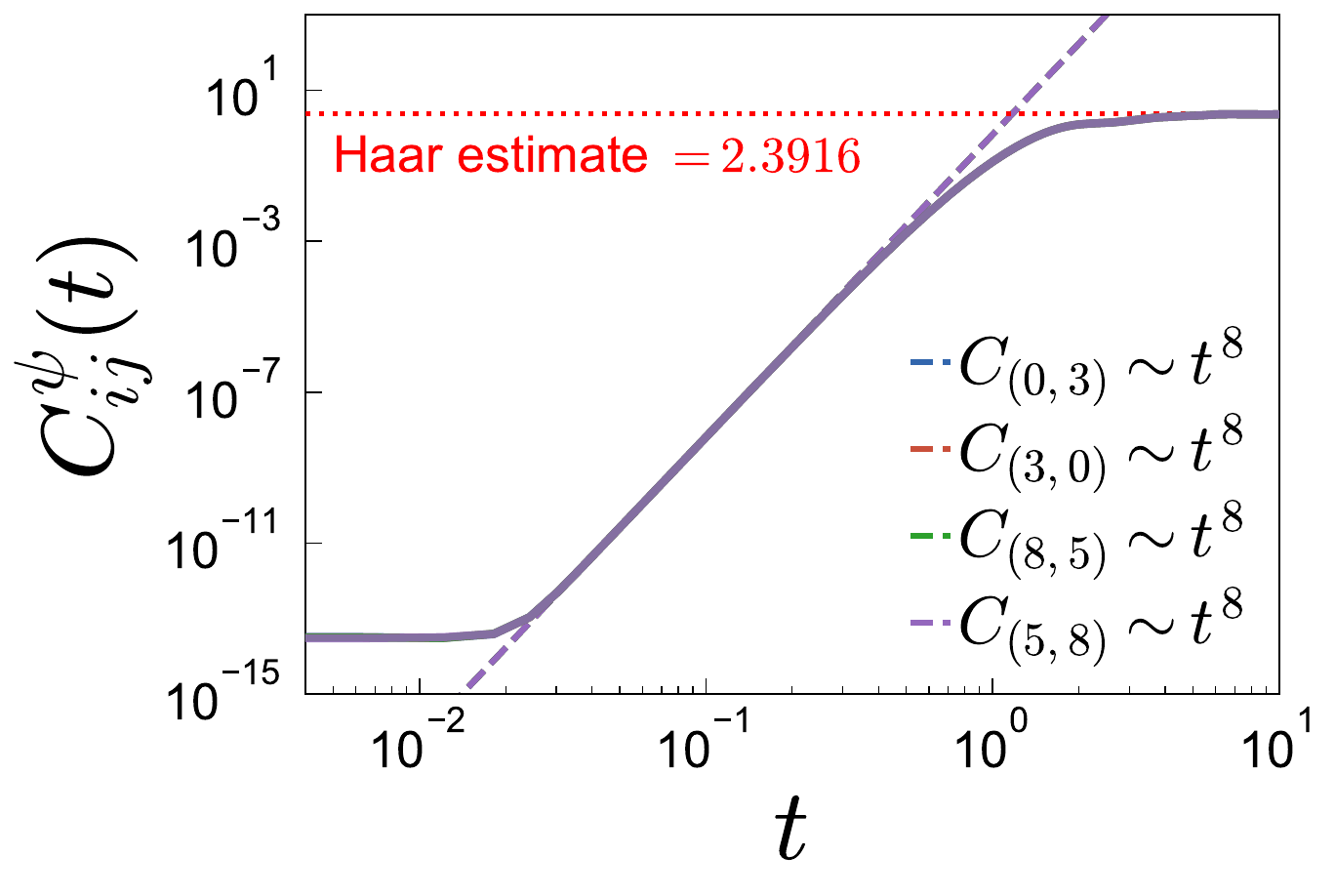}}
    &
    \raisebox{-0.5\height}{%
      \includegraphics[width=0.49\textwidth]
      {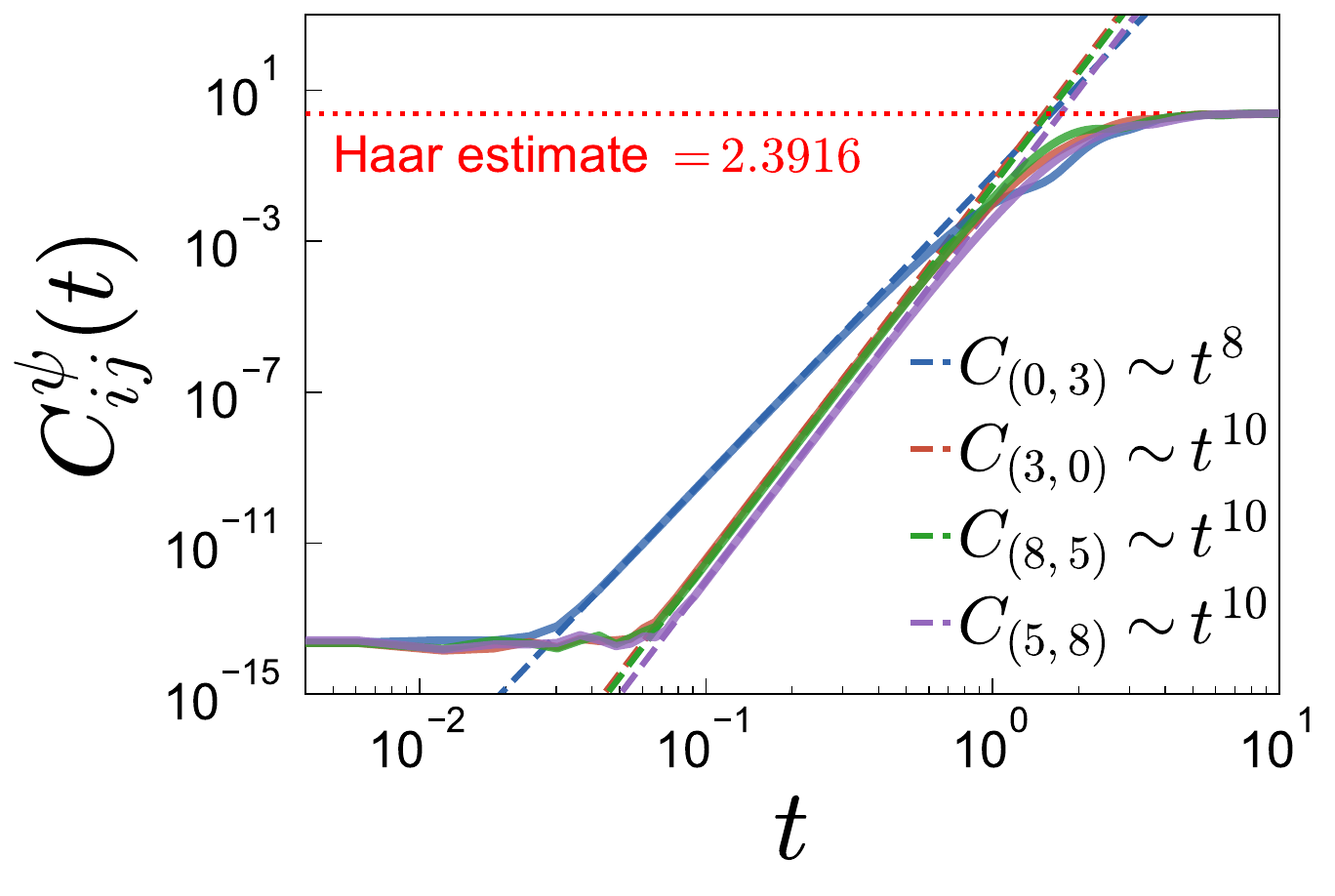}}
    \\[0.1cm]

    (c) & (d) \\[0.3cm]

    \raisebox{-0.5\height}{%
      \includegraphics[width=0.40\textwidth]
      {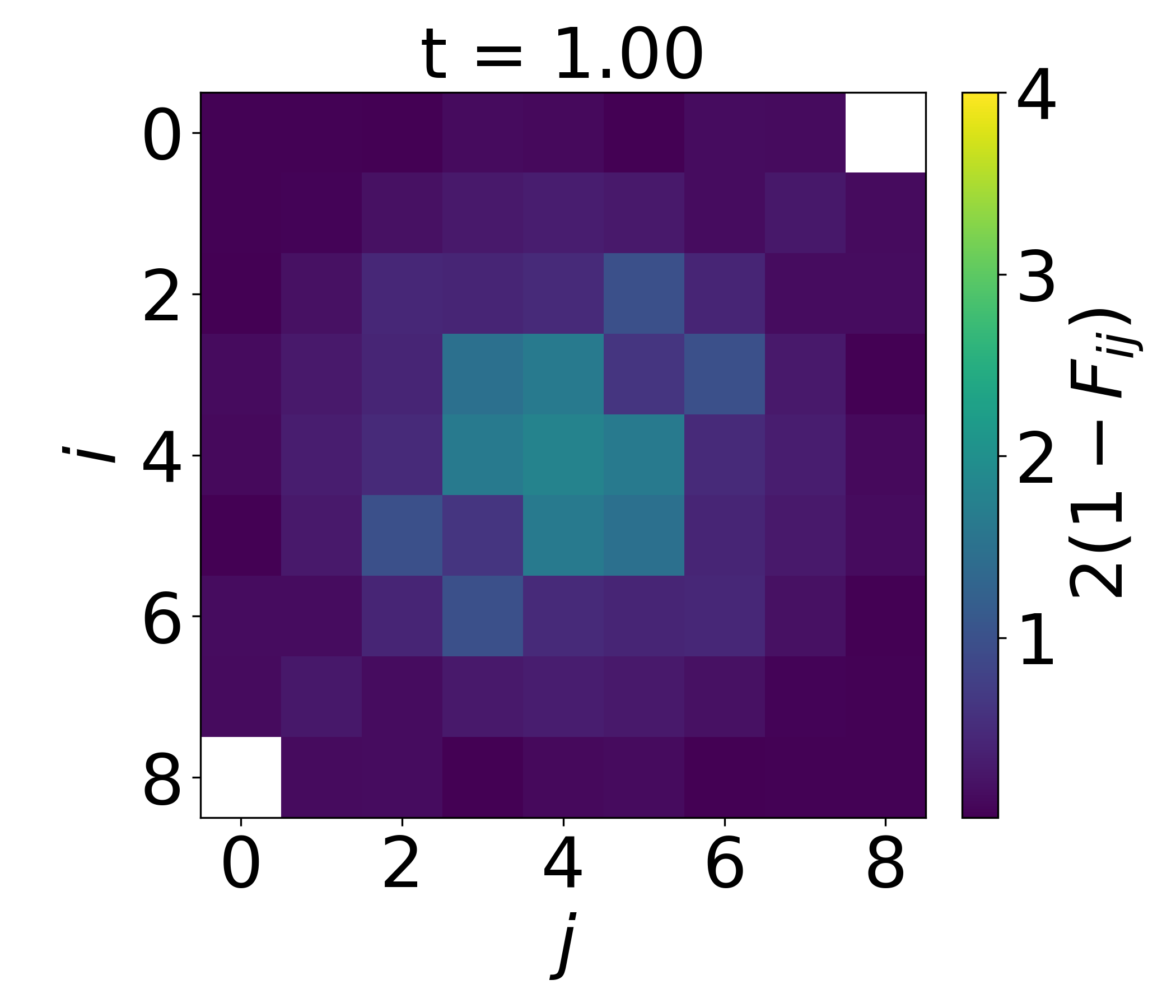}}
    &
    \raisebox{-0.5\height}{%
      \includegraphics[width=0.40\textwidth]
      {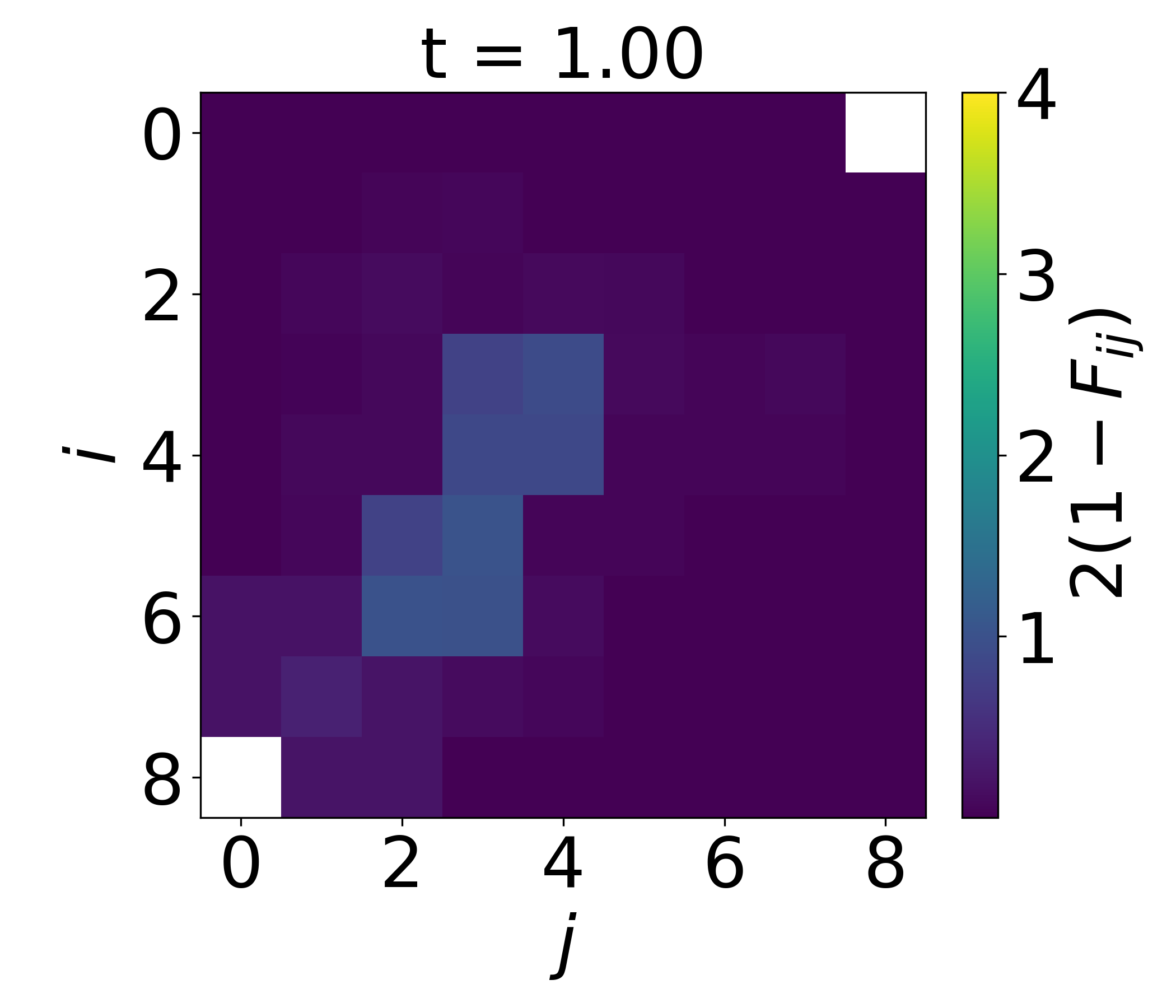}}
    \\[0.1cm]

    (e) & (f) \\[0.3cm]

    \raisebox{-0.5\height}{%
      \includegraphics[width=0.40\textwidth]
      {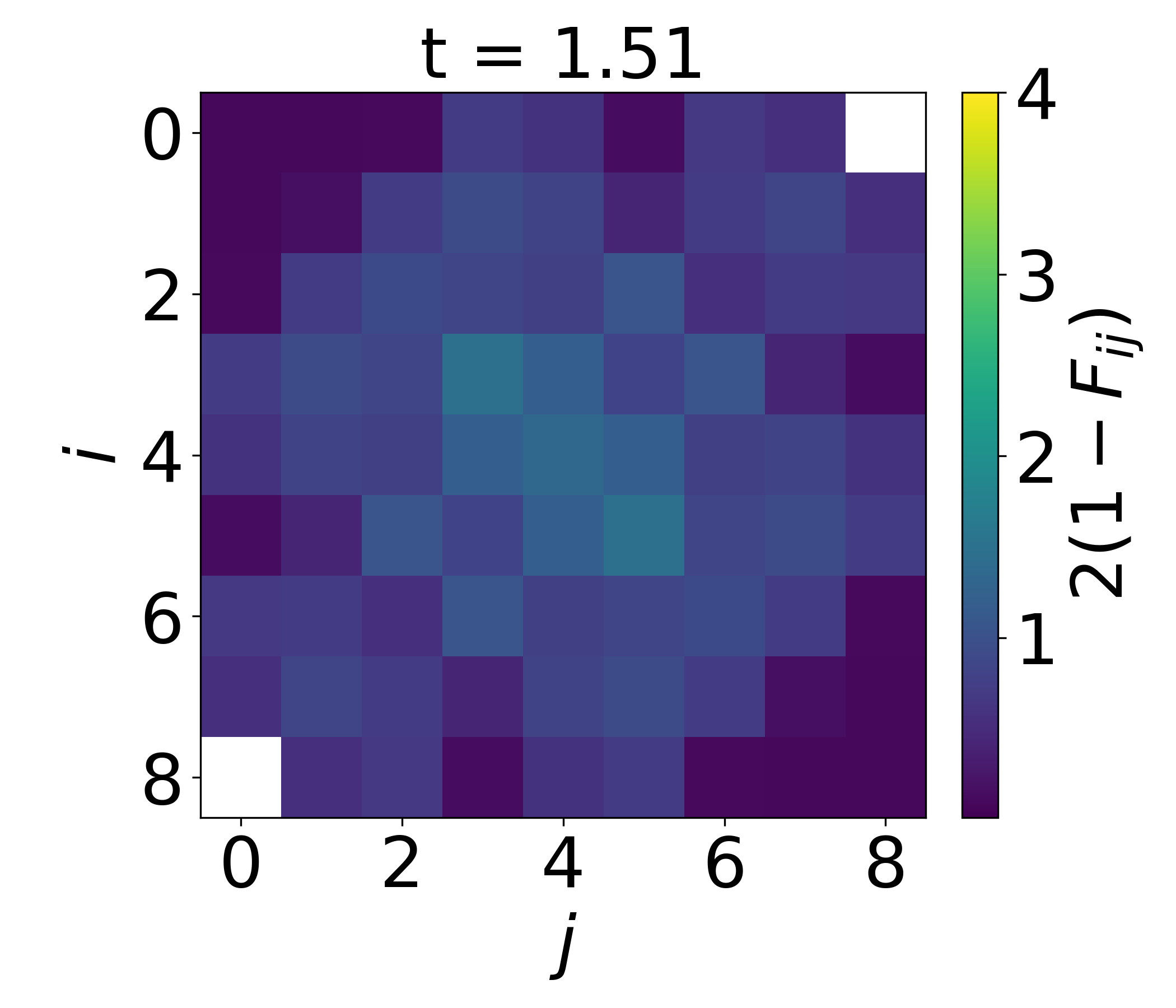}}
    &
    \raisebox{-0.5\height}{%
      \includegraphics[width=0.40\textwidth]
      {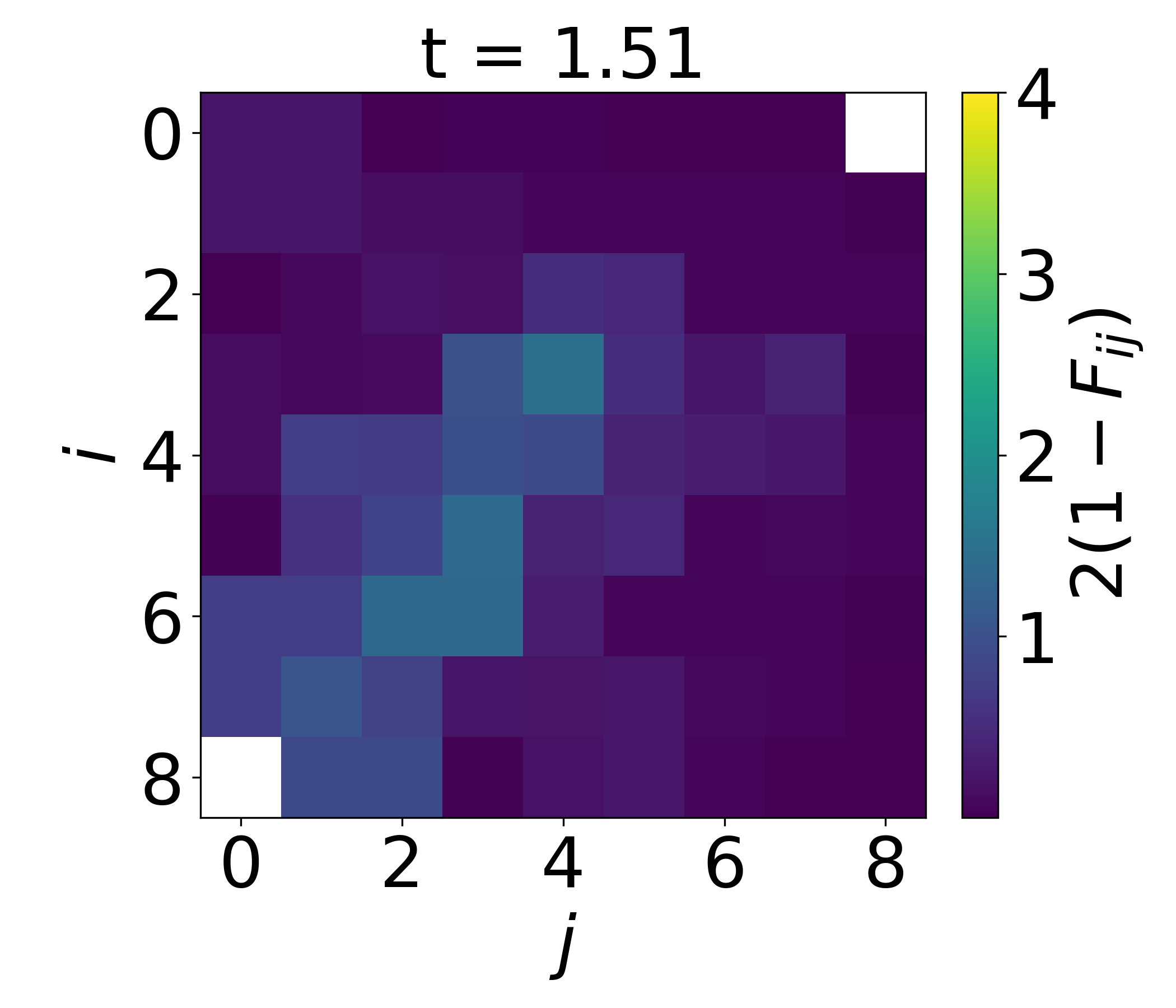}}
    \\[0.1cm]

    (g) & (h)

  \end{tabular}

  \caption{Panels (a) and (b) show two initial Fock 
  configurations of the $9\times9$ CP drum. 
  Panels (c) and (d) display their respective
  state-resolved OTOCs, while panels (e)--(h) show
  the corresponding spatial patterns at
  representative times.}

  \label{fig:CP_OTOC}

\end{figure}

\begin{figure}[H]
  \centering

  \begin{tabular}{@{}c@{\hspace{0.02\textwidth}}c@{}}

    \makebox[0.49\textwidth][c]{%
      \raisebox{-0.5\height}{%
        \includegraphics[width=0.30\textwidth]
        {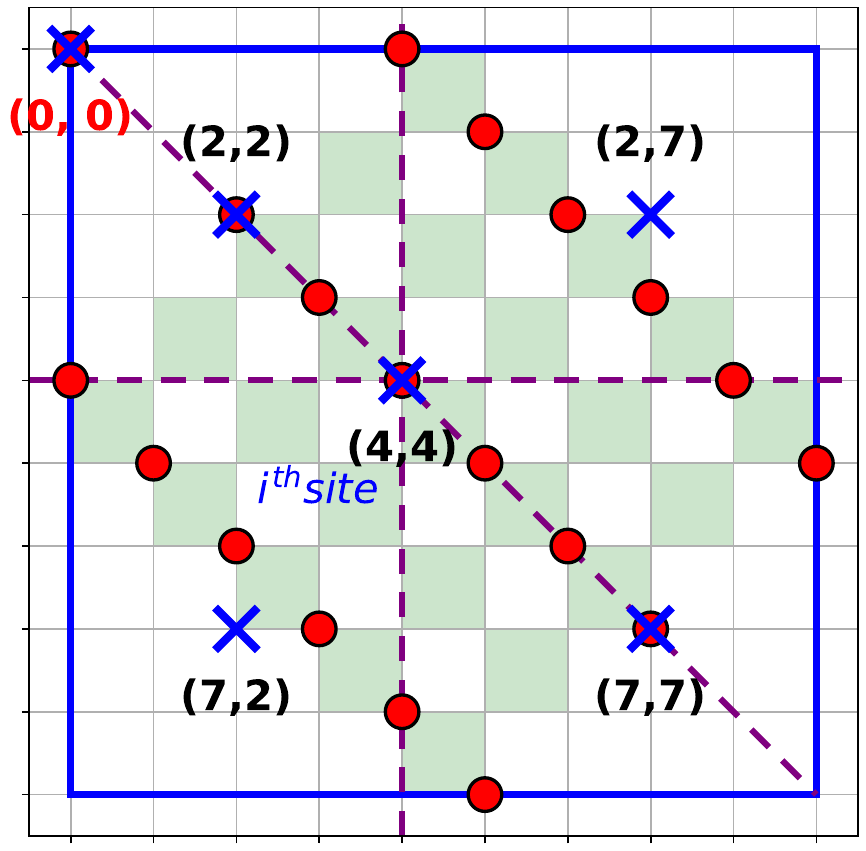}}}
    &
    \makebox[0.49\textwidth][c]{%
      \raisebox{-0.5\height}{%
        \includegraphics[width=0.30\textwidth]
        {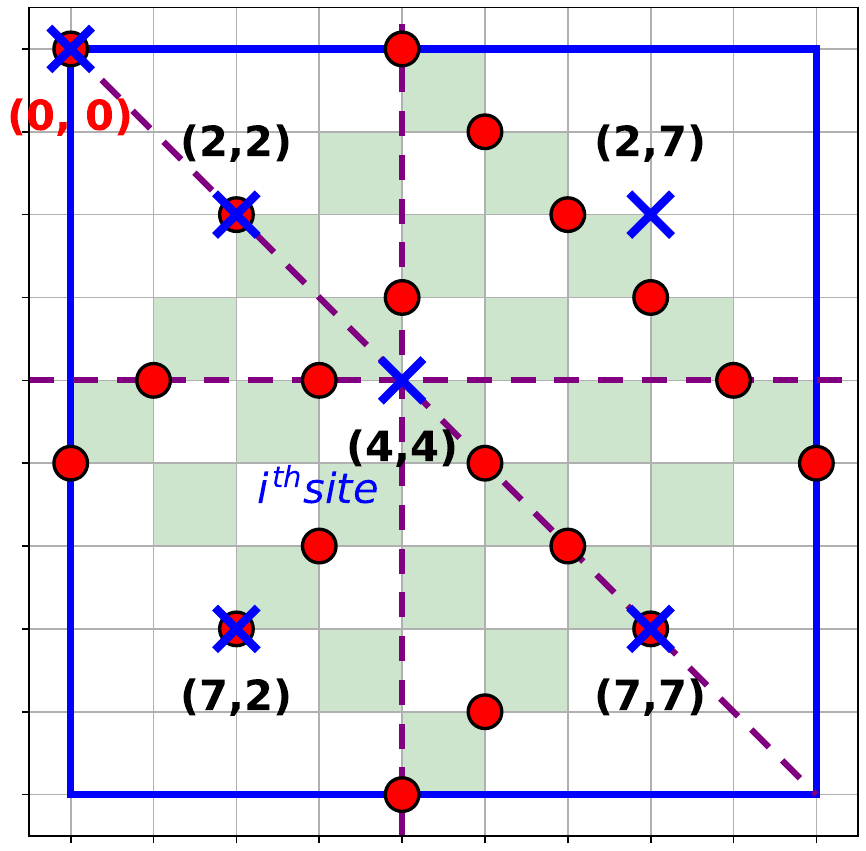}}}
    \\[0.1cm]

    (a) & (b) \\[0.3cm]

    \raisebox{-0.5\height}{%
      \includegraphics[width=0.49\textwidth]
      {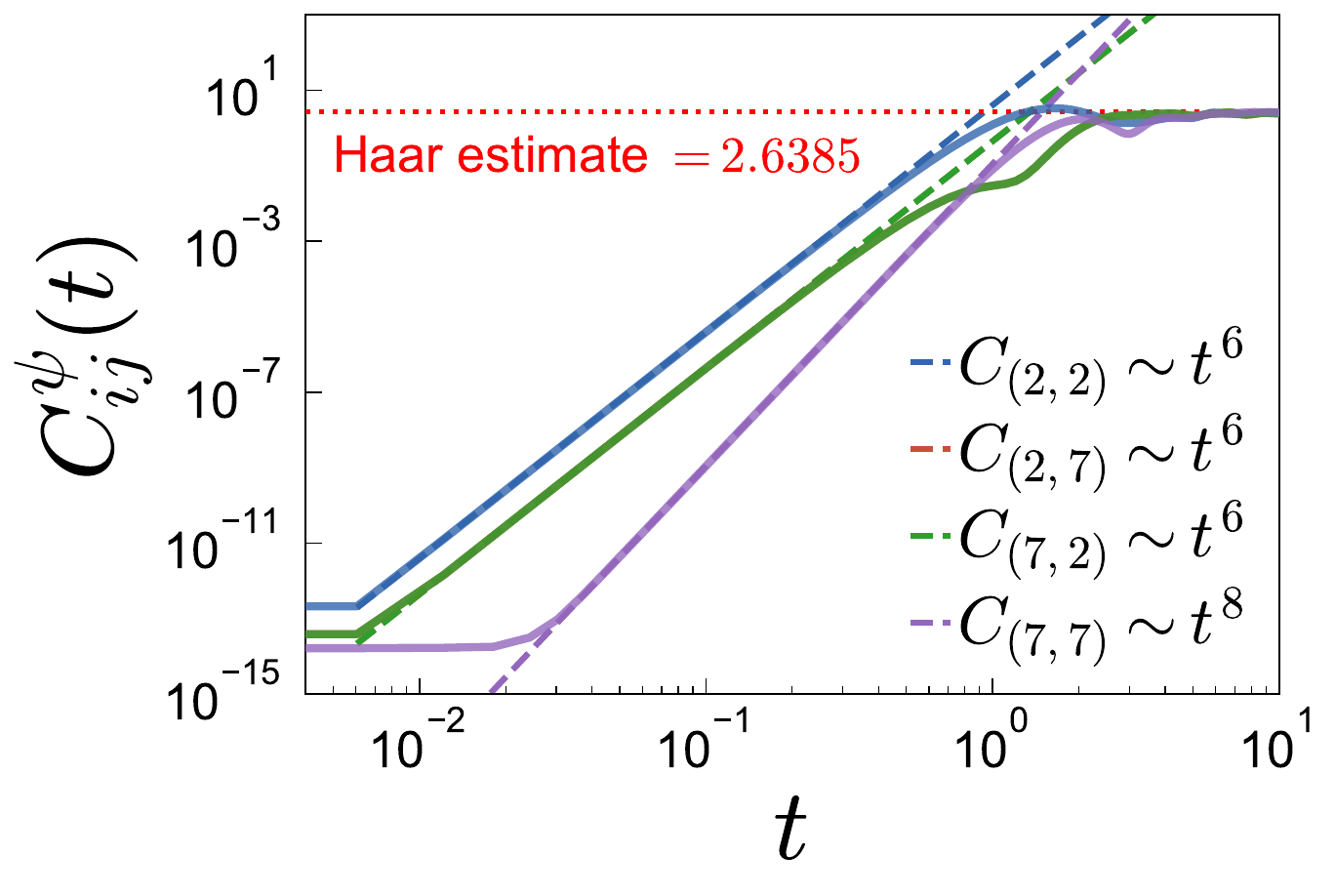}}
    &
    \raisebox{-0.5\height}{%
      \includegraphics[width=0.49\textwidth]
      {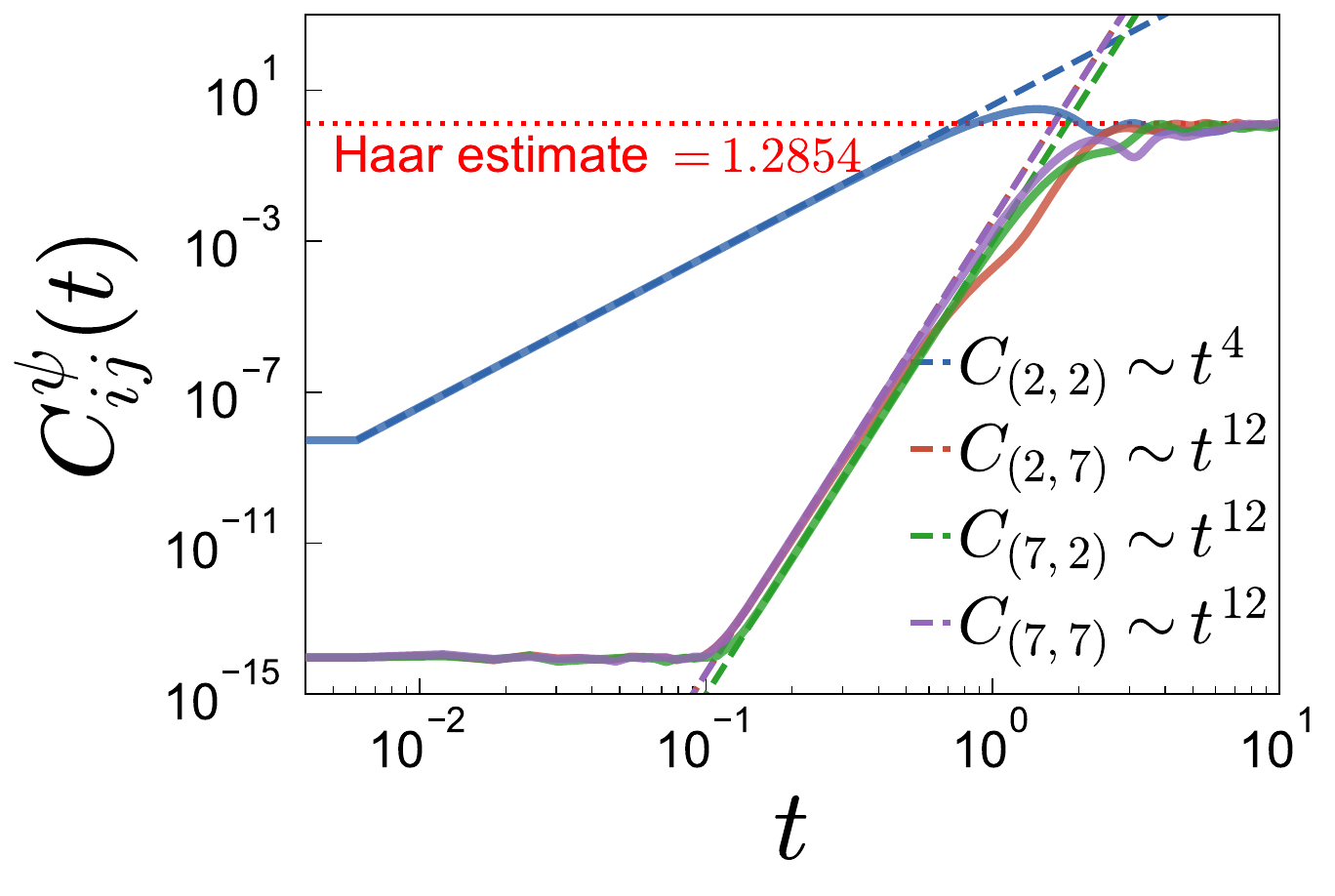}}
    \\[0.1cm]

    (c) & (d) \\[0.3cm]

    \raisebox{-0.5\height}{%
      \includegraphics[width=0.40\textwidth]
      {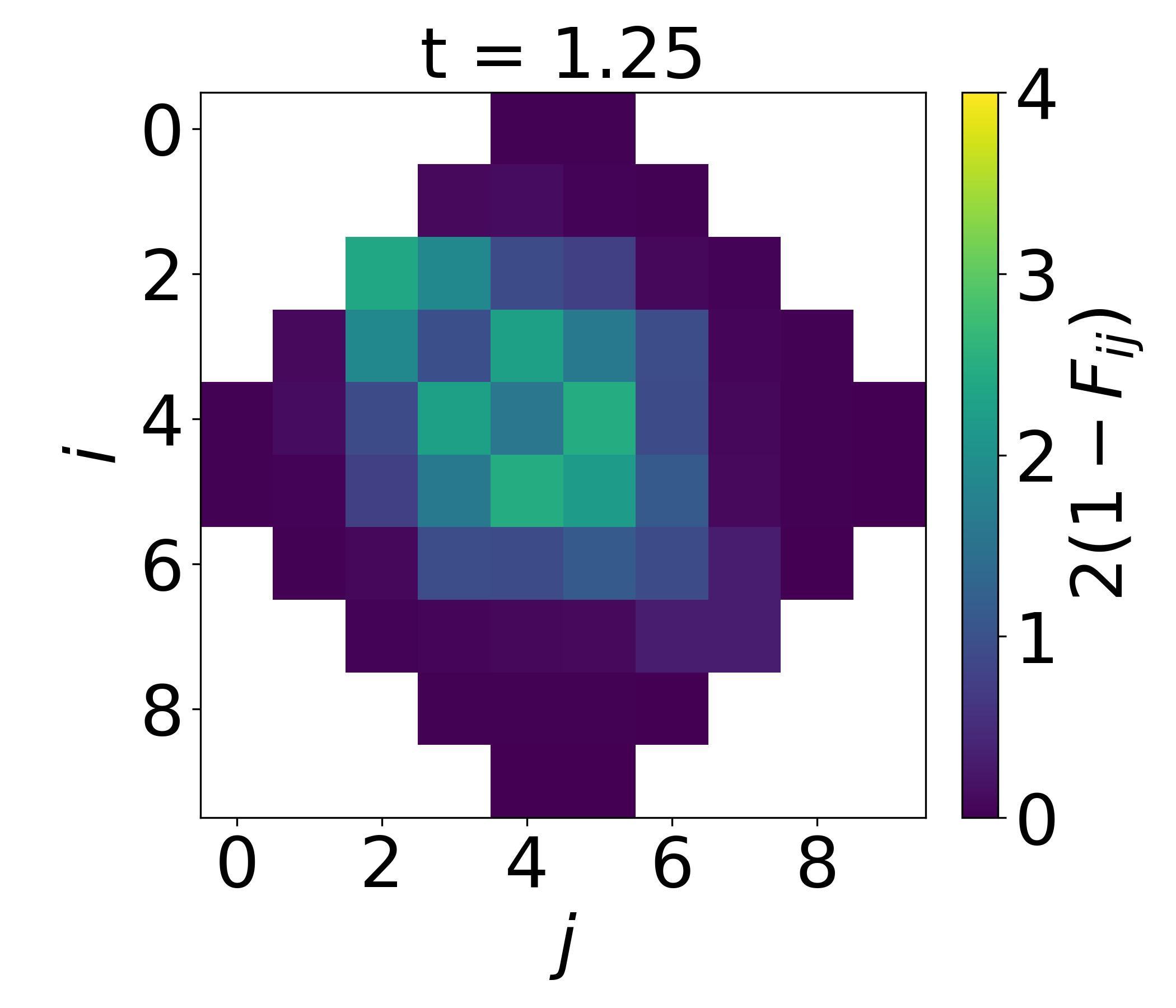}}
    &
    \raisebox{-0.5\height}{%
      \includegraphics[width=0.40\textwidth]
      {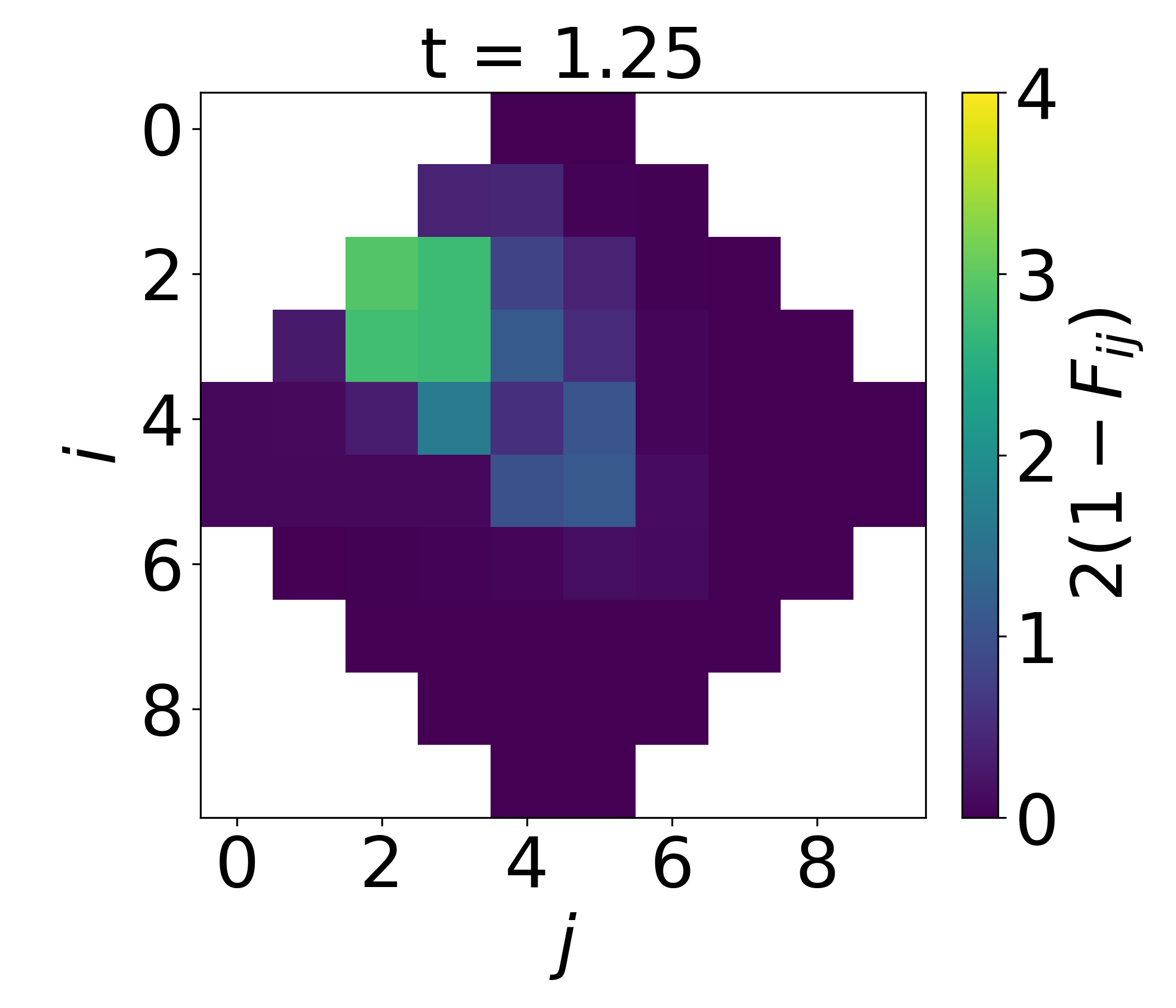}}
    \\[0.1cm]

    (e) & (f) \\[0.3cm]

    \raisebox{-0.5\height}{%
      \includegraphics[width=0.40\textwidth]
      {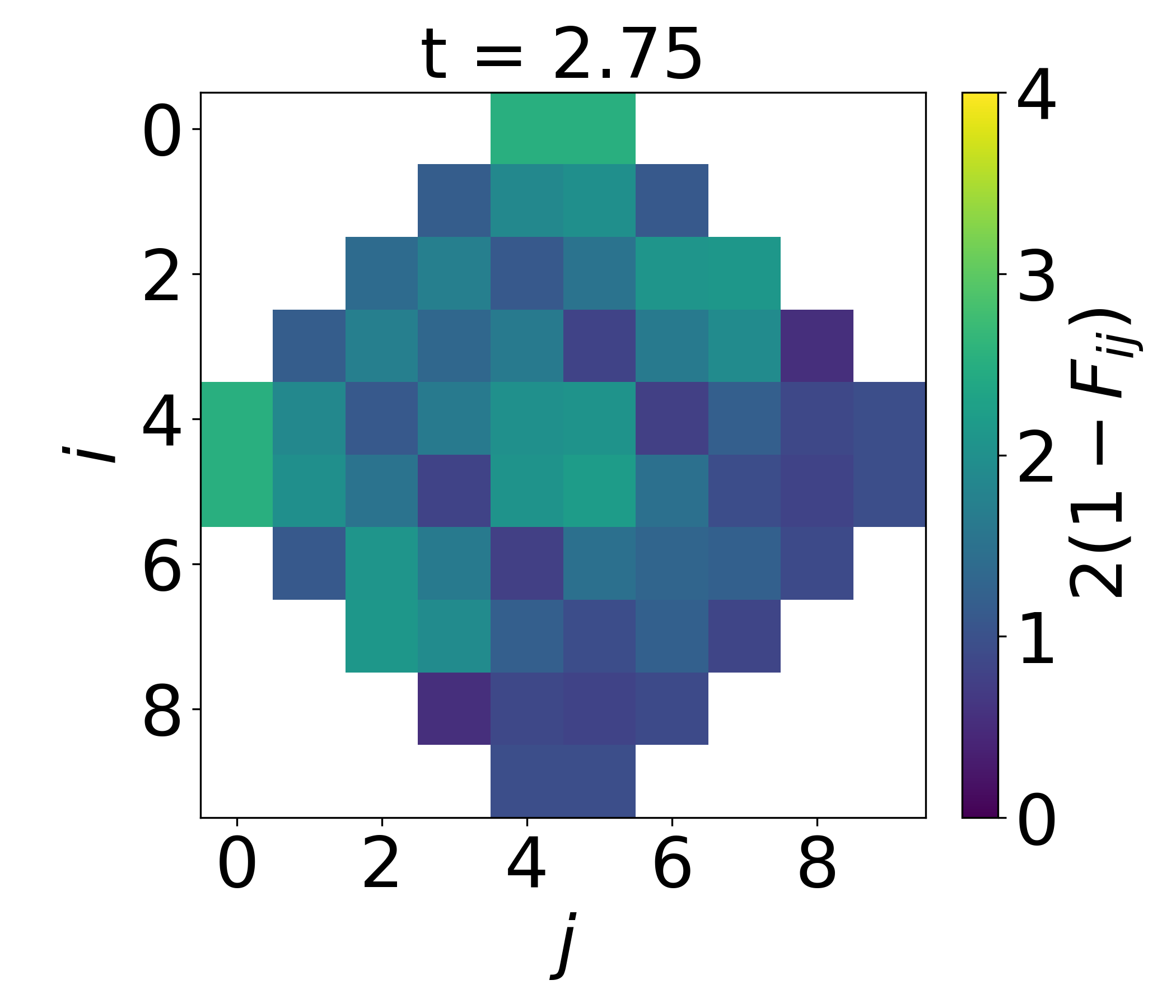}}
    &
    \raisebox{-0.5\height}{%
      \includegraphics[width=0.40\textwidth]
      {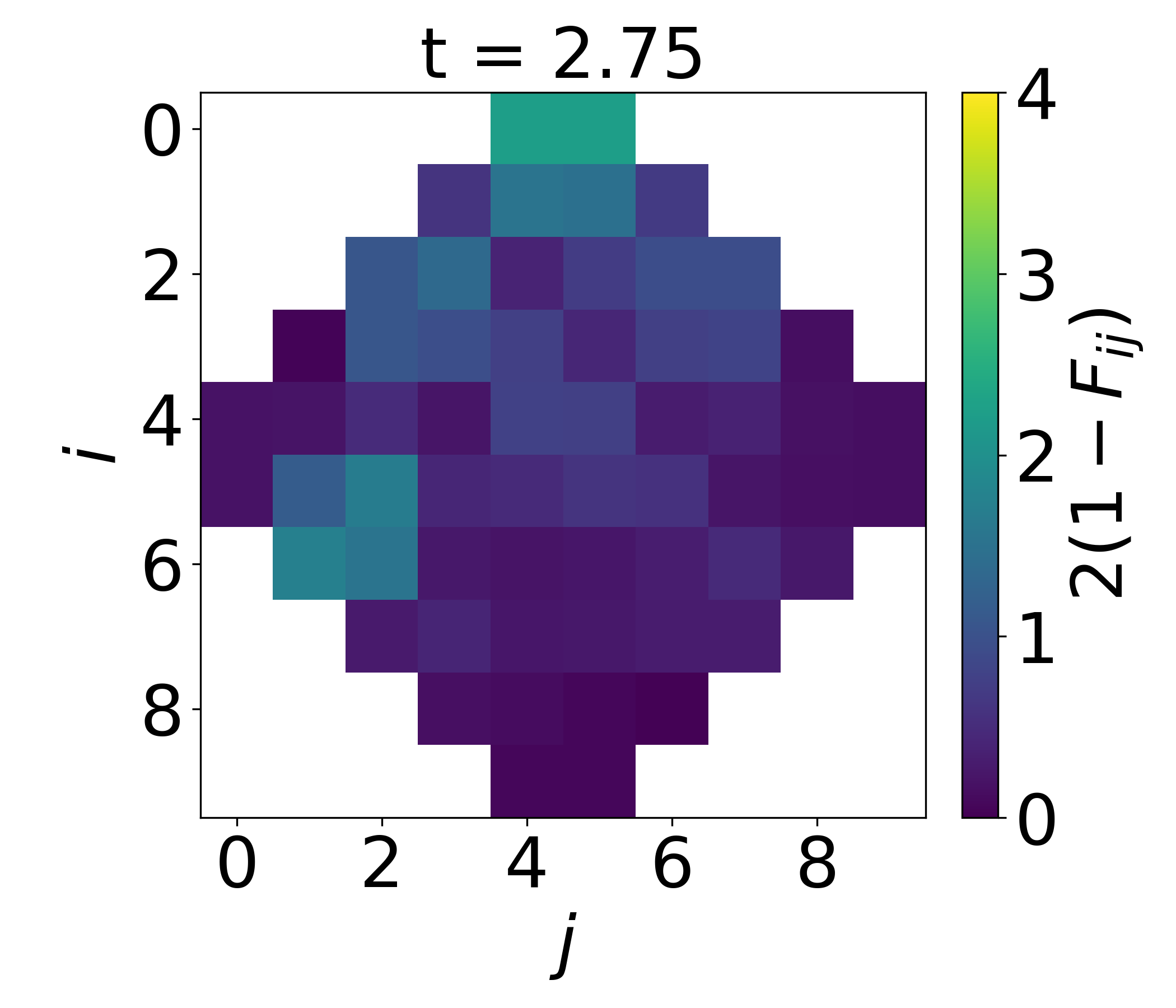}}
    \\[0.1cm]

    (g) & (h)

  \end{tabular}

  \caption{Panels (a) and (b) show two initial Fock
  configurations of the $10\times10$ CB-II drum.
  Panels (c) and (d) display their respective
  state-resolved OTOCs, while panels (e)--(h) show
  the corresponding spatial patterns at
  representative times.}

  \label{fig:CB_OTOC}

\end{figure}

The OTOCs in Figs.~\ref{fig:CP_OTOC} and~\ref{fig:CB_OTOC} are evaluated in individual Fock states of the
CP and CB-II drums, respectively. We fix the source operator at $i=(4,4)$ and scan the probe position $j$. The choice of the source $i=(4,4)$ is made so that it is the crossing point of the two diagonals of the underlying square grid and approximates the center of the drum. We take the origin $(0,0)$ to be the top-leftmost corner of the corresponding square grid in each case, as indicated in the corresponding figures. Since the initial states are Fock states, these are state-resolved OTOCs rather than averages over the Hilbert space. The two columns in each figure correspond to different
initial configurations of the same drum (shown in the first row of Figs.~\ref{fig:CP_OTOC} and~\ref{fig:CB_OTOC}). The curves show $C^{\psi}_{ij}(t)$ for selected source--probe pairs (Fig.~\ref{fig:CP_OTOC}(c),(d) and Fig.~\ref{fig:CB_OTOC}(c),(d)), while the accompanying spatial maps (Fig.~\ref{fig:CP_OTOC}(e)--(h) and Fig.~\ref{fig:CB_OTOC}(e)--(h)) display
its distribution across the drum at representative times. In both figures, the initial Fock configuration shown on the left has a
more symmetric spatial arrangement than the corresponding configuration
on the right. Comparing the two therefore also shows how the spatial
structure of the initial state is reflected in the site-dependent OTOCs.

For distinct source and probe sites, $C^{\psi}_{ij}(0)=0$ by definition. Its subsequent growth
depends on both the probe position and the initial configuration. For
example, in Fig.~\ref{fig:CP_OTOC} the selected pairs grow initially as $t^8$ for the
left-hand initial state (Fig.~\ref{fig:CP_OTOC}(c)); for the right-hand state (Fig.~\ref{fig:CP_OTOC}(d)), the $(0,3)$ pair also
grows as $t^8$, whereas the other displayed pairs grow as $t^{10}$. In
Fig.~\ref{fig:CB_OTOC}, the corresponding powers range from $t^4$ to $t^{12}$ across the
two initial states (Fig.~\ref{fig:CB_OTOC} (a), (b)) and the selected probe positions (Fig.~\ref{fig:CB_OTOC} (c), (d)). Thus, even within a
fixed drum, the early-time response is not determined by the source--probe
separation alone. It also reflects the constrained plaquette-flip paths
available from the chosen initial configuration. We derive these
configuration-dependent growth orders in Sec.~\ref{subsec:otoc-early} from a perturbative picture valid for the small-$t$ regime.

The spatial maps show that the growth of the squared commutator is
nonuniform across the drum: its pattern depends on the initial
configuration and on which sites are dynamically connected by the
constrained evolution. At later times, the OTOCs fluctuate around
approximately stationary values. The horizontal lines marked ``Haar
estimate'' in Fig.~\ref{fig:CP_OTOC} (c), (d) and Fig.~\ref{fig:CB_OTOC} (c), (d) indicate the late-time estimates obtained by assuming uniform
mixing within the relevant fragment; their derivation and comparison with
the numerical data are discussed in Sec.~\ref{subsec:otoc-late}.

\subsection{Early-Time OTOC Growth via Nested Commutator Expansion}
\label{subsec:otoc-early}
The numerical results presented in Sec.~\ref{subsec:otoc-numerical} indicate that the early-time growth of the squared commutator depends not only on the spatial separation between the source and probe sites but also on the choice of the initial Fock state. To understand the origin of this state dependence, we systematically expand the Heisenberg-evolved probe operator $V_j(t)$ in powers of time using nested commutators with the Hamiltonian,
\begin{equation}
 V_j(t)=\sum_{n=0}^{\infty}\frac{(it)^n}{n!}K_j^{(n)},\qquad
 K_j^{(0)}=V_j,\qquad K_j^{(n+1)}=[\hat{H},K_j^{(n)}].
\end{equation}
Successive commutators with $\hat{H}$ generate contributions of increasing order in $t$ and allow the initially local probe operator to acquire support on other sites of the quantum drum. However, the order at which the evolved probe operator fails to commute with the source operator $W_i$, when acting on a particular initial Fock state $|\psi\rangle$, depends on the plaquette-flip processes accessible from that state. To characterize this dependence, we define
\begin{equation}
 |b_n^{(ij,\psi)}\rangle=[W_i,K_j^{(n)}]|\psi\rangle,\qquad
 d_{ij}^{\psi}=\min\bigl\{n\geq1:\ |b_n^{(ij,\psi)}\rangle\neq0\bigr\}.
 \label{eq:otoc_nested_expansion1}
\end{equation}
Because $W_i$ and $V_j$ act on distinct sites, the zeroth-order
commutator vanishes. The integer $d_{ij}^{\psi}$ is the smallest non-zero ($ n \neq 0$) order at
which the evolved probe fails to commute with the source when acting on
the particular state $|\psi\rangle$. We refer to it as the
\emph{state-dependent commutator onset order}. It need not equal the
geometrical separation of the two sites or the shortest path length in
the configuration graph: the result can depend on which configurations
are accessible from $|\psi\rangle$ and on cancellations among their
amplitudes.

Using Eq.~\eqref{eq:otoc_nested_expansion1}, the squared commutator defined in Eq.~\ref{eq:comm_rel} can be expressed as
\begin{equation}
\begin{aligned}
C_{ij}^{\psi}(t)&=\left\|[W_i,V_j(t)]|\psi\rangle\right\|^2 \nonumber \\
&=\left\|\sum_{n=1}^{\infty}\frac{(it)^n}{n!}|b_n^{(ij,\psi)}\rangle\right\|^2.
\end{aligned}
\end{equation}
By definition, all vectors with $n<d_{ij}^{\psi}$ vanish. Consequently, the leading contribution to the squared commutator is proportional to $t^{2d_{ij}^{\psi}}$. In this model, $\hat{H}$, $W_i$, and $V_j$ are real in the $\sigma^z$ basis,
and the initial Fock state can also be chosen real. Let $\mathcal K$
denote complex conjugation in this basis. Then $\mathcal K$ leaves
$\hat{H}$, $W_i$, $V_j$, and $|\psi\rangle$ invariant, while mapping
$V_j(t)$ to $V_j(-t)$, implying $F^{\psi}_{ij}(-t)=F^{\psi}_{ij}(t)^*$. Eq.~\ref{eq:comm_rel} then implies that
$C_{ij}^{\psi}(-t)=C_{ij}^{\psi}(t)$, so its Taylor expansion contains
only even powers of $t$. In particular, once the first nonzero vector
is $|b_{d_{ij}^{\psi}}^{(ij,\psi)}\rangle$, the leading term is
\begin{equation}
 C_{ij}^{\psi}(t)=A_{ij}^{\psi}t^{2d_{ij}^{\psi}}+
 O\!\left(t^{2d_{ij}^{\psi}+2}\right),\qquad
 A_{ij}^{\psi}=\frac{\|b_{d_{ij}^{\psi}}^{(ij,\psi)}\|^2}
 {(d_{ij}^{\psi}!)^2}.
 \label{eq:otoc-leading}
\end{equation}
Eq.~\ref{eq:otoc-leading} gives a direct recipe for obtaining the leading short-time behavior of the squared commutator. For each source--probe pair and each initial state, we first find the smallest order $d_{ij}^{\psi}$ for which the full vector $|b_{d_{ij}^{\psi}}^{(ij,\psi)}\rangle$ is nonzero and then compute its squared norm. The leading power is $t^{2d_{ij}^{\psi}}$, and its coefficient is that norm divided by $(d_{ij}^{\psi}!)^2$. Thus, the problem is to determine the first nonzero nested-commutator vector, including all contributions to it.

The fact that the initial Fock state is an eigenstate of the source operator makes this calculation especially transparent. Since $W_i|\psi\rangle=w_i|\psi\rangle$, we have
\begin{equation}
|b_n^{(ij,\psi)}\rangle
=[W_i,K_j^{(n)}]|\psi\rangle
=(W_i-w_i)K_j^{(n)}|\psi\rangle,
\qquad
K_j^{(n)}=\sum_{m=0}^{n}(-1)^m\binom{n}{m}H^{n-m}V_jH^m.
\end{equation}
Consequently, a final Fock configuration $|f\rangle$ contributes only if the source spin has changed between $|\psi\rangle$ and $|f\rangle$: $w_i(f)\ne w_i(\psi)$. Configurations in which that spin is unchanged are removed by the factor $W_i-w_i$.

To evaluate $K_j^{(n)}|\psi\rangle$, we expand each Hamiltonian action in the Fock basis. Each term is an ordered sequence of $n$ allowed plaquette flips,
\[
\gamma=(f_0=\psi,f_1,\ldots,f_n=f).
\]
For such a sequence, let $v_j(f_m)=\pm1$ denote the probe-spin value after the first $m$ flips. The nested commutator assigns this sequence the signed weight
\begin{equation}
s_n(\gamma)=\sum_{m=0}^{n}(-1)^m\binom{n}{m}v_j(f_m).
\label{eq:snformula}
\end{equation}
For the unit plaquette-flip matrix elements used here, the sequence contributes
\[
\bigl[w_i(f)-w_i(\psi)\bigr]s_n(\gamma)
\]
to the amplitude of the final configuration $|f\rangle$. It is important to combine the contributions to the same final configuration before computing the norm. In particular, if several allowed sequences end at $f$, their signed weights add:
\begin{equation}
A_n(f)=\bigl[w_i(f)-w_i(\psi)\bigr]
\sum_{\gamma:\,\psi\to f}s_n(\gamma),
\qquad
\bigl\|b_n^{(ij,\psi)}\bigr\|^2=\sum_f|A_n(f)|^2.
\end{equation}
The sum over $f$ in the norm is over distinct Fock configurations, which are orthogonal. By contrast, different sequences that reach the same $f$ are amplitudes for the same configuration and can therefore interfere destructively. A sequence that flips the source spin is thus not, by itself, enough to guarantee a nonzero response at that order: its contribution may cancel against other sequences ending at the same configuration. Table~\ref{tab:otoc-early-exact} summarizes the exact leading powers
and prefactors for the fixed source $i=(4,4)$ and the probe sites shown
in Figs.~\ref{fig:CP_OTOC} and~\ref{fig:CB_OTOC}.

\begin{table}[t]
\centering\small
\begin{tabular}{llrrl}
\hline
Initial state & Probe $j$ & $d_{ij}^{\psi}$ & $\|b_d\|^2$ & $A_{ij}^{\psi}$ \\
\hline
Fig.~6(a) & all four selected probes & 4 & 384 & $2/3$ \\
\hline
Fig.~6(b) & $(0,3)$ & 4 & 32 & $1/18$ \\
 & $(3,0)$ & 5 & 544 & $17/450$ \\
 & $(5,8)$ & 5 & 144 & $1/100$ \\
 & $(8,5)$ & 5 & 416 & $13/450$ \\
\hline
Fig.~7(a) & $(2,2)$ & 3 & 144 & $4$ \\
 & $(2,7),(7,2)$ & 3 & 16 & $4/9$ \\
 & $(7,7)$ & 4 & 64 & $1/9$ \\
\hline
Fig.~7(b) & $(2,2)$ & 2 & 16 & $4$ \\
 & $(2,7),(7,7)$ & 6 & 1872 & $13/3600$ \\
 & $(7,2)$ & 6 & 512 & $2/2025$ \\
\hline
\end{tabular}
\caption{Exact leading short-time coefficients:
$C_{ij}^{\psi}(t)=A_{ij}^{\psi}t^{2d_{ij}^{\psi}}+
O(t^{2d_{ij}^{\psi}+2})$ for the Fock states shown in Fig.~\ref{fig:CP_OTOC} and Fig.~\ref{fig:CB_OTOC}. All lower-order nested-commutator vectors
vanish.}
\label{tab:otoc-early-exact}
\end{table}

Two examples show why the onset power cannot in general be inferred
from direct spatial path counting. Consider first the CB-II initial
state in Fig.~\ref{fig:CB_OTOC}(b) with probe $j=(2,2)$. The first nonzero response
occurs at second order, through the allowed sequence
$P_{3,3}\to P_{2,2}$. Here, $P_{r,s}$ labels a plaquette-flip at the plaquette $(r,s)$ where the plaquette is marked by its top-left site in both Fig.~\ref{fig:CP_OTOC} and 
Fig.~\ref{fig:CB_OTOC}. The probe-spin values along this sequence are
$(+1,+1,-1)$, so it follows from Eq.~\ref{eq:snformula} that 
\begin{equation*}
 s_2=1-2(1)-1=-2.
\end{equation*}
The source spin changes from down to up, giving
$w_i(f)-w_i(\psi)=+2$. The sequence therefore contributes an amplitude
$-4$. Since the lower-order vector vanishes and the complete
second-order contribution has squared norm $16$, Eq.~\eqref{eq:otoc-leading}
gives
\begin{equation*}
 C_{(4,4),(2,2)}^{\mathrm{CB},\,7(b)}(t)
 =\frac{16}{(2!)^2}t^4+O(t^6)=4t^4+O(t^6).
\end{equation*}

For the CB-II initial state in Fig.~\ref{fig:CB_OTOC}(a), the same probe responds first
at third order. One contributing sequence is
$P_{2,2}\to P_{2,2}\to P_{3,3}$; the first two operations form a
flip-and-return excursion. The probe-spin values are
$(+1,-1,+1,+1)$, giving
\begin{equation*}
 s_3=1-3(-1)+3(1)-1=6.
\end{equation*}
The source spin changes from up to down, contributing a factor of $-2$;
the sequence amplitude is therefore $-12$. The squared norm of the
complete third-order contribution is $144$, and hence
\begin{equation*}
 C_{(4,4),(2,2)}^{\mathrm{CB},\,7(a)}(t)
 =\frac{144}{(3!)^2}t^6+O(t^8)=4t^6+O(t^8).
\end{equation*}
This return excursion illustrates why counting distinct plaquettes or
looking only for a direct spatial path can miss the first nonzero
operator contribution.

Interference between different paths provides another way for a
lower-order contribution to vanish. For the CP initial state in
Fig.~\ref{fig:CP_OTOC}(a), individual three-flip sequences can change both source and
probe spins, but their signed amplitudes cancel in the complete
third-order commutator. The first nonzero order is $d=4$, where three
final-state amplitudes survive, with magnitudes $16$, $8$, and $8$.
Consequently,
\begin{equation*}
 C_{(4,4),(0,3)}^{\mathrm{CP},\,6(a)}(t)
 =\frac{16^2+8^2+8^2}{(4!)^2}t^8+O(t^{10})
 =\frac{2}{3}t^8+O(t^{10}).
\end{equation*}
These examples show that the onset order is fixed by the first
\emph{non-vanishing full commutator}, rather than by the existence of an
individual connecting plaquette sequence. The expansion describes the
asymptotic response at short times; it does not by itself determine the
later-time dynamics. We have plotted the analytic form obtained in Table.~\ref{tab:otoc-early-exact} in each case as a dotted line inside the log-log plot for $C_{}(i,j)(t)$ versus $t$ in the corresponding panels in Fig.~\ref{fig:CP_OTOC} and 
Fig.~\ref{fig:CB_OTOC} and see an excellent match to the numerical data at short times. While the nested commutator expansion provides a systematic understanding of the initial growth of the squared commutator, its subsequent evolution and late-time
saturation involve higher-order processes which are not easy to see in a perturbative expansion in $t$. We will discuss a different approximate approach in Sec.~\ref{subsec:otoc-late} to understand the late-time value of the OTOCs, which nonetheless gives a good quantitative match with our numerical data as well.

\subsection{Late-Time OTOC and Haar-Random-Unitary Benchmark}
\label{subsec:otoc-late}
At late times, the OTOCs fluctuate around approximately stationary values, as seen in Fig.~\ref{fig:CP_OTOC}(c), (d) and Fig.~\ref{fig:CB_OTOC}(c), (d). While the nested commutator expansion in Sec.~\ref{subsec:otoc-early} explains the initial growth, it does not directly determine these plateau values. We therefore construct a statistical benchmark for the late-time OTOC within each quantum drum. Random-state typicality has been used to estimate infinite-temperature OTOCs, while Haar-random-unitary averages provide benchmarks for late-time OTOCs~\cite{Belyansky2020, Garcia2021}. The idea here is to approximate the complicated structure of the evolved probe operator at late times by randomizing its eigenvectors within the drum Hilbert space while retaining its eigenvalues. This approach gives a simple estimate for a thoroughly scrambled operator.

Writing $U(t)=e^{-i\hat{H}t}$, the Heisenberg evolution for $V_j$ is given by  $V_j(t)=U^\dagger(t)V_jU(t)$. Although its matrix elements evolve in time, the spectrum of $V_j(t)$ remains identical to that of $V_j$. In particular, $V_j(t)^2=I$ and $\operatorname{Tr}V_j(t)=\operatorname{Tr}V_j$. To estimate the scale of the late-time OTOCs, we replace $U(t)$ by a random unitary $R$ drawn from the Haar measure on $U(\mathcal D)$, where $\mathcal D$ is the Hilbert-space dimension of the drum. The resulting probe operator is $X=R^\dagger V_jR$. In this construction, the probe's eigenvalues remain fixed, while its eigenvectors are rotated into random orthonormal superpositions of Fock configurations. The random conjugation acts only within the chosen drum and does not connect distinct Krylov fragments.

For an initial Fock state $|\psi\rangle$, the source operator
$W_i=\sigma_i^z$ satisfies $W_i|\psi\rangle=w_i|\psi\rangle$,
where $w_i=\pm1$. The commutator acting on the initial state is
\begin{equation}
[W_i,V_j(t)]|\psi\rangle=(W_i-w_i I)V_j(t)|\psi\rangle.
\end{equation}
Since $W_i^2=I$ and $w_i^2=1$,
\begin{equation}
(W_i-w_i I)^2=2(I-w_iW_i)=4Q_i,
\qquad Q_i=\frac{I-w_iW_i}{2}.
\end{equation}
The operator $Q_i$ satisfies $Q_i^2=Q_i$ and projects onto the
configurations whose source spin is opposite to its orientation
in the initial state. Thus the squared commutator is exactly
\begin{align}
C_{ij}^{\psi}(t)
&=4\langle\psi|V_j(t)Q_iV_j(t)|\psi\rangle =4\|Q_iV_j(t)|\psi\rangle\|^2.
\end{align}

In the Haar-mixing approximation used here, the evolved probe operator $V_j(t)$ at late times is
replaced by $X=R^\dagger V_jR$, where $R$ is Haar-distributed
on $U(\mathcal{D})$, with $\mathcal{D}$ denoting the Hilbert space dimension of the quantum drum. The conjugation preserves the probe spectrum but
randomizes its orientation within the fragment. Expanding in the
Fock basis gives 
\begin{align}
C_{ij}^{\psi,\mathrm{Haar}}
&=4\mathbb E_R\bigl[\langle\psi|XQ_iX|\psi\rangle\bigr] = 4\sum_{\substack{f\in\mathcal K\\w_i(f)=-w_i}}
\mathbb E_R\bigl[|\langle f|X|\psi\rangle|^2\bigr].
\end{align}
where $\mathbb E_R$ represents an ensemble average over the Haar-random unitary $R$.

The Haar average makes all off-diagonal matrix elements of $X$ equivalent in their mean squared magnitude. Since $V_j^2=I$, for any two distinct Fock states $|f\rangle\ne|\psi\rangle$  (see Appendix~\ref{app:otoc_haar_average} for a derivation),
\begin{equation}
\mathbb E_R\,|\langle f|R^\dagger V_jR|\psi\rangle|^2
=\frac{\mathcal{D}(1-m_j^2)}{\mathcal{D}^2-1},
\qquad
m_j=\frac{1}{\mathcal{D}}\operatorname{Tr}V_j, \qquad |f \rangle \neq |\psi \rangle.
\label{eq:otoc_haar_second_moment}
\end{equation}
The source-flipped subspace contains the following number of states:
\begin{equation}
N_{\mathrm{opp}}(i,\psi)=\operatorname{Tr}Q_i
=\frac{\mathcal{D}}{2}(1-w_im_i),
\qquad
m_i=\frac{1}{\mathcal{D}}\operatorname{Tr}W_i.
\end{equation}
Multiplying the number of contributing configurations by the common mean squared matrix element gives
\begin{equation}
\begin{aligned}
C_{ij}^{\psi,\mathrm{Haar}}
&=4N_{\mathrm{opp}}(i,\psi)\frac{\mathcal{D}(1-m_j^2)}{\mathcal{D}^2-1} =\frac{2\mathcal{D}^2}{\mathcal{D}^2-1}(1-m_j^2)(1-w_im_i).
\end{aligned}
\label{eq:Haar-estimate}
\end{equation}

The polarizations $m_i$ and $m_j$ are averages over all Fock configurations in a quantum drum, not the spin values in the chosen initial state. These can be obtained by counting configurations in the particular drum. Let $N_{\uparrow}(x)$ and $N_{\downarrow}(x)$ denote the numbers of configurations with spin up and down at site $x$. Then
\begin{equation}
N_{\uparrow}(x)+N_{\downarrow}(x)=\mathcal{D},
\qquad
m_x=\frac{N_{\uparrow}(x)-N_{\downarrow}(x)}{\mathcal{D}}.
\end{equation}
Consequently,
\begin{equation}
1-m_j^2=\frac{4N_{\uparrow}(j)N_{\downarrow}(j)}{\mathcal{D}^2},
\qquad
1-w_im_i=\frac{2N_{\mathrm{opp}}(i,\psi)}{\mathcal{D}}.
\end{equation}
Substituting these relations into Eq.~\ref{eq:Haar-estimate} yields a formula involving only configuration counts:
\begin{equation}
C_{ij}^{\psi,\mathrm{Haar}}
=\frac{16N_{\mathrm{opp}}(i,\psi)N_{\uparrow}(j)N_{\downarrow}(j)}{\mathcal{D}(\mathcal{D}^2-1)}.
\label{eq:Haar}
\end{equation}
Here $N_{\mathrm{opp}}(i,\psi)=N_{\downarrow}(i)$ if the source is initially up, and $N_{\mathrm{opp}}(i,\psi)=N_{\uparrow}(i)$ if it is initially down. Thus the Haar estimate can be obtained by enumerating the connected Fock configurations, and ED is not required. We have shown these estimates as horizontal dotted lines in red in Fig.~\ref{fig:CP_OTOC} and Fig.~\ref{fig:CB_OTOC}. 

For the CP drum, $\mathcal{D}=22530$. For the initially up source $i=(4,4)$ and probe $j=(0,3)$, the counts are $N_{\mathrm{opp}}=N_{\downarrow}(i)=13826$, $N_{\uparrow}(j)=13071$, and $N_{\downarrow}(j)=9459$. Eq.~\ref{eq:Haar} then gives
\begin{equation*}
C_{(4,4),(0,3)}^{\psi,\mathrm{Haar}}\simeq 2.3916.
\end{equation*}
The four selected CP probes have the same relevant occupation counts and therefore the same estimate.

For the CB-II drum, $\mathcal{D}=6728$, and the four selected probes have $N_{\uparrow}(j)=2900$ and $N_{\downarrow}(j)=3828$. At the source, $N_{\uparrow}(i)=2204$ and $N_{\downarrow}(i)=4524$. Hence an initially up source gives $N_{\mathrm{opp}}=4524$ and
\begin{equation*}
C_{ij}^{\uparrow,\mathrm{Haar}}\simeq 2.6385,
\end{equation*}
whereas an initially down source gives $N_{\mathrm{opp}}=2204$ and
\begin{equation*}
C_{ij}^{\downarrow,\mathrm{Haar}}\simeq 1.2854.
\end{equation*}

These estimates are consistent with the approximate plateau levels in Fig.~\ref{fig:CP_OTOC} and Fig.~\ref{fig:CB_OTOC}. We note here that Haar mixing gives a simple benchmark based on uniform sampling of the fragment, while the actual late-time dynamics retains the Hamiltonian's energy constraints and may have additional correlations~\cite{Huang2019}. The reasonable agreement therefore supports the scale of the observed plateaus, but does not establish that the physical dynamics is Haar-random.

\section{Index theorem and exact zero modes}
\label{sec:indextheorem}
As discussed in Sec.~\ref{subsec:drums_chirality}, any quantum drum has a spectrum that possesses an $E$ to $-E$ symmetry due to the presence of a chiral operator $\mathbb{C}$ (Eq.~\ref{eq:chiral}). This operator is defined using only the sites of the corresponding drum and anticommutes with $H$. 
Taking a drum with a spatial structure that possesses a reflection symmetry which commutes with $\mathbb{C}$ ensures protected zero modes in the spectrum~\cite{Schecter2018}, with a number bounded below by $|\mathrm{Tr}(\mathbb{C})|$. In this section, we consider CP and CB drums with this property and show that, unlike the wire (Sec.~\ref{subsec:drum_wires}), where the number of zero modes scales as $\sqrt{\mathcal{D}}$ (a property shared by several models in 1D and 2D~\cite{Turner2018pxp1, Turner2018pxp2, Buijsman2022, Biswas2022, Udupa2023, Sau2024, Pal2025}), these 2D drums have a much slower increase in the number of zero modes as the Hilbert space dimension, $\mathcal{D}$, grows. We will give a geometric interpretation for this striking difference between 1D and 2D drums and explicitly demonstrate it using ED for CP and CB drums. We will also see that resolving in symmetry sectors (denoted by $S$), where the symmetry commutes with $\mathbb{C}$, results in a much tighter bound on the number of zero modes given by $|\mathrm{Tr}(\mathbb{C}P_S)|$~\cite{Schecter2018}, where $P_S$ is a projector to the appropriate symmetry sector. In fact, our numerics show that this tighter bound is saturated in all the finite-sized CP and CB drums we study, except for one case.

\subsection{Odd--even effect from reflection symmetries}
\begin{figure}[H]
  \centering
  \noindent
  \begin{minipage}{0.33\textwidth}
    \centering
    \makebox[\linewidth][c]{%
      \hspace*{4.0cm}%
      \raisebox{0.0cm}{%
        \includegraphics[width=\linewidth]{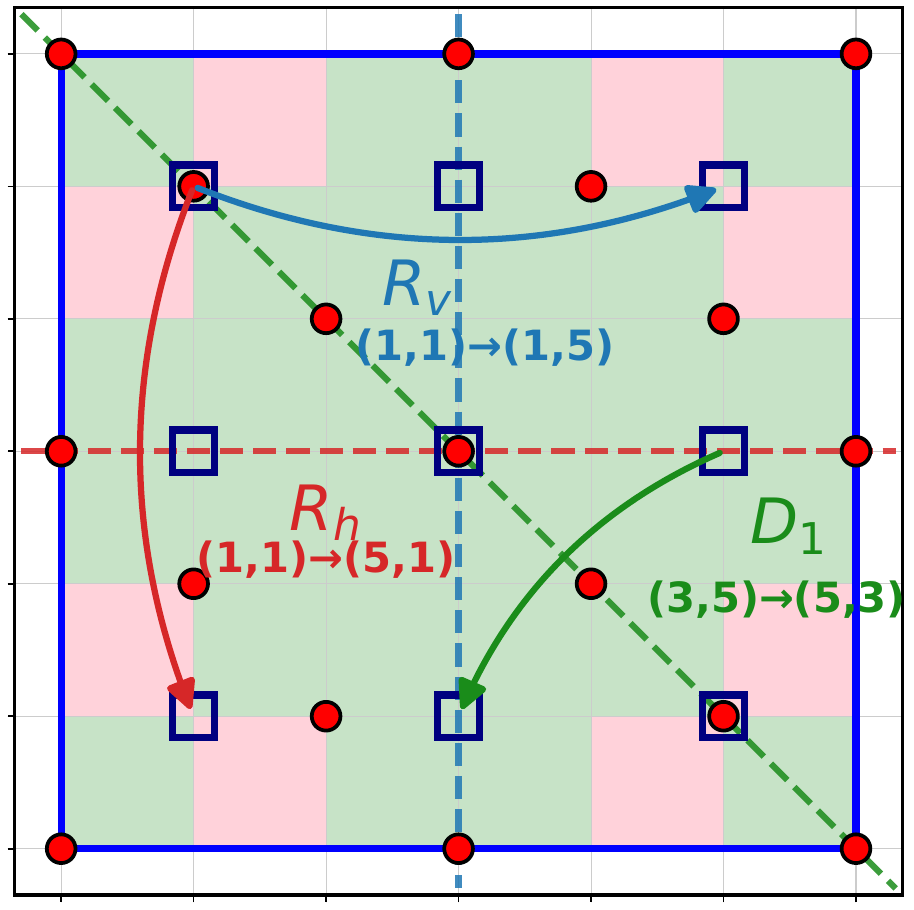}
      }%
    }
  \end{minipage}
  \hfill
  \begin{minipage}{0.33\textwidth}
    \centering
    \makebox[\linewidth][c]{%
      \hspace*{-2.0cm}%
      \raisebox{0.0cm}{%
        \includegraphics[width=\linewidth]{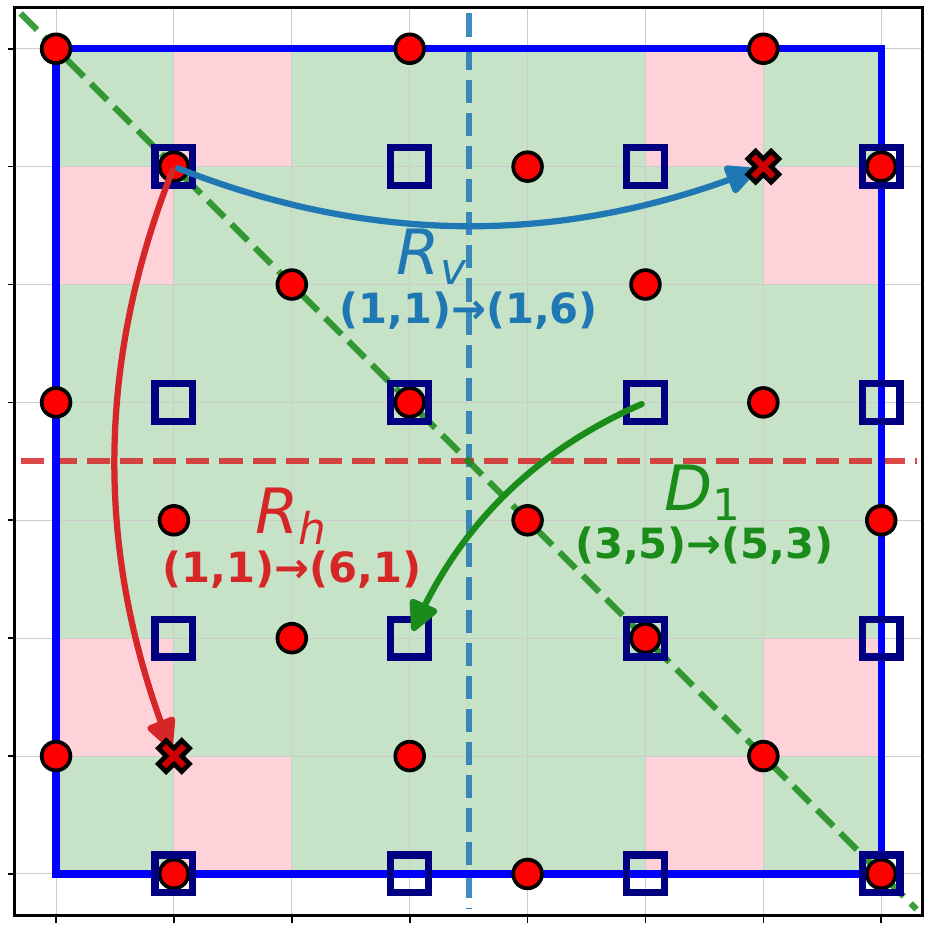}
      }%
    }
  \end{minipage}
  \caption{Effect of various reflection symmetries on the marked sites (blue square blocks) with coordinates $(i,j)$, where both $i$ and $j$ are odd, for two CP drums defined on a $7 \times 7$ grid (left) and an $8 \times 8$ grid (right), respectively. \textbf{Left:} $7\times7$ (odd) grid, where $R_v:(1,1)\mapsto(1,5)$ and $R_h:(1,1)\mapsto(5,1)$ keep blue blocks mapping to blue blocks. \textbf{Right:} $8\times8$ (even) grid, where $R_v$ and $R_h$ fail to preserve the blue blocks. The diagonal reflection symmetry $D_1$ preserves the marked blue blocks in both cases.}
  \label{fig:oddeven}
  \end{figure}

\begin{figure}[H]
  \centering
  \begin{subfigure}[b]{0.3\textwidth}\centering
    \includegraphics[width=0.65\linewidth]{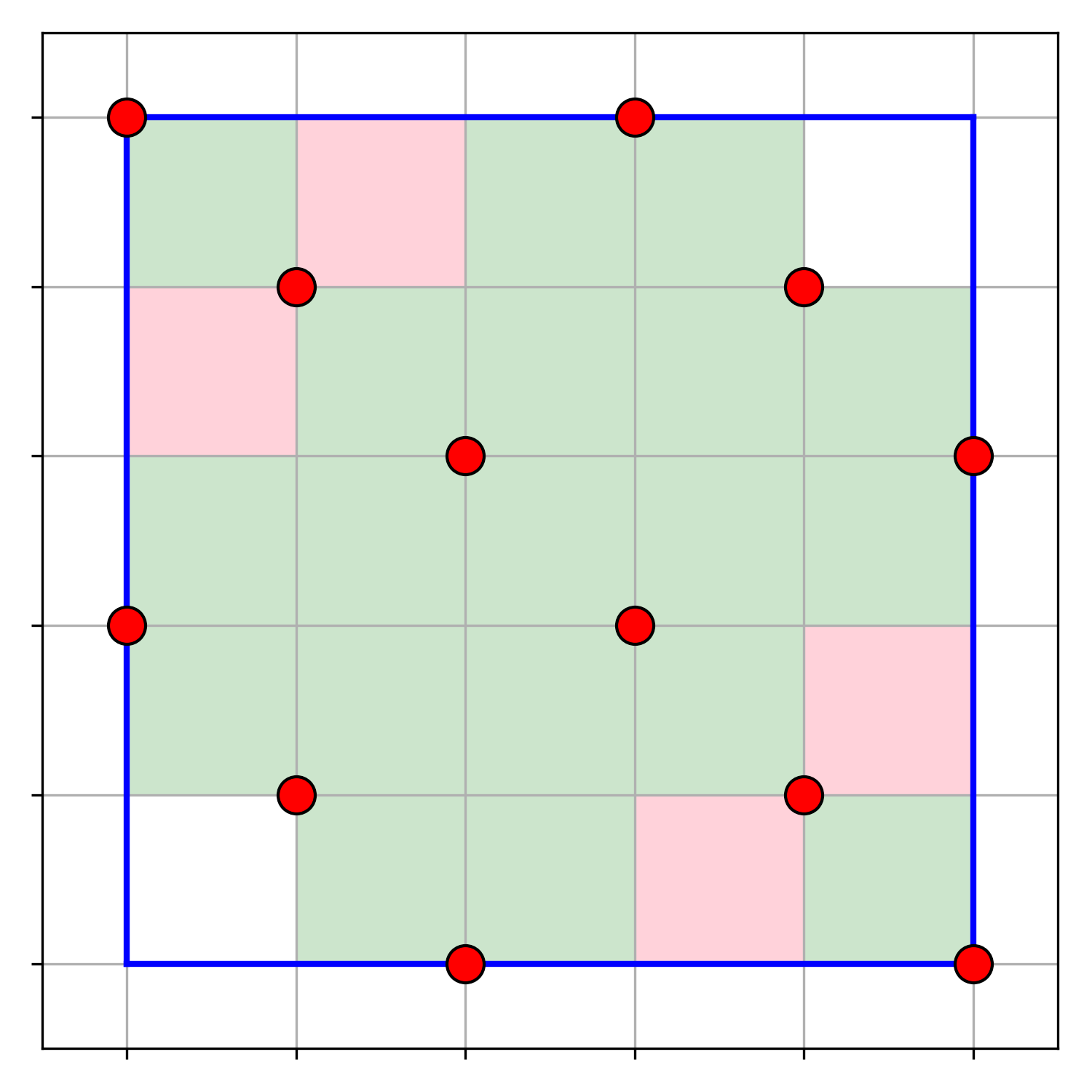}
    \caption{6×6}
    \label{fig:CP_even6}
  \end{subfigure}
  \begin{subfigure}[b]{0.3\textwidth}\centering
    \includegraphics[width=0.65\linewidth]{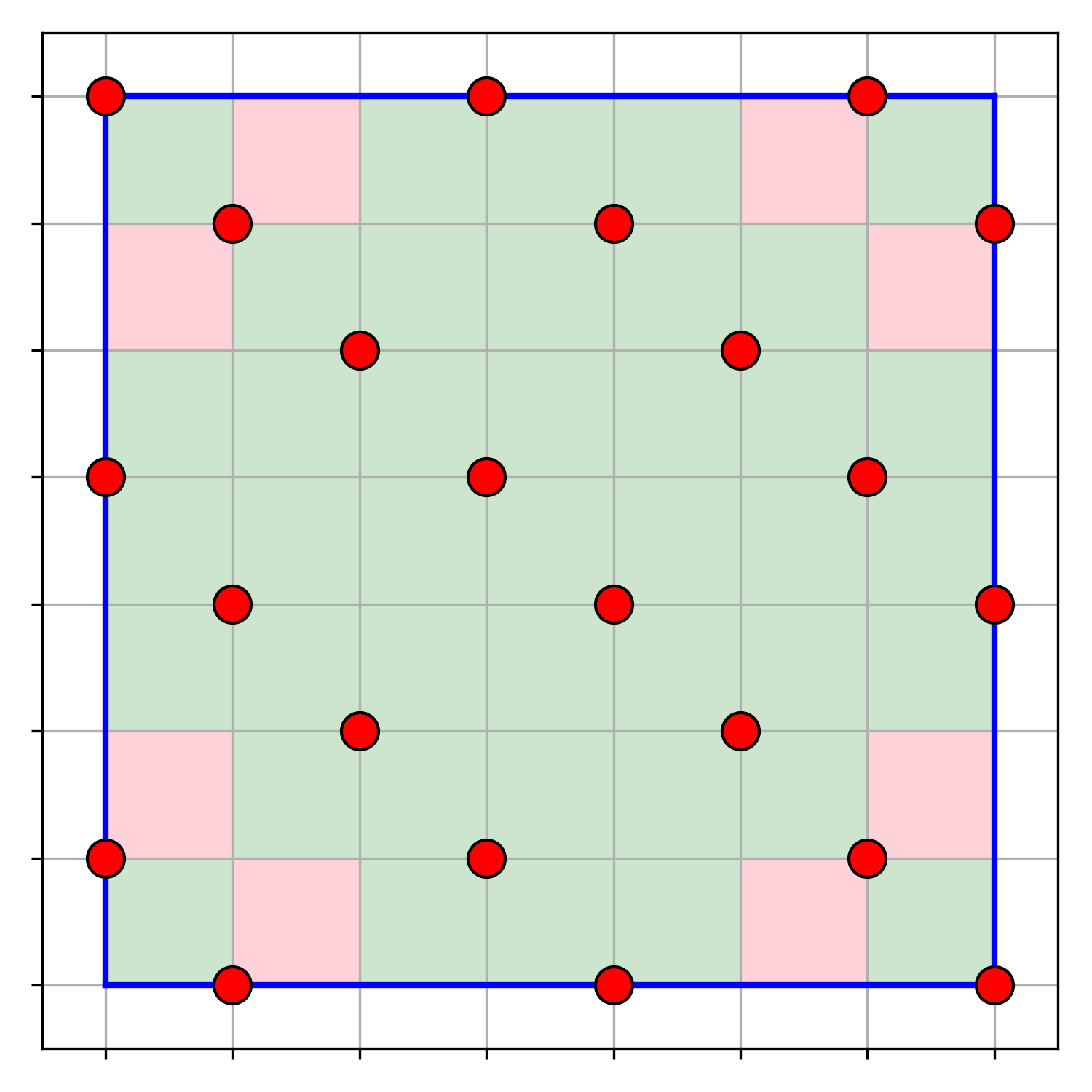}
    \caption{8×8}
    \label{fig:CP_even8}
  \end{subfigure}
  \begin{subfigure}[b]{0.3\textwidth}\centering
    \includegraphics[width=0.65\linewidth]{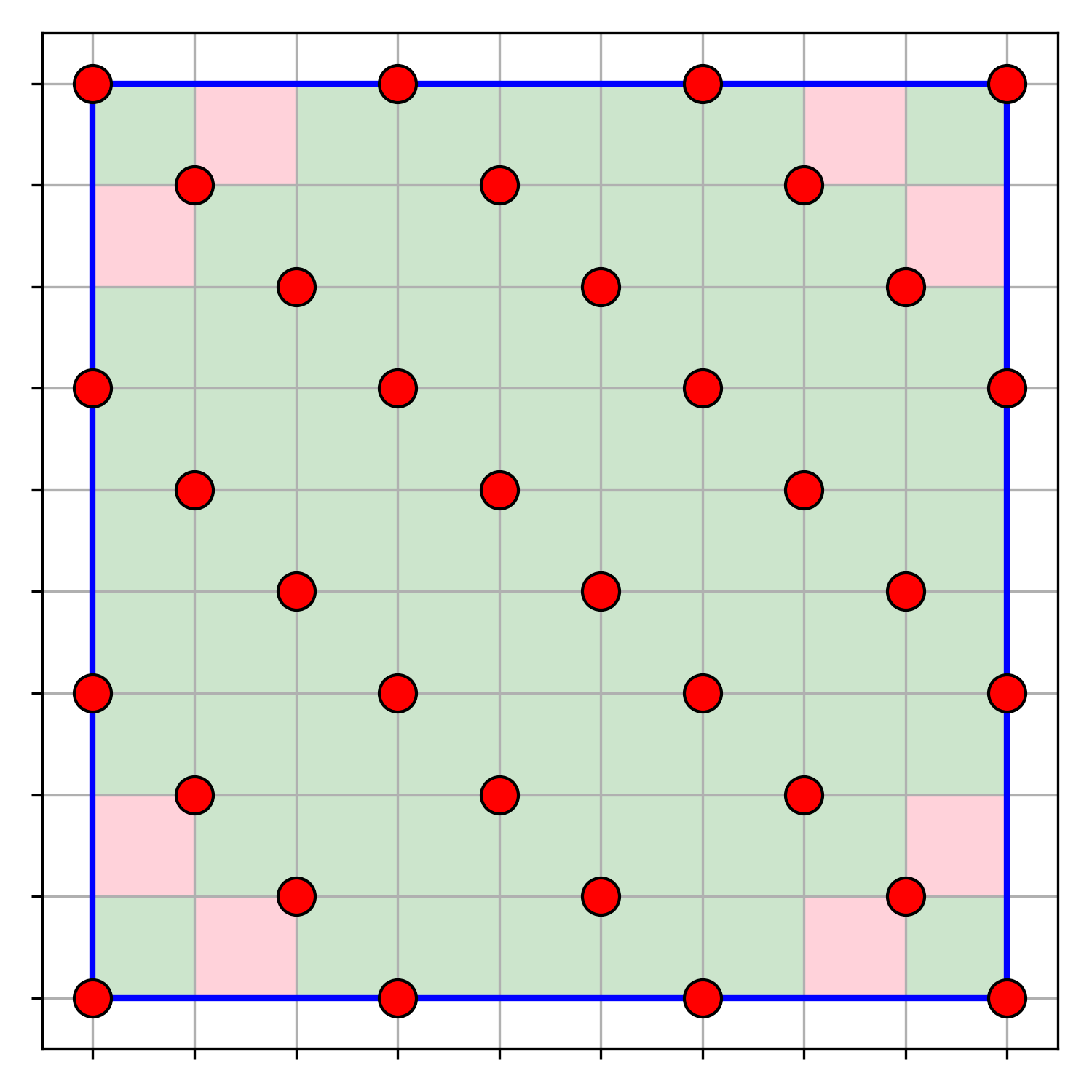}
    \caption{10×10}
    \label{fig:CP_even10}
  \end{subfigure}
  \caption{CP drums on $L \times L$ grids with even $L$.}
  \label{fig:CP_even}
\end{figure}

\begin{figure}[H]
  \centering
  \begin{subfigure}[b]{0.3\textwidth}\centering
    \includegraphics[width=0.65\linewidth]{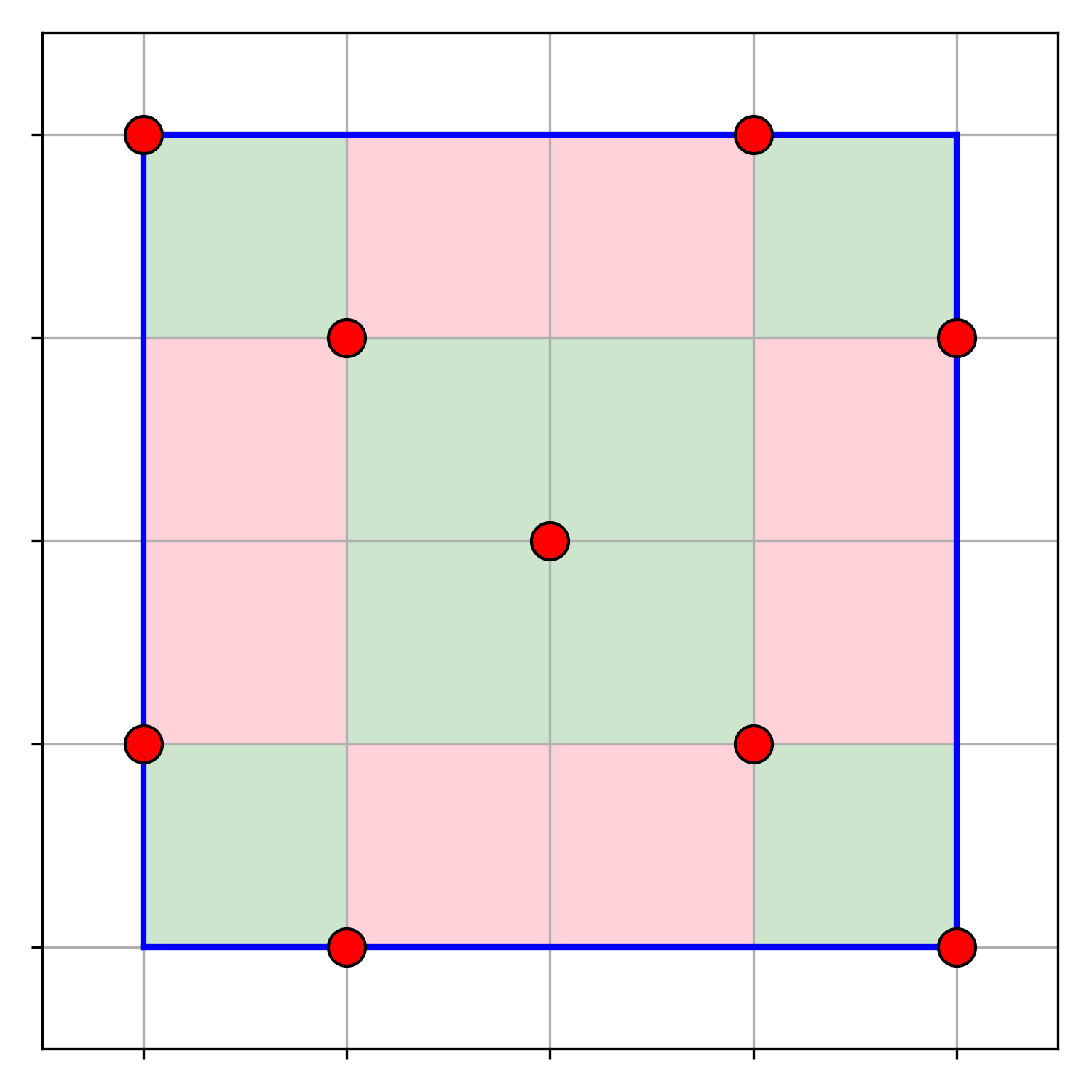}
    \caption{5x5}
    \label{fig:CP_odd5}
  \end{subfigure}
  \begin{subfigure}[b]{0.3\textwidth}\centering
    \includegraphics[width=0.65\linewidth]{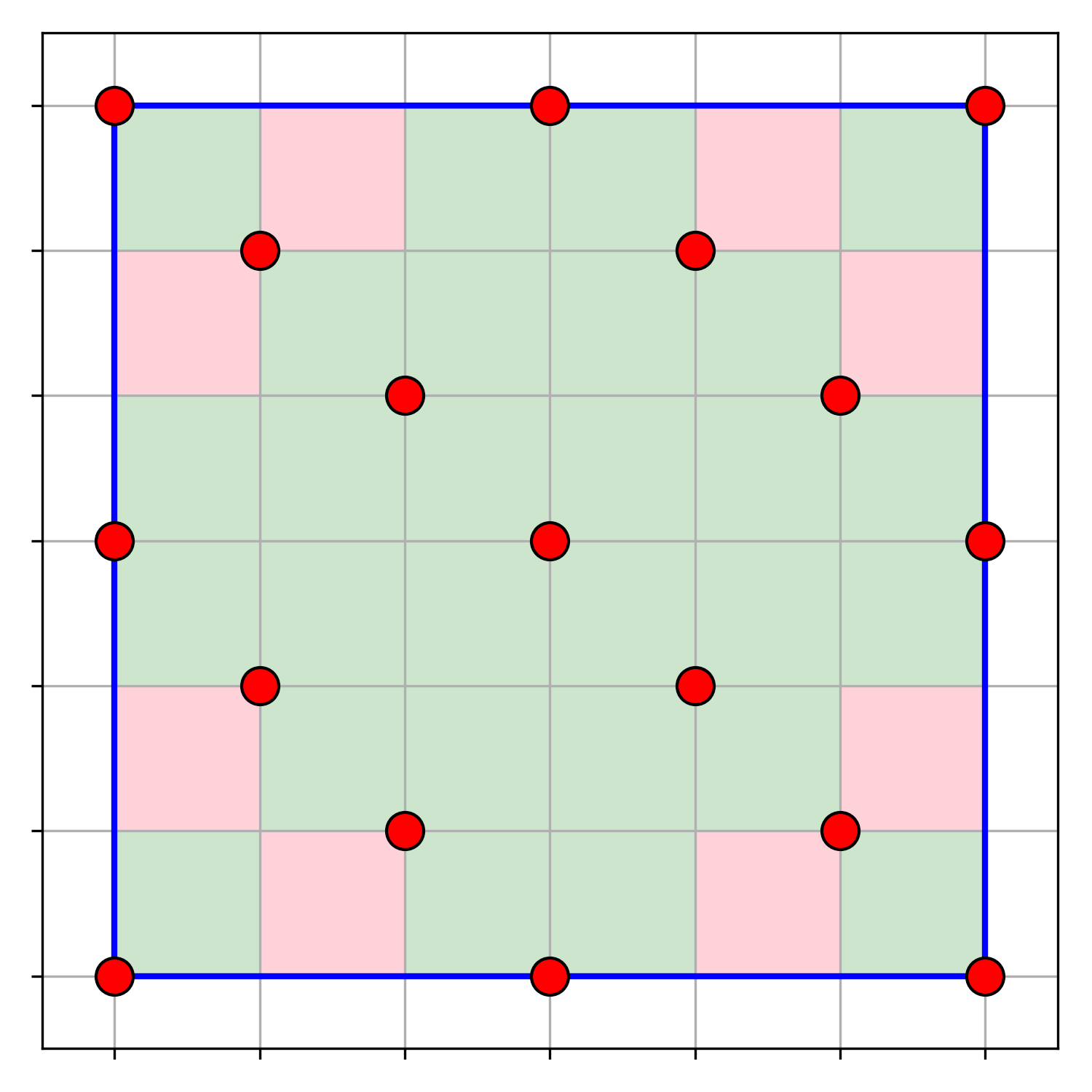}
    \caption{7×7}
    \label{fig:CP_odd7}
  \end{subfigure}
  \begin{subfigure}[b]{0.3\textwidth}\centering
    \includegraphics[width=0.65\linewidth]{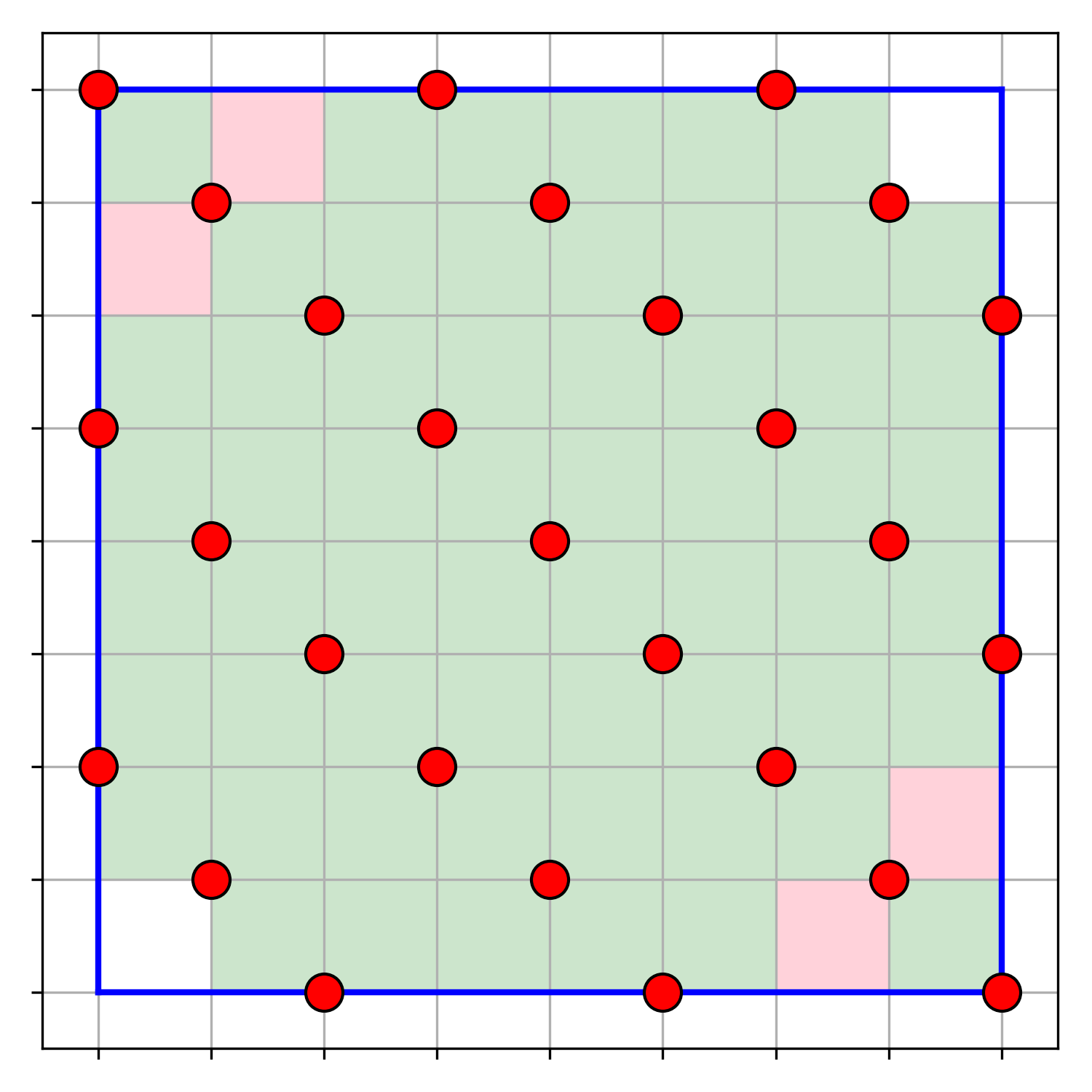}
    \caption{9×9}
    \label{fig:CP_odd9}
  \end{subfigure}
  \caption{CP drums on $L \times L$ grids with odd $L$.}
  \label{fig:CP_odd}
\end{figure}

\begin{figure}[H]
  \centering
  \begin{subfigure}[b]{0.3\textwidth}\centering
    \includegraphics[width=0.65\linewidth]{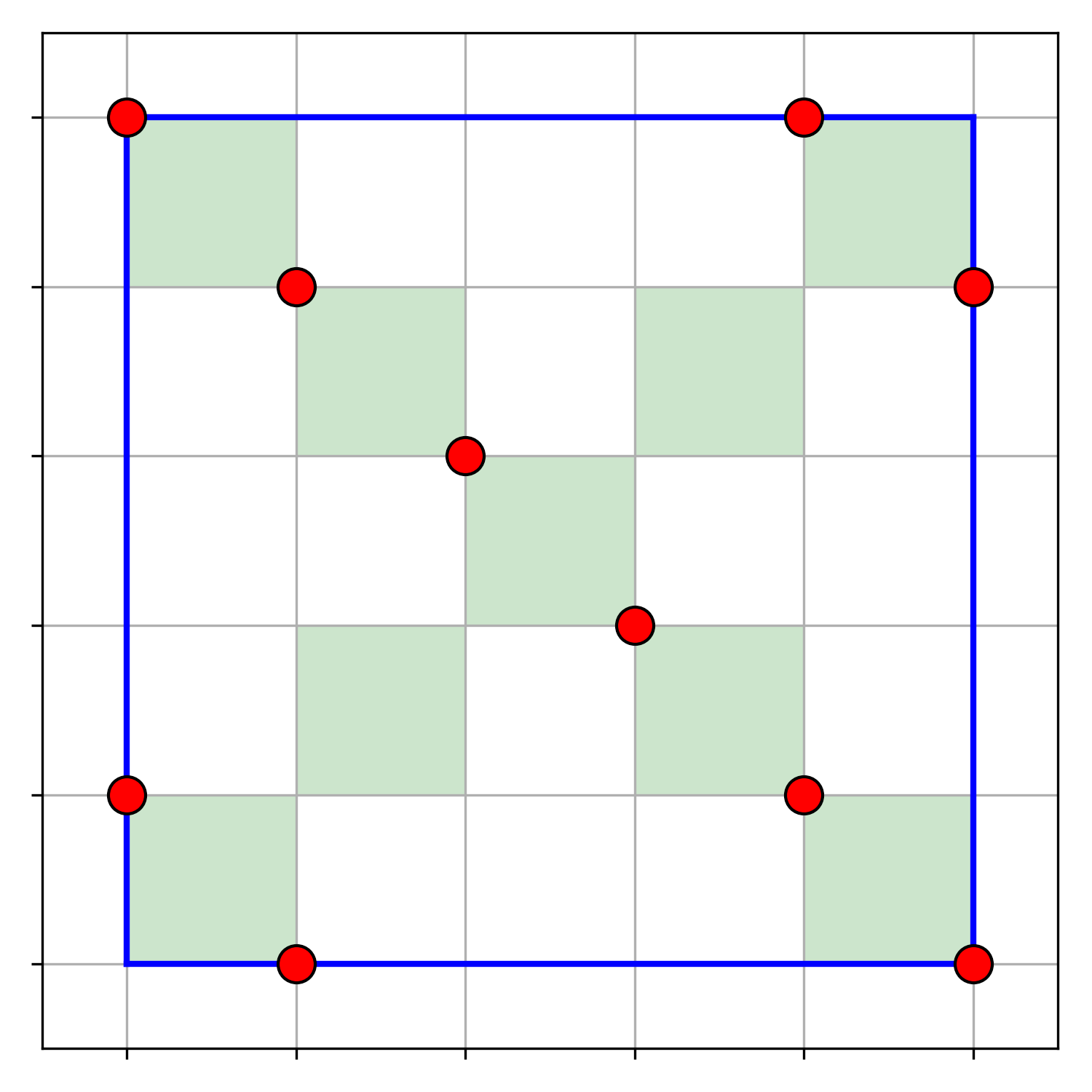}
    \caption{6×6}
    \label{fig:CB6}
  \end{subfigure}
  \hfill
  \begin{subfigure}[b]{0.3\textwidth}\centering
    \includegraphics[width=0.65\linewidth]{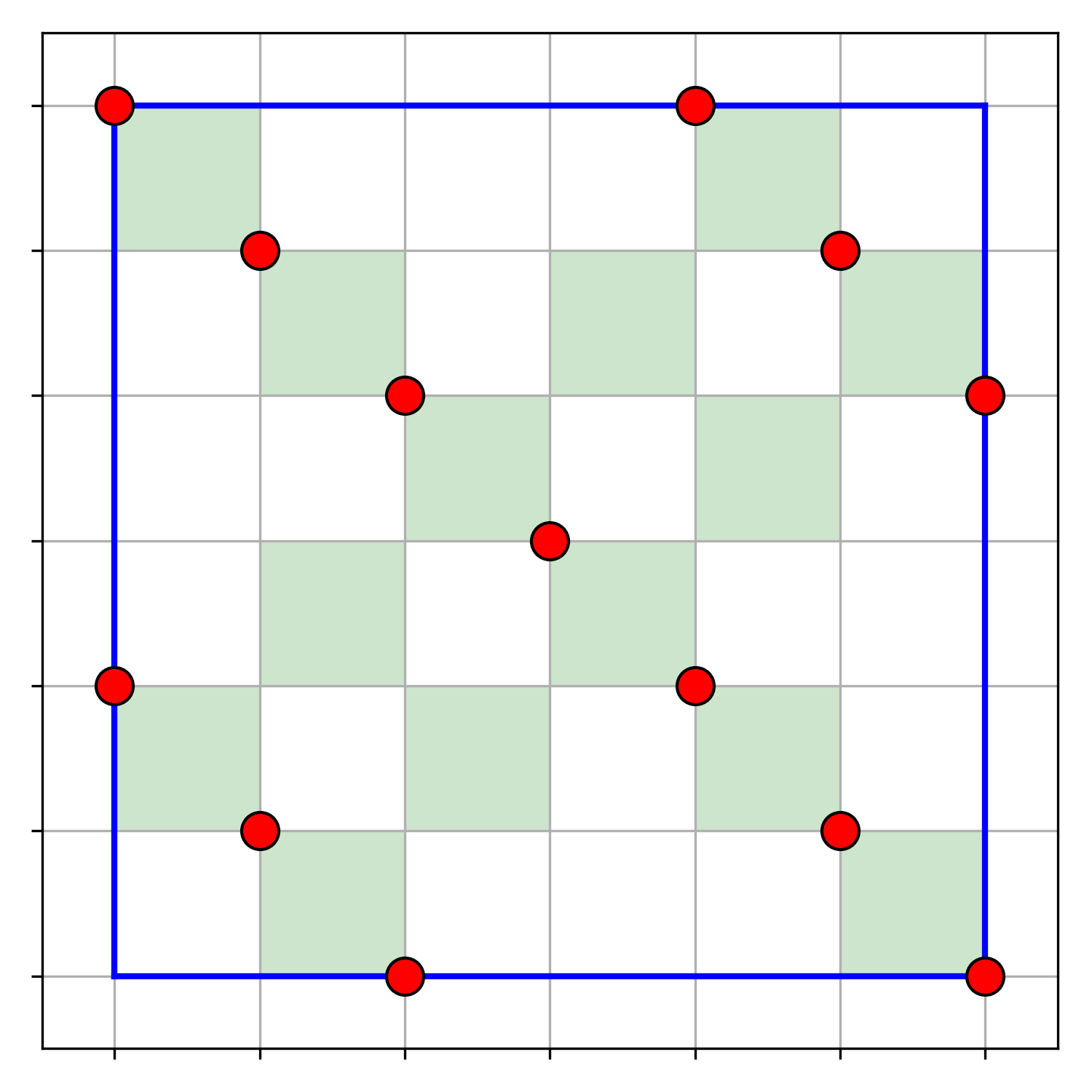}
    \caption{7×7}
    \label{fig:CB7}
  \end{subfigure}
  \hfill
  \begin{subfigure}[b]{0.3\textwidth}\centering
    \includegraphics[width=0.65\linewidth]{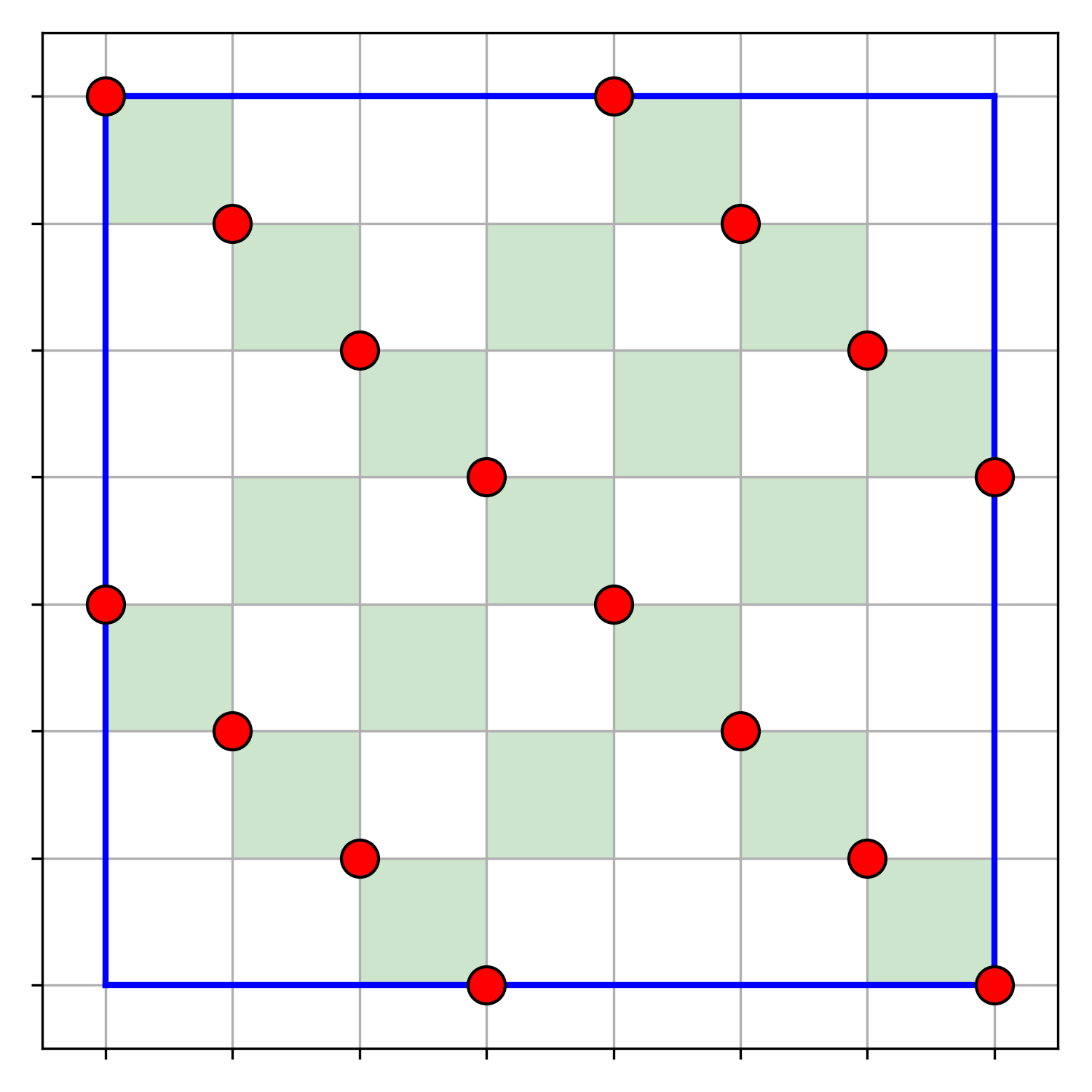}
    \caption{8×8}
    \label{fig:CB8}
  \end{subfigure}
  
  \vspace{0.5em} 

  \begin{subfigure}[b]{0.3\textwidth}\centering
    \includegraphics[width=0.65\linewidth]{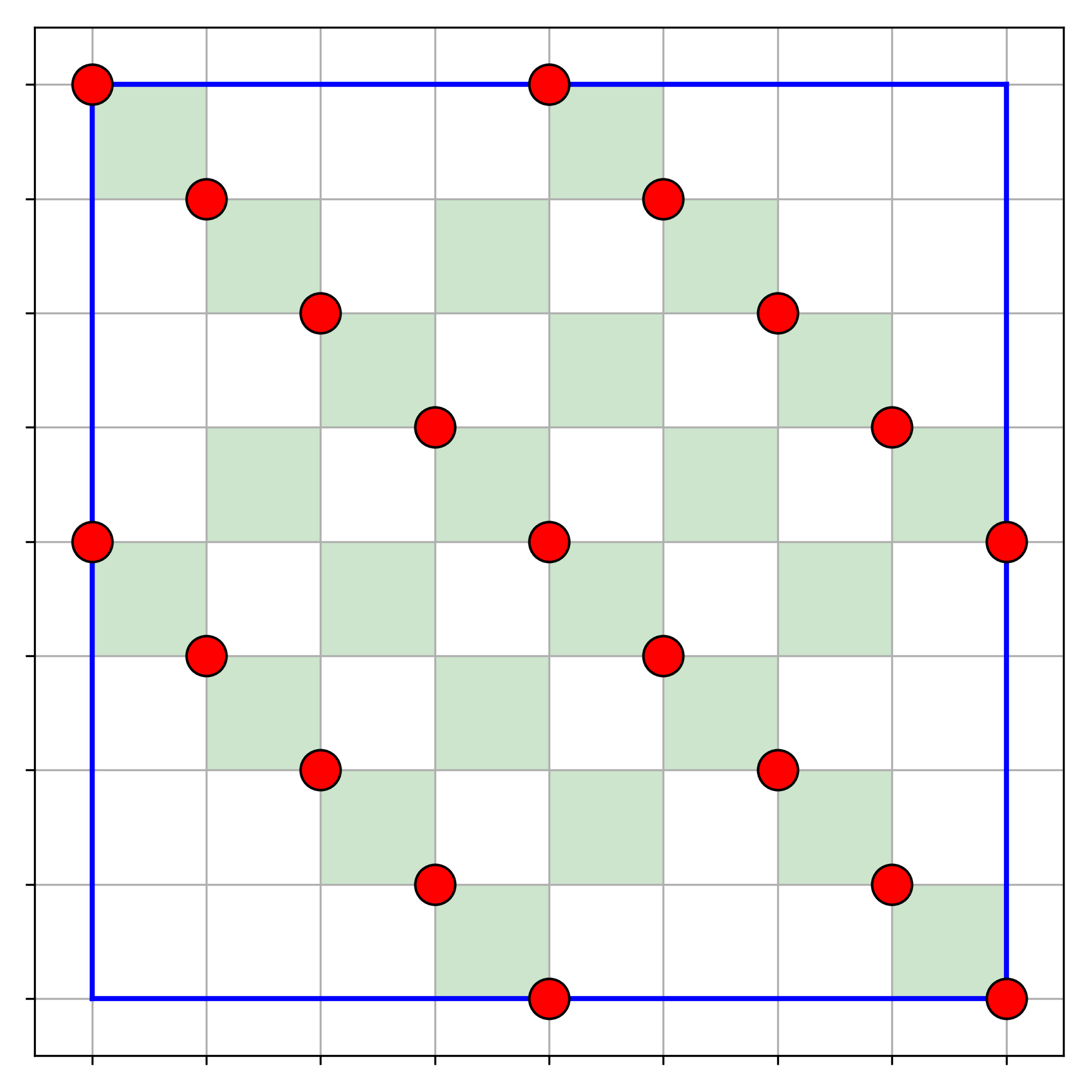}
    \caption{9×9}
    \label{fig:CB9}
  \end{subfigure}
  \hfill
  \begin{subfigure}[b]{0.3\textwidth}\centering
    \includegraphics[width=0.65\linewidth]{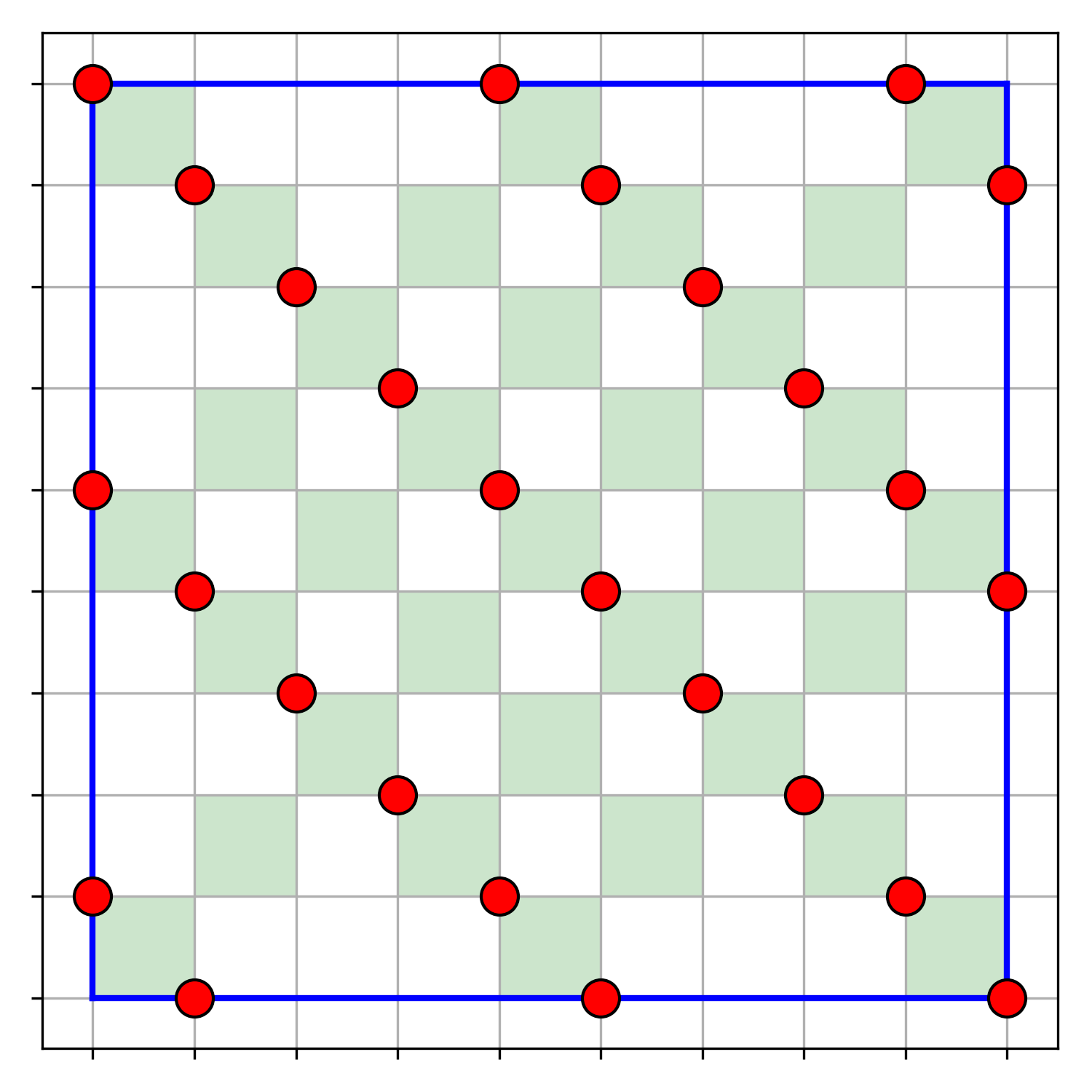}
    \caption{10×10}
    \label{fig:CB10}
  \end{subfigure}
  \hfill
  \begin{subfigure}[b]{0.3\textwidth}\centering
    \includegraphics[width=0.65\linewidth]{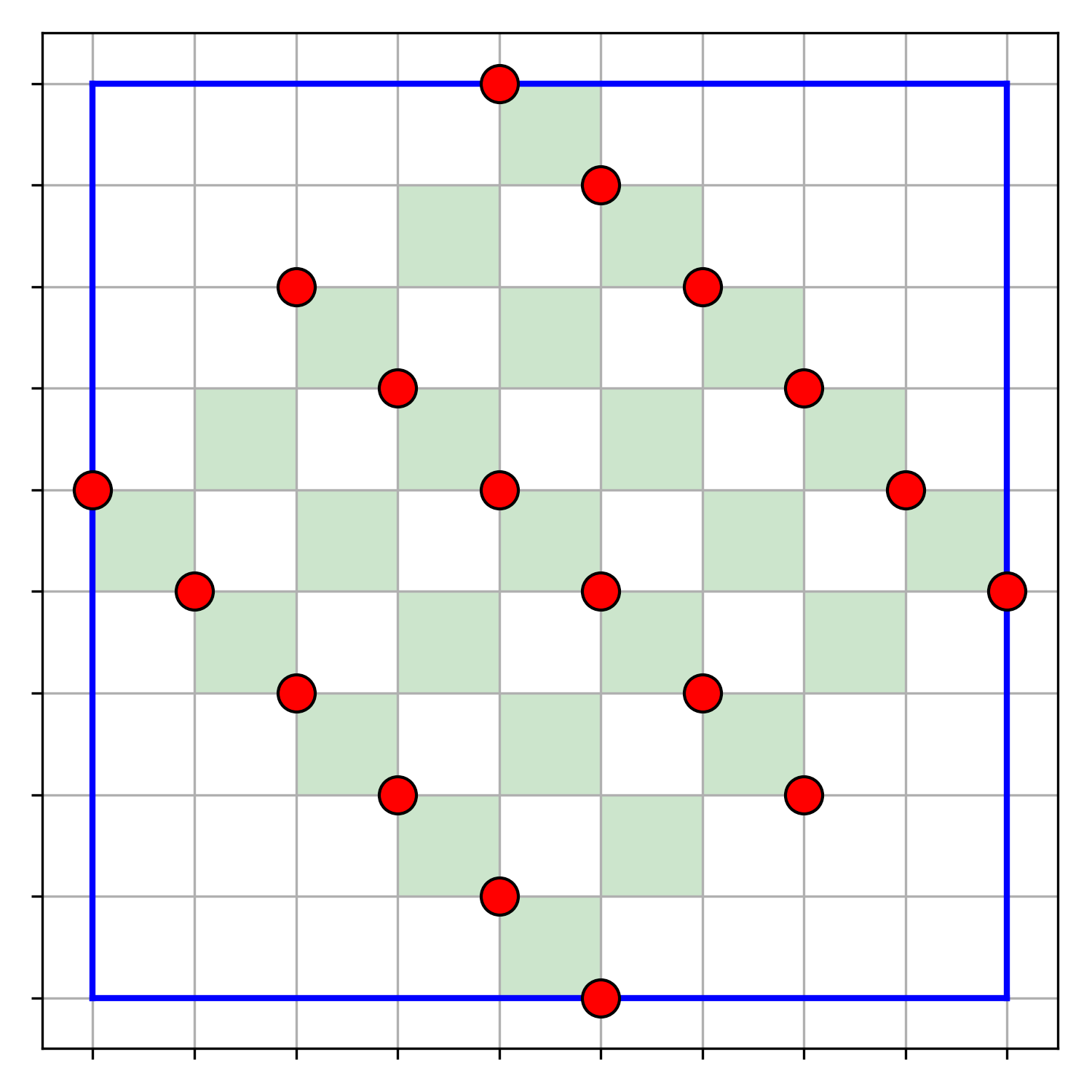}
    \caption{10×10 (CB-II)}
    \label{fig:CB-II10}
  \end{subfigure}  
  \caption{CB drums defined on different $L \times L$ grids, including a CB-II drum defined on a $10 \times 10$ grid.}
  \label{fig:CB_drums}
\end{figure}

As defined in Eq.~\ref{eq:chiral}, let $\mathbb{C}=\prod_{\substack{i\in\mathrm{odd}\\j\in\mathrm{odd}}}
\sigma^z_{i,j}$, where the chiral operator $\mathbb{C}$ involves a product over all sites with odd--odd coordinates $(i,j)$. 
For a CP or CB drum constructed symmetrically on a $L \times L$ square grid (for example, see Fig.~\ref{fig:1a} for CP and Fig.~\ref{fig:1b} for CB drum), the appropriate 
reflections are defined as follows: 
\[
R_v:(i,j)\mapsto (i,L-1-j), \quad 
R_h:(i,j)\mapsto (L-1-i,j), \quad 
D_1:(i,j)\mapsto (j,i).
\]
A reflection commutes with $\mathbb{C}$ only if it maps the set of sites $(i,j)$, with both $i$ and $j$ odd, to itself in a quantum drum. This already leads to a distinction between CP and CB drums generated on $L \times L$ grids when $L$ is odd versus when it is even. For odd $L$, $L-1$ is even, so $R_v$, $R_h$, and $D_1$ all map the set of sites $(i,j)$, with both $i$ and $j$ odd, to itself, and hence $\mathbb{C}$ commutes with $R_v$, $R_h$, and $D_1$.  On the other hand, for even $L$, $L-1$ is odd, so $R_v$ and $R_h$ do not map the set of sites $(i,j)$, with both $i$ and $j$ odd, to itself, and hence $\mathbb{C}$ does not commute with either. However, $D_1$ still maps this set to itself and, thus, $\mathbb{C}$ commutes with $D_1$. This difference between odd and even $L$ is explicitly demonstrated for CP drums on $7 \times 7$ and $8 \times 8$ grids in Fig.~\ref{fig:oddeven}. Thus, for odd $L$, calculating $|\mathrm{Tr}(\mathbb{C}P_S)|$ after resolving $R_h, R_v$ and $D_1$ should give the tightest bound on the number of zero modes, while for even $L$, we need to do this only after resolving $D_1$. For odd $L$, we note here that resolving in $R_h=\pm 1$, $R_v=\pm 1$, and $D_1=\pm 1$ does not lead to $2^3=8$ sectors, but only $6$ sectors, since $R_h, R_v, D_1$ do not mutually commute for all parities (as discussed in Sec.~\ref{subsec:drums_reflection_sectors}). We check the effectiveness of this lower bound in several cases by comparing with ED data from finite-sized CP and CB drums defined on $L \times L$ grids. We show all such finite-sized CP drums on $L \times L$ grids, with $L$ even (Fig.~\ref{fig:CP_even}) and odd (Fig.~\ref{fig:CP_odd}), and finite-sized CB drums on various $L \times L$ grids (Fig.~\ref{fig:CB_drums}) where the zero mode degeneracy and their chiralities have been calculated from ED and compared to the lower bound from $|\mathrm{Tr}(\mathbb{C}P_S)|$.

In Table.~\ref{tab:evenCP}, Table.~\ref{tab:oddCP}, and Table.~\ref{tab:CB}, we list the different symmetry sectors for various finite-sized CP and CB drums on various $L \times L$ grids and their chiral imbalances, defined as the difference between the number of Fock states with chirality $C=+1$ and $C=-1$ in the appropriate symmetry sectors, respectively. This imbalance equals the trace of the chirality operator $\mathrm{Tr}(\mathbb{C}P_S)$ in the appropriate symmetry sector $S$. We also report, for such finite drums, the number of zero modes in each symmetry sector from ED and their individual chiralities. Remarkably, the lower bound is saturated in all the finite-sized CP and CB drums we have studied numerically, since all the zero modes have $C=+1$ or $C=-1$ in each symmetry-resolved sector. The only exception is provided by the CP drum on a $7 \times 7$ grid where the bound suggests $3$ ($0$) zero modes with $C=+1$ ($C=-1$) for the sector with $R_v=+1, R_h=+1, D_1=-1$, whereas ED gives two extra zero modes with opposite chirality in this sector (see Table.~\ref{tab:oddCP}). Thus, the numerical computations illustrate the importance of calculating $\mathrm{Tr}(\mathbb{C}P_s)$ rather than $\mathrm{Tr}(\mathbb{C})$ to prevent the cancellation of zero modes of different chiralities between symmetry-resolved sectors. For example, while the CP drum on a $10 \times 10$ grid has $78$ zero modes (Table.~\ref{tab:evenCP}), $39$ of these modes have $C=+1$ and $39$ of them have $C=-1$, which makes $\mathrm{Tr}(\mathbb{C})=0$ without any symmetry resolution. Another striking feature that is immediately clear from the tables is that the number of zero modes increases far more slowly than $\sqrt{\mathcal{D}}$ for these drums. For example, while $\mathcal{D}=250960$ for the CP drum on a $10 \times 10$ grid, it has only $78$ zero modes instead of $O(500)$. We will attempt a qualitative understanding of this phenomenon in the next subsections. 

\begin{table}[H]
\centering
\small
\setlength{\tabcolsep}{6pt}
\renewcommand{\arraystretch}{1.2}
\begin{tabular}{cccccc r@{}l r@{}l c}
\toprule
\makecell{Grid\\Size} & \makecell{$\mathcal{D}$} & Symmetry Sector & \makecell{$\mathcal{D}_S$} &
$N^{s}_+$ & $N^{s}_-$ &
\multicolumn{2}{c}{\makecell{$|N^{s}_+ - N^{s}_-|$\\$= |{\rm Tr}(P_{s}\mathbb{C})|$}} &
\multicolumn{2}{c}{\makecell{Zero\\modes (ED)}} & $(C_+, C_-)$ \\
\midrule
\multirow{2}{*}{\shortstack{6×6\\(Fig.~\ref{fig:CP_even6})}} & \multirow{2}{*}{89}
 & $D_1^{+}$ & 59  & 31    & 28    &  3 & \rdelim]{2}{5pt}[5]  &  3 & \rdelim]{2}{5pt}[5]  & (3,0) \\
 & & $D_1^{-}$ & 30  & 16    & 14    &  2 &                      &  2 &                      & (2,0) \\
\midrule
\multirow{2}{*}{\shortstack{8×8\\(Fig.~\ref{fig:CP_even8})}} & \multirow{2}{*}{2696}
 & $D_1^{+}$ & 1458 & 730  & 728   &  2 & \rdelim]{2}{5pt}[4]  &  2 & \rdelim]{2}{5pt}[4]  & (2,0) \\
 & & $D_1^{-}$ & 1238 & 618  & 620   &  2 &                      &  2 &                      & (0,2) \\
\midrule
\multirow{2}{*}{\shortstack{10×10 \\(Fig.~\ref{fig:CP_even10})}} & \multirow{2}{*}{250960}
 & $D_1^{+}$ & 127047 & 63504 & 63543 & 39 & \rdelim]{2}{5pt}[78] & 39 & \rdelim]{2}{5pt}[78] & (0,39) \\
 & & $D_1^{-}$ & 123913 & 61976 & 61937 & 39 &                      & 39 &                      & (39,0) \\
\bottomrule
\end{tabular}
\caption{Zero mode count of CP drums on $L \times L$ grids, with even $L$, corresponding to Fig.~\ref{fig:CP_even}. The second column lists the total Hilbert space dimension $\mathcal{D}$, and the fourth column the sector-resolved Hilbert space dimension, $\mathcal{D}_S$, for the symmetry sectors in the third column. $N_{\pm}$ are the numbers of Fock states in the $C=\pm1$ chirality sectors, whose difference gives the sector-resolved chiral imbalance in the next column. The penultimate column lists the sector-resolved number of zero modes from exact diagonalization, with their chirality in the final column.}
\label{tab:evenCP}
\end{table}

\begin{table}[H]
\centering
\small
\setlength{\tabcolsep}{6pt}
\renewcommand{\arraystretch}{1.2}
\begin{tabular}{cccccc r@{}l r@{}l c}
\toprule
\makecell{Grid\\Size} & \makecell{$\mathcal{D}$} & Symmetry Sector & \makecell{$\mathcal{D}_S$} &
$N^{s}_+$ & $N^{s}_-$ &
\multicolumn{2}{c}{\makecell{$|N^{s}_+ - N^{s}_-|$\\$= |{\rm Tr}(P_{s}\mathbb{C})|$}} &
\multicolumn{2}{c}{\makecell{Zero\\modes (ED)}} & $(C_+, C_-)$ \\
\midrule
\multirow{6}{*}{\shortstack{5×5\\(Fig.~\ref{fig:CP_odd5})}} & \multirow{6}{*}{24}
 & $R_v^{+}R_h^{+}D_1^{+}$ & 8  & 5  & 3  & 2 & \rdelim]{6}{5pt}[6] & 2 & \rdelim]{6}{5pt}[6] & (2,0) \\
 & & $R_v^{+}R_h^{+}D_1^{-}$ & 1  & 1  & 0  & 1 & & 1 & & (1,0) \\
 & & $R_v^{+}R_h^{-}$ & 5  & 2  & 3  & 1 & & 1 & & (0,1) \\
 & & $R_v^{-}R_h^{+}$ & 5  & 2  & 3  & 1 & & 1 & & (0,1) \\
 & & $R_v^{-}R_h^{-}D_1^{-}$ & 0  & 0  & 0  & 0 & & 0 & & (0,0) \\
 & & $R_v^{-}R_h^{-}D_1^{+}$ & 5  & 2  & 3  & 1 & & 1 & & (0,1) \\
\midrule
\multirow{6}{*}{\shortstack{7×7\\(Fig.~\ref{fig:CP_odd7})}} & \multirow{6}{*}{473}
 & $R_v^{+}R_h^{+}D_1^{+}$ & 85  & 47 & 38 & 9 & \rdelim]{6}{5pt}[25] & 9 & \rdelim]{6}{5pt}[27] & (9,0) \\
 & & $R_v^{+}R_h^{+}D_1^{-}$ & 45  & 24 & 21 & 3 & & 5 & & (4,1) \\
 & & $R_v^{+}R_h^{-}$ & 113 & 54 & 59 & 5 & & 5 & & (0,5) \\
 & & $R_v^{-}R_h^{+}$ & 113 & 54 & 59 & 5 & & 5 & & (0,5) \\
 & & $R_v^{-}R_h^{-}D_1^{-}$ & 40  & 19 & 21 & 2 & & 2 & & (0,2) \\
 & & $R_v^{-}R_h^{-}D_1^{+}$ & 77  & 39 & 38 & 1 & & 1 & & (1,0) \\
\midrule
\multirow{4}{*}{\shortstack{9×9 \\(Fig.~\ref{fig:CP_odd9})}} & \multirow{4}{*}{22530}
 & $D_1^{+}D_2^{+}$ & 5873 & 2949 & 2924 & 25 & \rdelim]{4}{5pt}[90] & 25 & \rdelim]{4}{5pt}[90] & (25,0) \\
 & & $D_1^{+}D_2^{-}$ & 5787 & 2882 & 2905 & 23 & & 23 & & (0,23) \\
 & & $D_1^{-}D_2^{+}$ & 5433 & 2706 & 2727 & 21 & & 21 & & (0,21) \\
 & & $D_1^{-}D_2^{-}$ & 5437 & 2729 & 2708 & 21 & & 21 & & (21,0) \\
\bottomrule
\end{tabular}
\caption{Zero mode count of CP drums on $L \times L$ grids, with odd $L$, corresponding to Fig.~\ref{fig:CP_odd}. The second column lists the total Hilbert space dimension $\mathcal{D}$, and the fourth column the sector-resolved Hilbert space dimension, $\mathcal{D}_S$, for the symmetry sectors in the third column. $N_{\pm}$ are the numbers of Fock states in the $C=\pm1$ chirality sectors, whose difference gives the sector-resolved chiral imbalance in the next column. The penultimate column lists the sector-resolved number of zero modes from exact diagonalization, with their chirality in the final column.}
\label{tab:oddCP}
\vspace{1.0em}
\end{table}

\begin{table}[H]
\centering
\small
\setlength{\tabcolsep}{6pt}
\renewcommand{\arraystretch}{1.2}
\begin{tabular}{cccccc r@{}l r@{}l c}
\toprule
\makecell{Grid\\Size} & \makecell{$\mathcal{D}$} & Symmetry Sector & \makecell{$\mathcal{D}_S$} &
$N^{s}_+$ & $N^{s}_-$ &
\multicolumn{2}{c}{\makecell{$|N^{s}_+ - N^{s}_-|$\\$= |{\rm Tr}(P_{s}\mathbb{C})|$}} &
\multicolumn{2}{c}{\makecell{Zero\\modes (ED)}} & $(C_+, C_-)$ \\
\midrule
\multirow{2}{*}{\shortstack{6×6\\(Fig.~\ref{fig:CB6})}} & \multirow{2}{*}{72}
 & $D_1^{+}$ & 51 & 26 & 25 & 1 & \rdelim]{2}{5pt}[2] & 1 & \rdelim]{2}{5pt}[2] & (1,0) \\
 & & $D_1^{-}$ & 21 & 10 & 11 & 1 & & 1 & & (0,1) \\
\midrule
\multirow{4}{*}{\shortstack{7×7\\(Fig.~\ref{fig:CB7})}} & \multirow{4}{*}{273}
 & $D_1^{+}D_2^{+}$ & 90 & 47 & 43 & 4 & \rdelim]{4}{5pt}[9] & 4 & \rdelim]{4}{5pt}[9] & (4,0) \\
 & & $D_1^{+}D_2^{-}$ & 84 & 41 & 43 & 2 & & 2 & & (0,2) \\
 & & $D_1^{-}D_2^{+}$ & 51 & 26 & 25 & 1 & & 1 & & (1,0) \\
 & & $D_1^{-}D_2^{-}$ & 48 & 23 & 25 & 2 & & 2 & & (0,2) \\
\midrule
\multirow{4}{*}{\shortstack{8×8\\(Fig.~\ref{fig:CB8})}} & \multirow{4}{*}{1625}
 & $D_1^{+}D_2^{+}$ & 510 & 256 & 254 & 2 & \rdelim]{4}{5pt}[17] & 2 & \rdelim]{4}{5pt}[17] & (2,0) \\
 & & $D_1^{+}D_2^{-}$ & 418 & 208 & 210 & 2 & & 2 & & (0,2) \\
 & & $D_1^{-}D_2^{+}$ & 331 & 169 & 162 & 7 & & 7 & & (7,0) \\
 & & $D_1^{-}D_2^{-}$ & 366 & 180 & 186 & 6 & & 6 & & (0,6) \\
\midrule
\multirow{4}{*}{\shortstack{9×9\\(Fig.~\ref{fig:CB9})}} & \multirow{4}{*}{7440}
 & $D_1^{+}D_2^{+}$ & 2040 & 1029 & 1011 & 18 & \rdelim]{4}{5pt}[54] & 18 & \rdelim]{4}{5pt}[54] & (18,0) \\
 & & $D_1^{+}D_2^{-}$ & 1998 & 987 & 1011 & 24 & & 24 & & (0,24) \\
 & & $D_1^{-}D_2^{+}$ & 1707 & 858 & 849 & 9 & & 9 & & (9,0) \\
 & & $D_1^{-}D_2^{-}$ & 1695 & 846 & 849 & 3 & & 3 & & (0,3) \\
\midrule
\multirow{2}{*}{\shortstack{10×10 \\(Fig.~\ref{fig:CB10})}} & \multirow{2}{*}{231200}
 & $D_1^{+}$ & 117840 & 58910 & 58930 & 20 & \rdelim]{2}{5pt}[40] & 20 & \rdelim]{2}{5pt}[40] & (0,20) \\
 & & $D_1^{-}$ & 113360 & 56690 & 56670 & 20 & & 20 & & (20,0) \\
\midrule
\multirow{2}{*}{\shortstack{10×10 (CB-II)\\(Fig.~\ref{fig:CB-II10})}} & \multirow{2}{*}{6728}
 & $D_1^{+}$ & 3512 & 1764 & 1748 & 16 & \rdelim]{2}{5pt}[32] & 16 & \rdelim]{2}{5pt}[32] & (16,0) \\
 & & $D_1^{-}$ & 3216 & 1600 & 1616 & 16 & & 16 & & (0,16) \\
\bottomrule
\end{tabular}

\caption{Zero mode count of CB drums on various $L \times L$ grids (with $L$ being even or odd) corresponding to Fig.~\ref{fig:CB_drums}. The second column lists the total Hilbert space dimension, $\mathcal{D}$, and the fourth column lists the sector-resolved Hilbert space dimension, $\mathcal{D}_S$, for the symmetry sectors in the third column. $N_{\pm}$ are the numbers of Fock states in the $C=\pm1$ chirality sectors, whose difference gives the sector-resolved chiral imbalance in the next column. The penultimate column lists the sector-resolved number of zero modes from exact diagonalization, with their chiralities in the final column.}
\label{tab:CB}
\end{table}

\subsection{Geometrical interpretation of the reflection-resolved chiral index}

We now provide a geometrical interpretation of the lower bound on the number of exact zero modes obtained by resolving the diagonal reflection symmetry $D_1$ of the 2D quantum drums. In particular, we show that evaluating the reflection-resolved chiral index reduces to evaluating an operator supported on the diagonal of the 2D lattice. This observation also offers a possible explanation for why the number of exact zero modes in the 2D quantum drums considered here can be much smaller than $\sqrt{\mathcal{D}}$ in contrast to the drum corresponding to the wire~\cite{Chattopadhyay2023}, where the number of zero modes does scale as $\sqrt{\mathcal{D}}$ (with $\mathcal{D}$ being the Hilbert space dimension of the corresponding drum).

\subsubsection{Reflection-resolved chiral index for the wire}
\label{subsec:chiralindexwire}
\begin{figure}[htbp]
    \centering
    \includegraphics[width=0.8\textwidth]{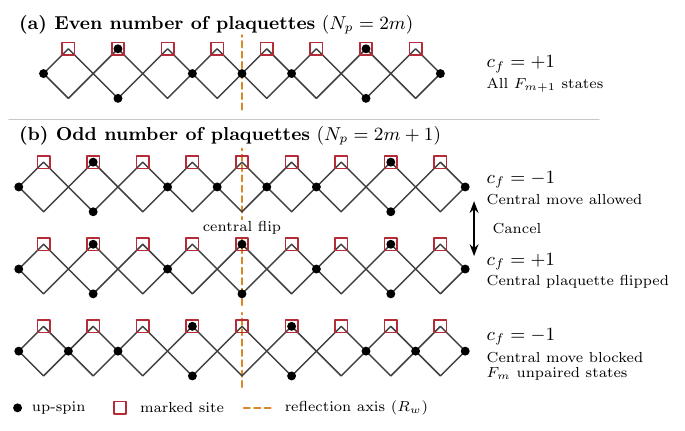}
    \caption{Geometrical interpretation of the reflection-resolved 
    chiral index for wires containing (a) an even and (b) an odd 
    number of plaquettes. The black filled circles denote up-spins, 
    the red open squares denote the sites appearing in the 
    definition of the chiral operator $C_w$, and the orange 
    dashed line represents the reflection axis associated with 
    $R_w$. 
    (a) For an even number of plaquettes ($N_p=2m$), all marked 
    sites occur in reflection-related pairs. Consequently, all 
    $F_{m+1}$ reflection-invariant Fock states have chirality 
    $c_f=+1$.
    (b) For an odd number of plaquettes ($N_p=2m+1$), the 
    chirality of a reflection-invariant Fock state is determined 
    solely by the spin at the marked site of the central plaquette. 
    Whenever the central plaquette can undergo a ring-exchange 
    move, the two configurations related by this move have 
    opposite chiralities and their contributions to 
    $\operatorname{Tr}(C_wR_w)$ cancel. The remaining $F_m$ 
    reflection-invariant Fock states, for which the central 
    plaquette is blocked, have chirality $c_f=-1$ and contribute 
    to the net chiral imbalance.}
    \label{fig:wire_chiral_index}
\end{figure}

To understand the geometrical origin of the reflection-resolved chiral index, we first consider the simpler case of the quasi-1D wire (Sec.~\ref{subsec:drum_wires}), which is equivalent to the 1D PXP model with open boundary conditions~\cite{Chattopadhyay2023}. Here, we formulate zero-mode counting directly in terms of the wire geometry. Following Ref.~\cite{Chattopadhyay2023}, we choose one site $\mathbf r_i$ from each elementary plaquette, lying on the diagonal perpendicular to the wire and on the same side of the wire for all plaquettes to define the chiral operator:
\begin{equation}
    \mathbb{C}_w=\prod_{i=1}^{N_p}\sigma^z_{\mathbf r_i},
    \label{eq:chiralop_wire}
\end{equation}
where the sites involved in defining the chiral operator are marked as open squares (in red) in Fig.~\ref{fig:wire_chiral_index}, both for even and odd $N_p$. Each allowed ring-exchange move reverses precisely one of the spins entering this product in Eq.~\ref{eq:chiralop_wire}. Consequently, $\mathbb{C}_w$ anticommutes with the Hamiltonian $H_w$ restricted to the wire's Hilbert space. The wire also possesses a reflection symmetry $R_w$ about its perpendicular bisector, which maps plaquette $i$ onto plaquette $N_p+1-i$. Since $ R_w$ maps the set of marked sites onto itself, we have $[\mathbb{C}_w, R_w]=0$, leading to protected zero modes. The key observation is that, for reflection-invariant Fock states, the contributions of the reflection-related marked sites in Fig.~\ref{fig:wire_chiral_index} to $\mathbb{C}_w$ multiply to unity. Only the marked sites that are unpaired by a reflection can contribute a nontrivial sign. For the wire, there is a single such marked site when the number of plaquettes is odd, and none when it is even. 

The projection operators onto the two reflection sectors with $R_w=\pm 1$ are
\begin{equation}
P_w^\pm=\frac{\mathbb I\pm R_w}{2}.
\end{equation}
Since $\mathbb{C}_w$ commutes with $R_w$, chiral symmetry is preserved within each reflection sector. Let $N_{w,c}^{(r)}$ denote the number of basis states with chirality $c=\pm1$ in the reflection sector $r=\pm1$. The signed chiral imbalance is
\begin{equation}
    \mathcal I_{w,r}=N_{w,+}^{(r)}-N_{w,-}^{(r)}
=\operatorname{Tr}(\mathbb{C}_w P_w^r).
\end{equation}
The trace is taken over the full Hilbert space of the wire. Substituting the projectors gives
\begin{equation}
\mathcal I_{w,\pm}=\frac12\left[\operatorname{Tr}(\mathbb{C}_w)
\pm\operatorname{Tr}(\mathbb{C}_w R_w)\right].
\end{equation}
The index theorem guarantees that $N_{0,w}^{(r)}\geq |\mathcal I_{w,r}|$, where $N_{0,w}^{(r)}$ denotes the number of zero modes in the reflection sector $r$. Adding the bounds in the two sectors yields
\begin{eqnarray}
N_{0,w}\geq &\frac12|\operatorname{Tr}(\mathbb{C}_w)+\operatorname{Tr}(\mathbb{C}_w R_w)| +\frac12|\operatorname{Tr}(\mathbb{C}_w)-\operatorname{Tr}(\mathbb{C}_w R_w)|.
\end{eqnarray}
where $N_{0,w}$ represents the total number of zero modes. Using the identity $ (|a+b|+|a-b|)/2=\max(|a|,|b|)$, we obtain
\begin{equation}
N_{0,w}\geq\max\left\{|\operatorname{Tr}(\mathbb{C}_w)|,
|\operatorname{Tr}(\mathbb{C}_w R_w)|\right\}.
\label{eq:indexthbound_wire}
\end{equation}
We will see below that while $|\operatorname{Tr}(\mathbb{C}_w)| \leq 1$, $|\operatorname{Tr}(\mathbb{C}_w R_w)|$ does scale as $\sqrt{\mathcal{D}}$.

To evaluate the reflection-dependent contribution in Eq.~\ref{eq:indexthbound_wire}, we use the original Fock basis $\mathcal F_w$. Since $\mathbb{C}_w|f\rangle=c_f|f\rangle$, with $c_f=\pm1$, we have
\begin{eqnarray}
\operatorname{Tr}(C_wR_w)&=\sum_{f\in\mathcal F_w}\langle f|C_wR_w|f\rangle =\sum_{f\in\mathcal F_w}c_f\langle f|R_w|f\rangle =\sum_{f\in\mathcal F_{R_w}}c_f.
\label{eq:trace_cal_Rw}
\end{eqnarray}
Here $\mathcal F_{R_w}$ is the set of reflection-invariant Fock states. The last equality follows because reflection permutes the orthonormal Fock states, so that $\langle f|R_w|f\rangle$ is unity for invariant states and zero otherwise. For such reflection-symmetric Fock states, the orientations of the marked spins on reflection-related plaquettes are identical (Fig.~\ref{fig:wire_chiral_index}). Their contribution to $c_f$ therefore multiplies to $+1$ in Eq.~\ref{eq:trace_cal_Rw}. If $N_p = 2m$ (Fig.~\ref{fig:wire_chiral_index} (a)), all marked sites are paired and $c_f = +1$ for each term in Eq.~\ref{eq:trace_cal_Rw}. If $N_p = 2m+1$ (Fig.~\ref{fig:wire_chiral_index} (b)), only the central marked site is unpaired, and the sign of $c_f$ for each term in Eq.~\ref{eq:trace_cal_Rw} is determined by that spin. Thus, on reflection-invariant states, the chiral operator reduces to the identity for even $N_p$ and to the point operator
\begin{equation}
    \mathbb{C}_{\mathrm{point}}=\sigma^z_{\mathbf r_{m+1}}
    \label{eq:pointop}
\end{equation}
for odd $N_p$. Note that this reduction applies only to the states contributing to $\mathrm{Tr}(\mathbb{C}_w R_w)$, and is not an operator identity.

All Fock states of a wire with $N_p$ plaquettes can be generated from a reference configuration, where all up-spins are along the length of the wire, by flipping plaquettes such that the up-spins on a plaquette are replaced by down-spins, and vice versa. Since neighboring plaquettes cannot be simultaneously flipped due to the Hilbert space constraints, the number $N_w(N_p)$ of Fock states satisfies $N_w(N_p)=N_w(N_p-1)+N_w(N_p-2)$, with $N_w(0)=1$ and $N_w(1)=2$. Hence, the Hilbert-space dimension of the wire equals $\mathcal D_w=N_w(N_p)=F_{N_p+2}$ where $F_n$ denotes the $n$-th Fibonacci number, with $F_0=0$ and $F_1=1$. For a wire with $N_p=2m$ plaquettes, reflection symmetry requires the two central plaquettes to have identical flipped or unflipped status with respect to the reference state. Since they are nearest neighbors, they must, therefore, both be unflipped. The remaining $m-1$ plaquettes on one side of the reflection axis can have any allowed configuration, while the configuration on the other side is uniquely determined by the reflection symmetry. The number of reflection-invariant Fock states is therefore $N_w(m-1)=F_{m+1}$. Since all these states have positive chirality, we obtain
\begin{equation}
\operatorname{Tr}(\mathbb{C}_wR_w)=F_{m+1},\qquad N_p=2m.
\label{eq:lowerbound_evenNp}
\end{equation}
for even $N_p=2m$. For $N_p=2m+1$ plaquettes, states with a flipped central plaquette have positive chirality and occur in $F_{m+1}$
configurations; those with an unflipped central plaquette have negative chirality and occur in $F_{m+2}$
configurations. The states for which the central plaquette can flip cancel in opposite-chirality pairs (see Fig.~\ref{fig:wire_chiral_index}(b)).
The remaining states have it blocked by flipped neighbors, leaving
\begin{eqnarray}
\operatorname{Tr}(\mathbb{C}_wR_w)&=&F_{m+1}-F_{m+2} \nonumber\\
&=&-F_m,\qquad N_p=2m+1.
\label{eq:lowerbound_oddNp}
\end{eqnarray}
From Eq.~\ref{eq:lowerbound_evenNp} and Eq.~\ref{eq:lowerbound_oddNp}, it is clear that $|\operatorname{Tr}(\mathbb{C}_wR_w)| \sim \sqrt{\mathcal{D}}$ for $N_p \gg 1$. For completeness, we can also evaluate the full-space chiral imbalance analytically. A configuration containing $k$ flipped plaquettes has chirality $(-1)^{N_p-k}$, and there are $\binom{N_p-k+1}{k}$ such configurations. Thus,
\begin{equation}
\operatorname{Tr}(\mathbb{C}_w)=\sum_{k=0}^{\lfloor(N_p+1)/2\rfloor}
(-1)^{N_p-k}\binom{N_p-k+1}{k}.
\end{equation}
Writing this trace as $T_{N_p}$, the configurations with the last plaquette unflipped contribute $-T_{N_p-1}$, whereas those with the last plaquette flipped and its neighbor unflipped contribute $-T_{N_p-2}$. Hence $T_n=-T_{n-1}-T_{n-2}$ for $n\geq2$, with $T_0=1$ and $T_1=0$. The sequence is periodic, taking the values $1,0,-1$ repeatedly, and therefore $|T_n|\leq1$.

\subsubsection{Reflection-resolved chiral index and effective line operator for 2D quantum drums}
\label{subsec:chiralindex2d}
We now turn to CP and CB quantum drums and apply the same formalism as in Sec.~\ref{subsec:chiralindexwire} to obtain the corresponding reflection-resolved bound. The chiral operator, as defined in Eq.~\ref{eq:chiral}, is given by $\mathbb{C}=\prod_{\substack{i\in\mathrm{odd}\\j\in\mathrm{odd}}}
\sigma^z_{i,j}$ where the product is restricted to the sites belonging to the CP or CB drum. As discussed before, the diagonal reflection operator \(D_1\), which exchanges the coordinates of the lattice sites according to \((i,j)\rightarrow(j,i)\), commutes with $\mathbb{C}$ and with the Hamiltonian. The Hilbert space of the quantum drum can therefore be decomposed into two invariant subspaces corresponding to the eigenvalues \(D_1=\pm1\). The projection operators onto these subspaces are given by
\begin{equation}
P_{D_1}^{\pm}=\frac{\mathbb I\pm D_1}{2}.
\end{equation}
Following the analysis for the wire, the signed chiral imbalances in the two diagonal reflection sectors are
\begin{equation}
\mathcal I_\pm=\operatorname{Tr}(\mathbb{C}P_{D_1}^\pm)
=\frac12[\operatorname{Tr}(\mathbb{C})\pm\operatorname{Tr}(\mathbb{C}D_1)].
\end{equation}
Proceeding exactly as for the wire, we then obtain
\begin{equation}
N_0\geq
\max\left\{
|\operatorname{Tr}(\mathbb{C})|,
|\operatorname{Tr}(\mathbb{C}D_1)|
\right\}.
\end{equation}
where $N_0$ refers to the number of exact zero modes. Thus, resolving the diagonal reflection symmetry can provide a stronger lower bound on the number of exact zero modes than the chiral imbalance of the full Hilbert space alone. In particular, even when \(\operatorname{Tr}(\mathbb{C})=0\), a nonzero value of \(\operatorname{Tr}(\mathbb{C}D_1)\) guarantees the existence of exact zero modes.

We now extend the point-operator reduction established for the wire to the 2D quantum drums. To understand the geometric significance of \(\operatorname{Tr}(\mathbb{C}D_1)\), we evaluate the trace in the original Fock basis of the quantum drum. Let $|f\rangle=|\{s_{i,j}^{(f)}\}\rangle$ denote a Fock state in the \(\sigma^z\) representation, where
\begin{equation}
\sigma^z_{i,j}|f\rangle
=s_{i,j}^{(f)}|f\rangle,
\qquad s_{i,j}^{(f)}=\pm1.
\end{equation}
Since the chiral operator is diagonal in this basis, we have
\begin{equation}
\mathbb{C}|f\rangle=c_f|f\rangle,
\qquad c_f=\pm1.
\end{equation}
As in the wire, only reflection-invariant Fock states contribute to the reflection-dependent trace. Denoting their set by $\mathcal F_{D_1}$, we obtain
\begin{equation}
\operatorname{Tr}(\mathbb{C}D_1)
=\sum_{f\in\mathcal F_{D_1}}c_f.
\end{equation}

For a Fock state invariant under diagonal reflection $D_1$, the spin configurations at the sites \((i,j)\) and \((j,i)\) must be identical, i.e.,
\begin{equation}
s_{i,j}^{(f)}=s_{j,i}^{(f)}.
\end{equation}

\begin{figure}[htbp]
    \centering
    \includegraphics[width=0.5\textwidth]{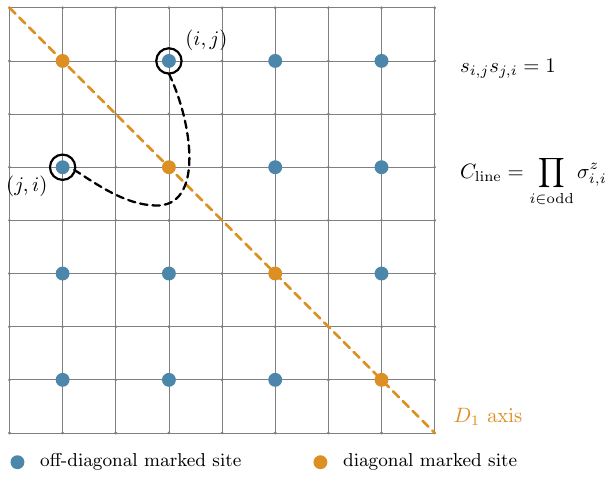}
    \caption{Geometrical illustration of the reduction of the 
    chiral operator $\mathbb{C}$ to the effective line operator 
    $\mathbb{C}_{\mathrm{line}}$ for Fock states invariant under the 
    diagonal reflection $D_1$. The blue circles denote the 
    off-diagonal sites with both coordinates odd, while the 
    orange circles denote the corresponding sites lying on 
    the principal diagonal (orange dashed line). For a 
    reflection-invariant Fock state, the spin configurations 
    at the reflection-related sites $(i,j)$ and $(j,i)$ 
    are identical. Consequently, their contributions to the 
    chiral eigenvalue square to $+1$, since 
    $s_{i,j}s_{j,i}=1$. Only the contributions from the 
    marked sites lying on the principal diagonal survive, 
    giving rise to the effective line operator 
    $\mathbb{C}_{\mathrm{line}}$.}
    \label{fig:line_operator}
\end{figure}
We now separate the sites appearing in the definition of the chiral operator into those lying on the principal diagonal and those lying away from it. Eq.~\ref{eq:chiral} can accordingly be rewritten as
\begin{equation}
\mathbb{C}=
\left(
\prod_{\substack{i<j\\i,j\in\mathrm{odd}}}
\sigma^z_{i,j}\sigma^z_{j,i}
\right)
\left(
\prod_{i\in\mathrm{odd}}\sigma^z_{i,i}
\right),
\end{equation}

with the products restricted to the corresponding marked sites of the quantum drum (Fig.~\ref{fig:line_operator}). When acting on a Fock state belonging to \(\mathcal F_{D_1}\), each pair of sites related by diagonal reflection contributes a factor
\begin{equation}
s_{i,j}^{(f)}s_{j,i}^{(f)}
=\left(s_{i,j}^{(f)}\right)^2=1.
\end{equation}

As illustrated in Fig.~\ref{fig:line_operator}, all 
contributions from sites lying away from the principal 
diagonal contribute $+1$ in a pairwise manner in the product defining the 
chiral eigenvalue. Only the contributions from the 
marked sites lying on the diagonal $D_1$ survive. This motivates the introduction of an effective line operator,
\begin{equation}
\mathbb{C}_{\mathrm{line}}
=\prod_{i\in\mathrm{odd}}\sigma^z_{i,i},
\label{eq:chiral_line_op}
\end{equation}
where the product is over the marked sites lying on the principal diagonal of the quantum drum (Fig.~\ref{fig:line_operator}). For every Fock state invariant under diagonal reflection $D_1$, we therefore have
\begin{equation}
\mathbb{C}|f\rangle=\mathbb{C}_{\mathrm{line}}|f\rangle,
\qquad f\in\mathcal F_{D_1}.
\label{eq:lineop}
\end{equation}
It is important to emphasize that Eq.~\ref{eq:lineop} does not imply the operator identity \(\mathbb{C}=\mathbb{C}_{\mathrm{line}}\) over the entire Hilbert space of the drum. Rather, their actions coincide on the set of reflection-invariant Fock states, which are precisely the states contributing to \(\operatorname{Tr}(\mathbb{C}D_1)\). We finally get
\begin{equation}
\operatorname{Tr}(\mathbb{C}D_1)
=\sum_{f\in\mathcal F_{D_1}}
\langle f|\mathbb{C}_{\mathrm{line}}|f\rangle.
\end{equation}

Let \(M_+\) and \(M_-\) denote the numbers of diagonal-reflection-invariant Fock states with eigenvalues \(+1\) and \(-1\), respectively, under \(\mathbb{C}_{\mathrm{line}}\). It follows that
\begin{equation}
\operatorname{Tr}(\mathbb{C}D_1)=M_+-M_-,
\end{equation}
whereas
\begin{equation}
\operatorname{Tr}(D_1)=M_++M_-.
\end{equation}
We thus obtain the following lower bound
\begin{equation}
N_0\geq
\max\left\{
|\operatorname{Tr}(\mathbb{C})|,
|M_+-M_-|
\right\}.
\end{equation}
The index depends on the difference, not the total, of these counts. Because $\mathbb{C}_{\mathrm{line}}$ acts along a line whose length grows with
the linear dimension of the drum, its eigenvalue for each reflection-symmetric Fock state depends on the full spin configuration along that line. This permits substantial cancellation between the two signs, unlike in the 1D case considered previously.

\subsubsection{Numerical evidence for enhanced cancellations}
Let \(\mathcal D_+\) and \(\mathcal D_-\) denote the Hilbert-space dimensions of the two diagonal reflection sectors with $D_1=+1$ and $D_1=-1$, respectively. The total number of reflection-invariant Fock states is given by
\begin{equation}
M_++M_-=
\operatorname{Tr}(D_1)
=\mathcal D_+-\mathcal D_-.
\end{equation}
Similarly, we also get
\begin{equation}
M_+-M_-=
\operatorname{Tr}(\mathbb{C}D_1)
=\mathcal I_+-\mathcal I_-.
\end{equation}
Thus, the numbers of reflection-invariant Fock states belonging to the two eigenvalue sectors of the effective line operator can be obtained independently from the symmetry-resolved Hilbert-space dimensions and the corresponding signed chiral imbalances:
\begin{eqnarray}
M_+&=&\frac{1}{2}
\left[
\mathcal D_+-\mathcal D_-
+\mathcal I_+-\mathcal I_-
\right], \nonumber \\
M_-&=&\frac{1}{2}
\left[
\mathcal D_+-\mathcal D_-
-\mathcal I_++\mathcal I_-
\right].
\end{eqnarray}

As a representative example, consider the CP quantum drum on a \(10\times10\) grid. The total Hilbert-space dimension is \(\mathcal D=250960\) (Table.~\ref{tab:evenCP}), while the dimensions of the two diagonal reflection sectors are (Table.~\ref{tab:evenCP})
\[
\mathcal D_+=127047,\qquad
\mathcal D_-=123913.
\]
The corresponding signed chiral imbalances, obtained from the data in Table.~\ref{tab:evenCP}, are
\[
\mathcal I_+=63504-63543=-39,
\]
and
\[
\mathcal I_-=61976-61937=39.
\]
Consequently,
\[
M_++M_-=3134,
\]
whereas
\[
M_+-M_-=-78.
\]
We therefore obtain
\[
M_+=1528,\qquad M_-=1606.
\]
Although the total number of diagonal-reflection-invariant Fock states is $M_+ + M_-=3134$, the contributions from the two eigenvalue sectors of the effective line operator almost completely cancel, leaving a net chiral imbalance of magnitude $78$. Since \(\operatorname{Tr}(\mathbb{C})=0\) for this quantum drum, the reflection-resolved lower bound is
\[
N_0\geq78,
\]
which is saturated by the number of exact zero modes obtained from ED. 

The corresponding analysis for the CB quantum drum on a \(10\times10\) grid yields (see Table.~\ref{tab:CB})
\[
M_++M_-=4480,
\]
and
\[
M_+-M_-=-40,
\]
giving
\[
M_+=2220,\qquad M_-=2260.
\]
Once again, despite the large number of reflection-invariant Fock states, the net contribution to the chiral index is relatively small because the contributions from the two eigenvalue sectors of the line operator nearly cancel. The results for several CP and CB quantum drums are summarized in Table.~\ref{tab:reflection_invariant_chirality}.
\begin{table}[htbp]
\centering
\small
\setlength{\tabcolsep}{4pt}
\renewcommand{\arraystretch}{1.3}
\begin{tabular}{lcccccccc}
\hline\hline
Drum & Grid size & $\mathcal{D}$ 
& $\sqrt{\mathcal{D}}$
& $M_+$ & $M_-$
& $M_++M_-$
& $|M_+-M_-|$
& $N_0^{\mathrm{ED}}$ \\
\hline
CP    & $6\times6$   
& 89     & 9.43   & 15   & 14   & 29   & 1  & 5  \\
CP    & $8\times8$   
& 2696   & 51.92  & 112  & 108  & 220  & 4  & 4  \\
CP  & $10\times10$ 
& 250960 & 500.96 & 1528 & 1606 & 3134 & 78 & 78 \\
\hline
CB    & $6\times6$   
& 72     & 8.49   & 16   & 14   & 30   & 2  & 2  \\
CB  & $10\times10$ 
& 231200 & 480.83 & 2220 & 2260 & 4480 & 40 & 40 \\
CB-II & $10\times10$ 
& 6728   & 82.02  & 164  & 132  & 296  & 32 & 32 \\
\hline\hline
\end{tabular}
\caption{Counting statistics of the diagonal-reflection-invariant 
Fock states for different CP and CB quantum drums. Here, 
$\mathcal{D}$ denotes the total Hilbert-space dimension, 
while $M_+$ and $M_-$ denote the numbers of 
diagonal-reflection-invariant Fock states with eigenvalues 
$+1$ and $-1$, respectively, under the effective line operator 
$\mathbb{C}_{\mathrm{line}}$. The quantity $M_++M_-$ gives the total 
number of diagonal-reflection-invariant Fock states, whereas 
$|M_+-M_-|=|\operatorname{Tr}(\mathbb{C}D_1)|$ gives their net 
contribution to the reflection-resolved chiral index. 
The last column denotes the total number of exact zero modes 
obtained from exact diagonalization. For the $6\times6$ CP 
drum, the full-space chiral imbalance provides a stronger 
lower bound than $|\operatorname{Tr}(\mathbb{C}D_1)|$.}
\label{tab:reflection_invariant_chirality}
\end{table}

To quantify the extent of cancellation between the two contributions, we define the normalized chiral imbalance
\begin{equation}
\eta_{D_1}
=\frac{|M_+-M_-|}{M_++M_-}.
\end{equation}
A value of \(\eta_{D_1}=1\) corresponds to no cancellation, as occurs for reflection-invariant Fock states of the even-length wire drums (Sec.~\ref{subsec:chiralindexwire}). On the other hand, \(\eta_{D_1}\ll1\) indicates substantial cancellation between contributions from reflection-invariant Fock states with opposite chiralities. For the CP and CB quantum drums on \(10\times10\) grids, we obtain
\[
\eta_{D_1}^{\mathrm{CP}}
=\frac{78}{3134}
\simeq0.0249,
\]
and
\[
\eta_{D_1}^{\mathrm{CB}}
=\frac{40}{4480}
\simeq0.00893,
\]
respectively. Thus, the signed chiral imbalances constitute only approximately \(2.49\%\) and \(0.89\%\) of the total numbers of diagonal-reflection-invariant Fock states for the two quantum drums. It is particularly interesting to compare these numbers with the square root of the corresponding Hilbert-space dimensions. For these CP and CB drums, respectively, we have
\[
\sqrt{\mathcal D_{\mathrm{CP}}}
\simeq500.96,
\]
and
\[
\sqrt{\mathcal D_{\mathrm{CB}}}
\simeq480.83.
\]
In both cases, the total number of diagonal-reflection-invariant Fock states is considerably larger than the square root of the Hilbert-space dimension. Nevertheless, the number of exact zero modes is considerably smaller than this scale.

This demonstrates that the relatively small number of exact zero modes in these 2D quantum drums cannot be attributed simply to a small number of reflection-invariant Fock states. Rather, the reduction arises from strong cancellation between contributions from reflection-invariant Fock states with opposite eigenvalues under the effective line operator $\mathbb{C}_{\mathrm{line}}$.

\section{Conclusions}
\label{sec:conclusions}

We have investigated quantum-chaotic behavior in two-dimensional close-packed (CP) and checkerboard (CB) quantum drums arising in a constrained spin-$1/2$ model with plaquette-flip dynamics and subsystem symmetries. Although the full Hilbert space is strongly fragmented, the largest symmetry-resolved Krylov sectors display a consistent set of signatures of quantum chaos. Their level-spacing ratio distributions agree closely with the Gaussian orthogonal ensemble (GOE), and their spectral form factors exhibit a GOE-like dip--ramp--plateau structure. For both drum geometries, the onset of the ramp occurs at a time much shorter than the Heisenberg time, leaving a broad interval in which universal spectral correlations are visible. The Shannon entropies of mid-spectrum eigenstates also approach the GOE benchmark, indicating strong delocalization over the basis configurations within the corresponding connected fragments. Together, these results show that Hilbert-space fragmentation and quantum-chaotic dynamics are compatible: fragmentation partitions the dynamics into disconnected sectors, while sufficiently large sectors can nevertheless exhibit random-matrix spectral statistics and delocalized eigenstates.

Our OTOC analysis further illustrates how dynamics within these fragments depends on both the initial configuration and the locations of the source and probe operators. The leading short-time growth follows from the first non-vanishing nested-commutator contribution. Its onset order is therefore state-dependent and need not be inferred from spatial separation or from the existence of an individual sequence of allowed plaquette flips, since distinct sequences can interfere and cancel. At later times, the OTOCs fluctuate around values whose scale is captured by a Haar-random-unitary estimate within the drum's Hilbert space.

We have also characterized the exact zero modes protected by the interplay of chiral and lattice symmetries in CP and CB drums. Resolving spatial reflection symmetries that commute with the chiral operator yields index bounds that are generally stronger than the full-space chiral imbalance and are saturated by the exact zero-mode counts in most finite drums studied. We give these reflection-resolved indices a geometric interpretation: on Fock configurations invariant under diagonal reflection, contributions from reflection-related sites away from the axis contribute $+1$ pairwise in the chiral product, leaving an effective line operator supported on the reflection axis. The index thus becomes a signed count of reflection-invariant configurations, with signs determined by this line operator. In the two-dimensional drums, substantial cancellations between opposite signs explain why the observed zero-mode counts can be much smaller than both the number of reflection-invariant configurations and $\sqrt{\mathcal D}$ at the accessible sizes. This contrasts with the $\sqrt{\mathcal D}$ scaling found in several previously studied models with protected mid-spectrum zero modes. Determining the asymptotic scaling of the zero-mode count with the Hilbert-space dimension $\mathcal{D}$ remains an open analytical problem.

Our results establish CP and CB quantum drums as a useful platform for studying quantum chaos in constrained systems beyond one dimension. By exploiting dynamically selected drum geometries and subsystem-symmetry sectors, this construction makes exact diagonalization of the full fragment spectrum possible on relatively large two-dimensional lattices: in this work, we reach $100$ sites for CP drums and $84$ sites for CB drums. This scale allows us to examine spectral correlations, eigenstate delocalization, operator spreading, and chiral zero modes in symmetry-resolved connected fragments, while retaining access to the full spectrum of each selected drum. It would be interesting to extend this approach to other drum geometries and subsystem-symmetric constraints, and to investigate how these diagnostics evolve as fragment connectivity and size vary.

\section*{Acknowledgements}

A.P. and A.C. acknowledge the Indian Association for the Cultivation of Science (IACS), Kolkata, for providing access to its computational facilities. A.P. thanks the Department of Computer Science, Ramakrishna Mission Vivekananda Educational and Research Institute (RKMVERI), for computational support under the DST-FIST program, Government of India (Grant No. SR/FST/MS-I/2022/116).  A.C. thanks Bhaskar Mukherjee for discussions.  K.S. thanks DST for support through project JCB/2021/000030. The authors used ChatGPT (OpenAI), GPT‑6.1, for help with computation and to help refine the presentation and articulation of scientific arguments. The authors critically evaluated and independently verified all
AI-assisted output and take full responsibility for the scientific content, calculations, results, interpretations, and
conclusions.

\begin{appendix}
\section{Derivation of the Haar-averaged probe matrix elements}
\label{app:otoc_haar_average}

We derive the Haar average used in Eq.~\eqref{eq:otoc_haar_second_moment}. Consider a Hermitian operator $V$ satisfying $V^2=I$ in a Hilbert space of dimension $\mathcal D>1$. Let $R$ be a unitary matrix drawn from the Haar measure on $U(\mathcal D)$, and define $X=R^\dagger VR$. In the application to Sec.~\ref{subsec:otoc-late}, $V=V_j$ and the Hilbert space is that of a single quantum drum.

\paragraph{Random conjugation and ensemble averaging.}
If $V|k\rangle=v_k|k\rangle$, then
\[
 X(R^\dagger|k\rangle)=R^\dagger V|k\rangle=v_kR^\dagger|k\rangle.
\]
Thus, conjugation preserves the eigenvalues of $V$ but changes its eigenvectors relative to the fixed Fock basis. In particular, $X^\dagger=X$, $X^2=I$ and $\operatorname{Tr}X=\operatorname{Tr}V$. The Haar measure is normalized and invariant under left and right multiplication by any fixed unitary matrix. For a function $g(R)$, the ensemble average means
\[
 \mathbb E_R[g(R)]=\int_{U(\mathcal D)}g(R)\,d\mu(R),\qquad \int d\mu(R)=1.
\]
Equivalently, this is the limiting arithmetic mean of $g(R)$ over independent Haar samples. Here the initial and final Fock configurations and the probe operator are held fixed; only $R$ varies. This is not a time average under the physical Hamiltonian. In particular, averaging a squared matrix element is different from squaring its average.

\paragraph{Reduction to two second moments.}
For any fixed unitary $S$, $S^\dagger XS=(RS)^\dagger V(RS)$ has the same distribution as $X$. Choosing $S$ to be a permutation of basis vectors shows that all diagonal matrix elements have identical second moments, and all off-diagonal matrix elements have identical second moments. Define
\begin{equation}
\label{eq:haar_app_moments}
 a=\mathbb E_R[|X_{\alpha\alpha}|^2],\qquad
 b=\mathbb E_R[|X_{\alpha\beta}|^2],\quad \alpha\ne\beta.
\end{equation}
The desired quantity is $b$, since the source-opposite configurations in Eq.~(34) are distinct from the initial configuration. Unitarity of $X$ implies, for each realization and each column $\beta$,
\[
 (X^\dagger X)_{\beta\beta}=\sum_{\alpha=1}^{\mathcal D}|X_{\alpha\beta}|^2=1.
\]
There is one diagonal and $\mathcal D-1$ off-diagonal entries in this sum. Taking the ensemble average gives
\begin{equation}
\label{eq:haar_app_column}
 a+(\mathcal D-1)b=1.
\end{equation}
It therefore suffices to calculate the diagonal second moment $a$.

\paragraph{Diagonal element as a random-state expectation value.}
Let $|r\rangle=R|\alpha\rangle$. Haar invariance implies that this column of $R$ is a uniformly distributed normalized complex vector. Expanding in the eigenbasis of $V$,
\[
 |r\rangle=\sum_k c_k|k\rangle,\qquad \sum_k|c_k|^2=1,
 \qquad V|k\rangle=v_k|k\rangle,
\]
we find, using orthonormality,
\begin{equation}
\label{eq:haar_app_diagonal}
 X_{\alpha\alpha}=\langle r|V|r\rangle=\sum_k v_k|c_k|^2.
\end{equation}
Since $v_k$ is real, this diagonal element is real. Its squared average involves the products $|c_k|^2|c_l|^2$. Although the mean of each $|c_k|^2$ is $1/\mathcal D$, these probabilities are correlated by normalization; their products cannot be replaced by the products of their means.

\paragraph{Second moment of a complex Haar-random vector.}
To obtain these correlations, introduce two copies of the Hilbert space and the operator
\[
 M=\mathbb E_R[(|r\rangle\langle r|)\otimes(|r\rangle\langle r|)].
\]
The swap operator $\mathsf S$ acts as $\mathsf S(|k\rangle\otimes|l\rangle)=|l\rangle\otimes|k\rangle$. Since $|r\rangle\otimes|r\rangle$ is unchanged by swapping the two copies, $M$ has support only in the symmetric subspace, whose projector is $P_{\rm sym}=(I+\mathsf S)/2$. Haar invariance implies that $M$ commutes with $U\otimes U$ for every unitary $U$. The symmetric subspace is an irreducible representation of this action; hence, by Schur's lemma, $M$ is proportional to $P_{\rm sym}$.

An orthonormal basis of this subspace consists of the $\mathcal D$ vectors $|k\rangle\otimes|k\rangle$ and the $\mathcal D(\mathcal D-1)/2$ vectors $(|k\rangle\otimes|l\rangle+|l\rangle\otimes|k\rangle)/\sqrt{2}$ with $k<l$. Its dimension is therefore $\mathcal D(\mathcal D+1)/2$. Since $\operatorname{Tr}M=1$, the proportionality constant is the reciprocal of this dimension. We obtain
\begin{equation}
\label{eq:haar_app_tensor}
 M=\mathbb E_R[(|r\rangle\langle r|)^{\otimes2}]
 =\frac{I+\mathsf S}{\mathcal D(\mathcal D+1)}.
\end{equation}
Taking the diagonal matrix element in $|k\rangle\otimes|l\rangle$, the identity contributes unity, while the swap contributes $\langle k|l\rangle\langle l|k\rangle=\delta_{kl}$. On the left-hand side, the same matrix element is $\mathbb E_R[|c_k|^2|c_l|^2]$. Thus,
\begin{equation}
\label{eq:haar_app_coefficients}
 \mathbb E_R[|c_k|^2|c_l|^2]=\frac{1+\delta_{kl}}{\mathcal D(\mathcal D+1)}.
\end{equation}
In particular, the fourth moment $\mathbb E_R[|c_k|^4]$ is $2/[\mathcal D(\mathcal D+1)]$, whereas the mixed moment for $k\ne l$ is $1/[\mathcal D(\mathcal D+1)]$. These are moments of complex Haar vectors, as appropriate for the unitary group used in Sec.~\ref{subsec:otoc-late}, rather than real random vectors.

\paragraph{Evaluation of the diagonal and off-diagonal moments.}
Squaring Eq.~\eqref{eq:haar_app_diagonal} and using Eq.~\eqref{eq:haar_app_coefficients}, we find
\[
\begin{aligned}
 a&=\sum_{k,l}v_kv_l\mathbb E_R[|c_k|^2|c_l|^2]\\
 &=\frac{\sum_{k,l}v_kv_l+\sum_kv_k^2}{\mathcal D(\mathcal D+1)}.
\end{aligned}
\]
The first sum is $(\sum_k v_k)^2=[\operatorname{Tr}(V)]^2$, while the second is $\operatorname{Tr}(V^2)=\mathcal D$. Defining $m=\operatorname{Tr}(V)/\mathcal D$, we therefore obtain
\begin{equation}
\label{eq:haar_app_diagresult}
\begin{aligned}
 a&=\frac{[\operatorname{Tr}(V)]^2+\operatorname{Tr}(V^2)}{\mathcal D(\mathcal D+1)}\\
 &=\frac{1+\mathcal Dm^2}{\mathcal D+1}.
\end{aligned}
\end{equation}
Substitution into Eq.~\eqref{eq:haar_app_column} gives the desired off-diagonal second moment,
\begin{equation}
\label{eq:haar_app_offdiagresult}
\begin{aligned}
 b&=\frac{1-a}{\mathcal D-1}\\
 &=\frac{1}{\mathcal D-1}\left(1-\frac{1+\mathcal Dm^2}{\mathcal D+1}\right)\\
 &=\frac{\mathcal D(1-m^2)}{\mathcal D^2-1}.
\end{aligned}
\end{equation}
Taking $V=V_j$, $m=m_j$, and $\alpha=f$, $\beta=\psi$ yields Eq.~\eqref{eq:otoc_haar_second_moment} for any two distinct Fock configurations $f$ and $\psi$.

The factor $1-m^2$ has a simple interpretation. Writing $V=mI+\delta V$, with $\operatorname{Tr}(\delta V)=0$, gives $X=mI+R^\dagger\delta VR$. Only the second term contributes to off-diagonal elements, and its squared Hilbert--Schmidt norm is $\operatorname{Tr}[(\delta V)^2]=\mathcal D(1-m^2)$. If the probe spin is frozen throughout the drum, $V=\pm I$ and $b=0$, as expected. For a balanced probe with $m=0$, $b=\mathcal D/(\mathcal D^2-1)$, which approaches $1/\mathcal D$ for large drums. Multiplying $b$ by four times the number of source-opposite configurations recovers the Haar benchmark of Sec.~\ref{subsec:otoc-late}. This result is exact for the specified Haar ensemble; its application to physical late-time dynamics remains an approximation.
\end{appendix}


\bibliography{SciPost_Example_BiBTeX_File.bib}

\nolinenumbers

\end{document}